\documentclass[12pt,letterpaper]{article}
\usepackage[letterpaper,textwidth=5.98in,textheight=8.12in,top=1.22in,footskip=28pt]{geometry}
\usepackage[T1]{fontenc}
\usepackage{lmodern,amsmath,amssymb,amsthm,mathtools,microtype,setspace}
\usepackage{xcolor}
\usepackage[square,authoryear]{natbib}
\usepackage[colorlinks=true,linkcolor=blue!58!black,citecolor=blue!58!black,urlcolor=blue!58!black,bookmarksnumbered=true]{hyperref}
\hypersetup{pdftitle={Optimal Multi-Item Auctions and the Cost of Dominant Strategies},pdfsubject={Multidimensional mechanism design},pdfauthor={Zihang Yin}}
\newtheorem{theorem}{Theorem}
\newtheorem{proposition}{Proposition}
\newtheorem{lemma}{Lemma}
\newtheorem{corollary}{Corollary}
\newcommand{\EE}{\mathbb E}
\newcommand{\PP}{\mathbb P}
\newcommand{\R}{\mathbb R}
\newcommand{\one}{\mathbf 1}
\newcommand{\Law}{\mathcal L}
\newcommand{\supp}{\operatorname{supp}}
\newcommand{\Div}{\operatorname{div}}

\newcommand{\dif}{\,d}
\newcommand{\pos}[1]{(#1)_+}
\newcommand{\cube}{[0,1]^d}
\newcommand{\RevB}{R^{\mathrm B}_{n,d}}
\newcommand{\RevD}{R^{\mathrm D}_{n,d}}
\newcommand{\RevS}{R^{\mathrm S}_{n,d}}
\newcommand{\Var}{\operatorname{Var}}
\newcommand{\Cov}{\operatorname{Cov}}
\newcommand{\WB}{\mathcal W_{\mathrm B}}
\newcommand{\WD}{\mathcal W_{\mathrm D}}
\newcommand{\CB}{C_{\mathrm B}}
\newcommand{\CD}{C_{\mathrm D}}
\newcommand{\Kpair}{\binom{d}{2}}
\newcommand{\dkl}{\mathcal D}
\newcommand{\xprof}{\boldsymbol{x}}
\newcommand{\Xprof}{\boldsymbol{X}}
\title{Optimal Multi-Item Auctions\\and the Cost of Dominant Strategies\thanks{I used Astra 6.2 and Astra 6.3 to develop and refine the proofs,
explore alternative arguments, and formalize the results in \hyperref[app:lean]{Lean}.
These models also helped me identify related work and revise the exposition.
I have reviewed the arguments and take full responsibility for any remaining errors.}}
\author{Zihang Yin}
\date{December 18, 2026}

\begin{document}
\pagenumbering{roman}
\begin{titlepage}
\maketitle
\thispagestyle{empty}
\begin{abstract}
\singlespacing

I study the sale of \(d\geq 2\) goods to \(n\geq 2\) buyers with additive preferences. Each buyer's value for each good is drawn independently from the uniform distribution on \([0,1]\). I construct an auction that maximizes expected revenue subject to Bayesian incentive compatibility (BIC) and interim individual rationality. Every optimal BIC auction excludes a fraction \(1/(d+1)\) of each buyer's types from trade. In every such auction, with his rivals' bids held fixed, a buyer can go from winning just one good to winning nothing by raising his bid for that good and lowering his other bids. I use this reversal to show that requiring truthful bidding to be a dominant strategy strictly lowers the supremum of expected revenue. For any inefficient dominant-strategy auction satisfying interim individual rationality, there is a BIC auction that strictly raises the seller's expected revenue and every buyer's ex ante utility. The seller's revenue loss vanishes if and only if the ratio of goods to buyers tends to zero. Yet with a fixed number of goods, dominant strategies preserve only about \(22\%\) of the BIC revenue gain over separate sales in the limit of many buyers.
\end{abstract}
\end{titlepage}
\pagenumbering{arabic}

\section{Introduction}

\begin{flushright}
\small\singlespacing
\textit{The Way moves by reversal and works through weakness.}\\
---Laozi, \textit{Tao Te Ching}, ch.~40
\end{flushright}

Fix the rival bids in an auction for two goods. A buyer wins the first good for sure and has no chance of winning the second. Could he be certain to lose both by bidding more for the first good and less for the second? If truthful bidding is a dominant strategy, the answer is no. His expected payment for winning the first good, less his payment for winning nothing, would have to be at most his lower bid for the first good and at least his higher bid.

Yet this reversal occurs in every revenue-maximizing Bayesian auction in the following market. A seller has one unit of each of \(d\ge2\) goods. There are \(n\ge2\) buyers with additive preferences. Each buyer's value for each good is drawn independently from the uniform distribution on \([0,1]\). Under Bayesian incentive compatibility (BIC), a buyer finds it optimal to report his values truthfully before learning his rivals' bids. Dominant-strategy incentive compatibility (DSIC) requires the same choice to be optimal against every profile of rival bids. In both cases I impose interim individual rationality (IR). I construct an optimal BIC auction and use the reversal to prove that its expected revenue strictly exceeds the supremum under DSIC. The strict comparison continues to hold under ex post IR.\footnote{With one buyer the two incentive requirements coincide. With one good a second-price auction with reserve \(1/2\) is optimal \citep{Myerson}.}

Must the seller make a buyer worse off to earn more? Start with any DSIC auction satisfying interim IR. Some BIC auction strictly raises the seller's expected revenue and every buyer's ex ante utility if and only if the original auction leaves gains from trade unrealized with positive probability. The new auction can be deterministic and satisfy ex post IR. It may involve rebates. Each buyer prefers it before learning his values, though he may prefer the old one once he knows them. An efficient auction already divides the entire surplus. What needs explaining is why any unused surplus, however small, suffices.

Why bid truthfully in the face of a reversal? With two goods, every optimal BIC auction admits reports \(x,y\) with \(y_1>x_1\) and \(y_2<x_2\) for which the following holds. Against a set of rival bids of positive probability, \(x\) wins just the first good for sure. Type \(y\) is excluded and earns zero interim utility. If \(x\) offered no chance of winning the second good, \(y\) could report \(x\), pay the same expected amount as type \(x\) and earn strictly more than that type's nonnegative rent. Thus \(x\) must sometimes win the second good, which \(y\) values less. But fix rival bids at which \(x\) wins just the first good and \(y\) wins nothing. The gains from the two opposite deviations then sum to \(y_1-x_1>0\).

In the optimal auction I construct, the seller assigns each buyer a score for each good. Each score depends on the buyer's entire bid vector. Almost surely, any good with a positive top score goes to a buyer with that score. Each buyer pays a fraction of his reported value for the goods he gets. The same interim menu admits a deterministic implementation. The procedure in Appendix~\ref{app:compute} runs the auction with a lottery. All optimal auctions give each type the same interim utility, even if they treat buyers differently.

How does the seller find the scores? There is only one unit of each good, so the seller faces limits on how often he can promise buyers a high probability of winning it. Each choice of weights on these supply constraints gives a menu problem for one buyer and an upper bound on revenue. I find weights that minimize the bound and a menu the seller can deliver to all \(n\) buyers at once. The score for a good is the marginal cost of increasing the buyer's chance of winning it.

Two linear programs approximate optimal revenue and the rent of every type. The first uses the distribution of a single buyer's score to account for competition. If that score is below a cutoff with probability \(p\), all \(n\) scores for the good are below it with probability \(p^n\). The second uses supporting planes at grid points to approximate the buyer's utility function on the entire type space. Using the exact supply constraints on grid edges, I obtain matching upper and lower bounds on the order of the revenue error. The same argument quantifies the revenue cost of limiting the number of interim winning probabilities.

Call a type \emph{excluded} if he has no chance of trade. With two goods, separate second-price auctions with reserves of \(1/2\) exclude a quarter of each buyer's types. Every optimal BIC auction excludes a third, whether there are two buyers or twenty. With \(d\) goods, the excluded fraction \(1/(d+1)\) exceeds \(2^{-d}\), the fraction who value every good below \(1/2\). By symmetry across goods, some excluded types value the first good above \(1/2\).

The scores are continuous in the bids. In every optimal auction, a buyer with the unique highest positive score wins the good almost surely. Fix his first bid at \(1/2\) and average his score for that good over his other bids. The average equals the fraction of excluded types who value it above \(1/2\). By continuity, some bids below \(1/2\) also earn positive scores.

I use the scores to find reports \(x,y\) with \(x_1<1/2<y_1\) and \(x_j>y_j\) for \(j>1\). Against the same rivals, \(x\) wins only good 1 and \(y\) wins nothing. This happens on sets of positive probability with two margins bounded away from zero. The bid difference \(y_1-x_1\) dictates a minimum change in winning probabilities under DSIC. The score differences between the buyer and his strongest rival on each good put a price on these changes.

The reversal also explains who can gain. Suppose the seller values a dollar of a buyer's utility at 40 cents. At a given allocation, leaving him a dollar of rent costs the seller 60 cents. More generally, if rent costs \(r\ge0\), every BIC optimum for these weights excludes a fraction \(r/(d+r)\) of this buyer's types, regardless of the other buyers' rent costs. A positive cost for any buyer produces a reversal and gives BIC a strict advantage in the weighted objective. A separation argument turns these comparisons into a strict gain for everyone starting from any inefficient DSIC auction.

How much revenue does the seller give up under DSIC? Let \(\lambda=d/n\) be the number of goods per buyer. The absolute revenue gap is of order \(\lambda^2\) for \(\lambda\le1\) and \(\sqrt{\lambda\log(1+\lambda)}\) for \(\lambda>1\). With a fixed number of goods the gap vanishes as buyers enter. If the number of goods grows in proportion to the number of buyers, the gap stays bounded away from zero, even though separate auctions earn a fraction of efficient surplus tending to one.

With a fixed number of goods and many buyers, how much of the gain over separate sales can the seller retain under DSIC? Most buyers who come close to winning a good are far from winning any other. The answer turns on offers to buyers who come close on two goods at once. Under DSIC the seller can discount the pair based on the competing bids. Under BIC he can tailor both winning probabilities to the incentives the buyer faces before learning those bids. In the limit DSIC preserves about \(22\%\) of the extra revenue available under BIC.

Even as the revenue gap vanishes, the worst-case gain from deviating after seeing rival bids stays bounded away from zero in every optimal BIC auction. With enough entry, the set of types with a chance to trade changes even though its volume stays fixed. At every finite market size, two types with the same highest value can differ in whether they have any chance to trade. As buyers enter, a cutoff on that value predicts exclusion with vanishing error.

What if buyers observe only some rival bids? Divide the buyers into two equal groups and require truthfulness after each buyer sees all other bids in his group. As \(n\) and \(d/n\) tend to infinity, the revenue loss relative to BIC is asymptotically one third of the full BIC--DSIC gap. With \(n\) fixed and \(d\) large, each buyer may observe the bid vectors of any prespecified set of rivals. Only the sizes of these sets matter for the leading shortfall of revenue from efficient surplus.

\paragraph{Related literature.} With one good and independent private values, DSIC can reproduce BIC interim allocations and payments \citep{MV10}. With several goods, \citet{MV19} study interim utility equivalence for finite Bayesian menus. \citet{TW} give an ex post IR example where DSIC falls short of BIC revenue. Each buyer's two values sum to one. Here values are independent and the strict gap holds under interim IR for both benchmarks.

\citet{Yao} asks whether optimal revenues admit explicit formulas and whether BIC can strictly outperform DSIC with independent values. He derives both revenues for two goods and any number of buyers with i.i.d.\ binary values. He finds strict gaps for some binary distributions and for a continuous distribution on two disjoint intervals. For \(n\ge3\) and i.i.d.\ values with finite support containing zero, equality of the optima implies optimality of separate sales \citep[Corollary~5.1]{Zuo}. \citet{Mikami} characterizes optimality of separate sales for a class of item-specific finite supports.

In the binary model of \citet{Armstrong00}, valuing one good more can raise the chance of winning another. For i.i.d.\ binary values and arbitrary \(n,d\), \citet{MT} derive an optimal BIC auction and its revenue in closed form. A buyer's score on a low bid depends on his number of high bids. \citet{LLW} solve the DSIC problem with ex post IR. For uniform values on \([0,1]\), my scores vary continuously with the full bid vector and imply a reversal in every BIC optimum.

For two buyers and two goods with values uniform on \([c,c+1]\), \citet{OM} solve the DSIC problem with ex post IR for sufficiently large \(c\), and for all \(c\ge0\) under mandatory sale. \citet{JPW} bound DSIC revenue from above under ex post IR for \(c=0\) and two or three buyers. At \(c=0\) with free disposal, I compute BIC revenue to arbitrary accuracy and compare the two revenue suprema under interim IR for all \(n,d\ge2\).

I use the convex representation of incentives in \citet{Rochet}. For one buyer, \citet{DDT} use transport duality to verify optimal menus. \citet{Armstrong96} explains exclusion in multiproduct pricing. The single-buyer Straight-Jacket Auction \citep{GK} sells nothing with probability \(1/(d+1)\). Here every BIC optimum excludes this fraction of each buyer's types.

\citet{KSTZ} extend the feasibility criterion of \citet{HartReny} to several goods and derive a Beckmann dual. Their discretization converges in revenue, with dimension independent of \(n\) on a fixed grid. I identify the unique distribution of supply weights, derive continuous scores without assuming continuous winning probabilities and bound errors in revenue, rents and scores.

For finite types, \citet{CDW12} implement feasible reduced forms by randomizing over virtual VCG rules. \citet{Adachi} uses monotonicity along rays to argue that a virtual VCG rule is DSIC. Appendix~\ref{app:reports} gives a two-good uniform example in which that rule violates weak monotonicity across rays.

\citet{GGKMS} study payoff equivalence under Bayesian and dominant-strategy implementation. For one good, \citet{DPPS} study revenue and welfare, and \citet{BCCR} characterize the frontier between revenue and total buyer surplus under distributional assumptions. With one good and uniform values, the optimal reserve sacrifices efficiency, yet BIC earns no more. Here every inefficient DSIC auction admits a strict ex ante improvement for the seller and each buyer.

For independent values, DSIC can secure a constant fraction of optimal BIC revenue \citep{Yao15,CDW}. \citet{DRWX} ask how many extra buyers let separate auctions match optimal joint sales. I compute the leading gains from joint sales under both incentive constraints. With many goods I use concentration of surplus, as in multiproduct pricing \citep{BB,Armstrong} and screening with precise seller information \citep{FII}.

\section{Model}\label{sec:model}

A seller has one unit of each of \(d\ge2\) goods. He values them at zero and may withhold any good. There are \(n\ge2\) risk-neutral buyers. Buyer \(i\) privately observes his values \(x_i=(x_{i1},\ldots,x_{id})\in K=\cube\). Each \(x_{ij}\) is drawn independently from the uniform distribution on \([0,1]\). A buyer of type \(x\) who pays \(p\) for the set \(S\) earns \(\sum_{j\in S}x_j-p\). His outside option is zero. Write \(X\) for a uniform draw from \(K\), \(\Xprof=(X_1,\ldots,X_n)\) for the type profile and \(k=d+1\).

A direct mechanism \(M\) assigns each good to at most one buyer. It may be asymmetric and randomized. In a deterministic auction the reports alone determine allocations and payments. Buyers pay the seller, with negative payments denoting rebates. Allocations and payments are measurable. Each payment is integrable ex ante and for every fixed report by the buyer.

Given buyer \(i\)'s report \(r\in K\) and his rivals' bids \(z\in K^{n-1}\), let \(a_i(r,z)\in K\) be his vector of winning probabilities and \(p_i(r,z)\) his expected payment, averaging over the lottery. Whenever this expectation is finite, the buyer's expected utility at type \(x\) is
\[
 U_i(x,r;z)=x\cdot a_i(r,z)-p_i(r,z).
\]
Averaging over his rivals' truthful bids \(X_{-i}\) gives his interim allocation \(q_i(r)\) and payment \(P_i(r)\). His interim rent is \(v_i(x)=x\cdot q_i(x)-P_i(x)\).

\paragraph{Incentives and participation.}
Bayesian incentive compatibility (BIC) requires
\[
 v_i(x)\ge x\cdot q_i(r)-P_i(r)\qquad\text{for every }i,x,r.
\]
Dominant-strategy incentive compatibility (DSIC) requires expected payments to be finite at every report profile and
\[
 U_i(x,x;z)\ge U_i(x,r;z)\qquad\text{for every }i,x,r,z.
\]
Both comparisons average over the lottery. BIC averages over rival bids as well. DSIC fixes all rival bids, and Section~\ref{sec:info} fixes only the bids the buyer observes.

Interim individual rationality (IR) requires \(v_i(x)\ge0\) for every \(i,x\). Ex post IR requires the truthful buyer to earn nonnegative utility at every profile of rival bids and every realization of the lottery.

Let \(R(M)\) be expected revenue under truthful bidding. Under interim IR, write \(\RevB\) and \(\RevD\) for the BIC and DSIC revenue suprema. I call a BIC, interim IR mechanism \emph{optimal} if it earns \(\RevB\).

\paragraph{Revenue and surplus.}
Let \(\RevS\) be the revenue from separate second-price auctions with a reserve of \(1/2\) on each good. The highest value for a good has density \(nt^{n-1}\), and a buyer with value \(t\) has virtual value \(2t-1\) \citep{Myerson}. Thus
\[
 \RevS=d\int_{1/2}^1(2t-1)nt^{n-1}\dif t
       =d\,\frac{n-1+2^{-n}}{n+1}.
\]

Without reserves, these auctions earn \(R_0=d(n-1)/(n+1)\), the expected sum of the second-highest values.

Let \(\overline U_i(M)=\EE v_i(X_i)\) be buyer \(i\)'s ex ante utility. Expected surplus and its efficient level are
\[
 W(M)=R(M)+\sum_i \overline U_i(M)
     =\EE\sum_i X_i\cdot a_i(\Xprof),\qquad W^*=\frac{nd}{n+1}.
\]
An auction is efficient if \(W(M)=W^*\), or equivalently, if each good goes almost surely to the buyer who values it most. I use \(\RevS\) to measure the revenue gain from selling jointly and \(R_0\) to compare the seller's and buyers' payoffs under efficient trade.

\paragraph{Interim menus.}
Under BIC, \(v_i\) is the upper envelope of the affine payoffs \(x\cdot q_i(r)-P_i(r)\) from all reports \(r\). Their slopes lie in \(K\), so \(v_i\) is convex on \(K\), nondecreasing and 1-Lipschitz in each coordinate. Interim IR makes it nonnegative. Let \(\mathcal U\) be the class of functions on \(K\) with these properties. The payoff from report \(x\) touches the envelope at \(x\), so \(q_i(x)\) belongs to the subdifferential
\[
 \partial_K v_i(x)=\{p\in\R^d:v_i(y)\ge v_i(x)+(y-x)\cdot p
                         \text{ for all }y\in K\}.
\]
Thus \(q_i=\nabla v_i\) almost everywhere. Conversely, take \(v_i\in\mathcal U\). If the seller can deliver \(q_i(x)\in\partial_K v_i(x)\cap K\) at every report \(x\), the interim payments \(P_i(x)=x\cdot q_i(x)-v_i(x)\) make truthful bidding optimal \citep{Rochet}. Buyer \(i\)'s expected payment before learning his type is
\[
 J(v_i)=\int_K [x\cdot\nabla v_i(x)-v_i(x)]\dif x .
\]

A fixed rebate raises the minimum rent \(v_i(0)\) without changing incentives. I call a rent \emph{normalized} if it vanishes at zero and write \(\mathcal U_0\) for the normalized rents in \(\mathcal U\).

Can the seller deliver all these probabilities with only one unit of each good?

\section{The Optimal Bayesian Auction}\label{sec:bound}

In separate auctions only the bid for the good at hand affects a buyer's rank. Here a buyer's entire report determines his interim probability of winning each good. A common nondecreasing function \(G\) converts these probabilities into scores. Flat portions of \(G\) allow buyers with different winning probabilities to tie.

\begin{theorem}[The optimal auction]\label{thm:main}
For every \(n,d\ge2\) there exist a rent \(u\in\mathcal U\) symmetric across goods and a distribution function \(G\) on \([0,1]\) with the following properties. Let \(q(x)\) be the point of least Euclidean norm in \(\partial_K u(x)\cap K\). There is a deterministic optimal auction with nonnegative payments satisfying ex post IR in which each buyer's interim allocation and payment at every report \(x\) are
\begin{equation}\label{eq:menu}
 q(x),\qquad P(x)=x\cdot q(x)-u(x).
\end{equation}
Buyer \(i\)'s score for good \(j\) is \(\beta_j(x_i)=G(q_j(x_i))\). Almost surely, whenever the highest score is positive, one of the buyers with that score receives the good. The law \(\kappa_*\) with distribution function \(G\) uniquely minimizes the revenue bound per buyer in \eqref{eq:F}, and
\begin{equation}\label{eq:revenue}
 \RevB=\sum_{j=1}^d\EE\max_i\beta_j(X_i)
      =d\left(1-\int_0^1 t^{n/(n-1)}\dif\kappa_*(t)\right).
\end{equation}
In every optimal auction, each buyer earns \(u(x)\) at every type \(x\). His interim allocation and payment are given by \eqref{eq:menu} almost everywhere.
\end{theorem}

The seller can offer a common menu to all buyers. He has some discretion in breaking ties, provided he delivers the promised interim probabilities.

I first price the supply constraints to find this menu. I then implement it with a lottery and show how variation in rival bids can replace the lottery. Section~\ref{sec:raw} gives separate procedures for approximating revenue, rents and scores.

\subsection{Pricing the supply constraints}\label{sec:supply}

Randomly permute the buyers and goods before running the auction and undo the permutations afterward. This preserves BIC, interim IR, and expected revenue, so it suffices to bound revenue for symmetric auctions. Let \(v\in\mathcal U\) be the common interim rent and \(q_j(x)\) the probability that type \(x\) wins good \(j\). By symmetry, \(Q=q_j(X)\) has the same law for each \(j\). By BIC, \(Q=\partial_jv(X)\) almost surely.

How often can the seller offer a high probability of winning a given good? Fix \(t\in[0,1]\) and take the set \(B=\{x:q_j(x)>t\}\) of types promised more than \(t\). Write \(b=|B|\) for its volume. By symmetry, \(n\EE[Q\one_{\{X\in B\}}]\) is the probability that a buyer in \(B\) gets the good. This probability is at most \(1-(1-b)^n\), the probability that such a buyer is present \citep{Border}. Hence
\[
 \EE\pos{Q-t}
 =\EE[Q\one_{\{X\in B\}}]-tb
 \le \frac{1-(1-b)^n}{n}-tb .
\]
The right side is largest at \(b=1-t^{1/(n-1)}\). Its maximum is the expected excess of \(Y_0=T^{n-1}\) over \(t\), where \(T\) is uniform on \([0,1]\). Thus
\begin{equation}\label{eq:H}
 \EE\pos{Q-t}\le H(t)=\EE\pos{Y_0-t}=\frac1n-t+\frac{n-1}{n}t^{n/(n-1)},\qquad 0\le t\le1.
\end{equation}

Awarding the good to the highest bidder without a reserve attains the bound at every threshold. A buyer with value \(T\) then wins with probability \(T^{n-1}\) under truthful bidding.

Weight the bounds by a probability law \(\kappa\) on \([0,1]\). For a single winning probability and a vector of such probabilities, define the costs
\[
 c_\kappa(p)=\int_0^1\pos{p-t}\dif\kappa(t),\qquad
 C_\kappa(p)=\sum_{j=1}^d c_\kappa(p_j).
\]
Promising probability \(p\) uses \((p-t)_+\) units of the bound at \(t\). The marginal cost is \(\kappa([0,p])\) at continuity points of the distribution function. Maximize a buyer's expected payment net of costs, then add back the value of the available supply. This gives the revenue bound per buyer
\begin{equation}\label{eq:F}
 F(\kappa)=d\int H\dif\kappa+
 \sup_{v\in\mathcal U}\left\{J(v)-\int_K C_\kappa(\nabla v)\dif x\right\}.
\end{equation}

Indeed, integrating \eqref{eq:H} against \(\kappa\) gives \(\int_K C_\kappa(\nabla v)\dif x\le d\int H\dif\kappa\). Adding the slack to \(J(v)\) and optimizing over menus gives the following bound for every BIC, interim IR auction \(M\) and every law \(\kappa\).
\begin{equation}\label{lem:supply}
 R(M)\le nF(\kappa).
\end{equation}

\paragraph{Which constraints bind?}
The cost \(c_\kappa\) can be affine on an interval, so we need a separate argument for uniqueness. Lemma~\ref{lem:fixed} in Appendix~\ref{app:fixed} gives a unique maximizing rent \(u_\kappa\) in \eqref{eq:F} and shows that it varies continuously with the weights. Write \(Q_\kappa=\partial_j u_\kappa(X)\). For any law \(\kappa\), let \(D_\kappa(t)=H(t)-\EE\pos{Q_\kappa-t}\) be the slack at threshold \(t\).

\begin{lemma}[Binding supply constraints]\label{prop:clear}
The function \(F\) attains its minimum. Every minimizer \(\kappa\) satisfies
\begin{equation}\label{eq:clear}
 1\in\supp\kappa,\qquad D_\kappa(t)\ge0,\qquad
 D_\kappa(t)=0\quad(t\in\supp\kappa).
\end{equation}
All minimizing laws give the same rent \(u_\kappa\) and hence the same selected menu.
\end{lemma}

To see why the constraints bind, replace a small fraction of \(\kappa\) by a point mass at \(t\). Holding the menu fixed, the derivative of the bound is \(d\) times the difference between \(D_\kappa(t)\) and the average slack under \(\kappa\). The selected rents converge uniformly as the fraction goes to zero, so their gradients converge almost everywhere. Reoptimizing the menu therefore gives the same derivative. At a minimum no threshold can have less slack than the average. By continuity, every threshold in the support must then have exactly the average slack. Appendix~\ref{app:fixed} shows that the support contains 1. Since \(D_\kappa(1)=0\), the average slack is zero.

The menu satisfies every supply constraint, and the seller puts weight only on constraints that bind. Delivering this menu therefore earns the revenue bound.

\subsection{Allocations and payments at every report}\label{sec:implement}

Fix a minimizer \(\kappa\) and let \(u=u_\kappa\). Take \(q(x)\) as in Theorem~\ref{thm:main}. The compact convex set \(\partial_K u(x)\cap K\) is nonempty even at boundary reports, since limits of nearby interior gradients support \(u\) there. The supporting inequality gives a closed graph. Measurable minimization and strict convexity of the squared norm give a unique measurable choice. It respects permutations of the goods and equals \(\nabla u\) almost everywhere.

Consider one good and write \(Q=q_j(X)\). Give each buyer a random priority. When the rival priorities are independent with the law of \(Y_0\), priority \(y\) wins with probability \((y^{1/(n-1)})^{n-1}=y\). Thus a buyer's chance of ranking first equals his mean priority.

The seller may want to keep the good. Choose a floor \(a>0\) so that \(\EE\max\{Q,a\}=1/n\). At report \(x\), draw a priority with mean \(z=\max\{q_j(x),a\}\). Lemma~\ref{lem:lottery} in Appendix~\ref{app:delivery} constructs these draws with unconditional law \(Y_0\). Draw independently across buyers and break priority ties by buyer index. If the buyer ranks first, give him the good with probability \(q_j(x)/z\) and otherwise withhold it. His winning probability is exactly \(z\,q_j(x)/z=q_j(x)\).

Run the lotteries independently across goods. A buyer who reports \(x\) and receives \(S\) pays a fraction of the reported value of \(S\),
\begin{equation}\label{eq:payment}
 p(x,S)=
 \begin{cases}
 \displaystyle\frac{x\cdot q(x)-u(x)}{x\cdot q(x)}\sum_{j\in S}x_j,
       &x\cdot q(x)>0,\\[5pt]
 0,    &x\cdot q(x)=0 .
 \end{cases}
\end{equation}
The supporting inequality at zero gives \(0\le u(x)\le x\cdot q(x)\) since \(u(0)=0\). Thus the fraction lies in \([0,1]\), and a truthful buyer never pays more than his realized value. His interim payment is \(x\cdot q(x)-u(x)\), including when \(x\cdot q(x)=0\). Type \(x\) earns \(u(r)+(x-r)\cdot q(r)\le u(x)\) by reporting \(r\). The auction is therefore feasible, BIC, and ex post IR, and earns \(J(u)=\min F\) per buyer, attaining the bound in \eqref{lem:supply}.

\subsection{Why the highest scores win}\label{sec:field}

Write \(Z=\{x:u(x)=0\}\). The following properties make it possible to compare the scores of two nearby reports.

\begin{lemma}[Properties of the scores]\label{cor:field}
The distribution function \(G\) is \(k^{n-1}/(n-1)\)-Lipschitz, where \(k=d+1\). Each score \(\beta_j\) is continuous on \(K\) and strictly less than 1 almost everywhere. Holding the other bids fixed, \(\beta_j\) is nondecreasing and \(k\)-Lipschitz in \(x_j\), with values 0 at \(x_j=0\) and 1 at \(x_j=1\). All scores vanish on \(Z\), and
\begin{equation}\label{eq:div}
 \sum_{j=1}^d\partial_j\beta_j=k\one_{\{u>0\}}
 \quad\text{almost everywhere},\qquad |Z|=\frac1{d+1}.
\end{equation}
\end{lemma}

Why does \(d+1\) enter \eqref{eq:div}? Consider a smooth change \(h\) in the rent, supported in the interior where rent is positive. Formally, the first variation of the objective in \eqref{eq:F} is
\[
 \int_K \big[(x-\beta)\cdot\nabla h-h\big]\dif x
 =\int_K\big[\Div\beta-(d+1)\big]h\dif x .
\]
Each of the \(d\) allocation probabilities contributes one through \(x\cdot\nabla h\). The direct cost of rent contributes one more. A change in rent can violate convexity or the bounds on slopes. Appendix~\ref{app:fixed} obtains the identity by solving a relaxation and showing that the chosen rent is convex.

Now hold all bids but \(x_j\) fixed. As \(x_j\) rises from zero to one, so does \(\beta_j\). Integrating the left side of \eqref{eq:div} thus gives \(d\). On the right we obtain \((d+1)(1-|Z|)\). The share of zero-rent types is therefore the same for every \(n\).

Why does the lottery select a buyer with the highest score whenever that score is positive? Write \(Q=q_j(X)\). At a threshold \(t\in(0,1)\) in the support of the weights, the two sides of the supply inequality touch. Comparing their derivatives gives \(\PP(Q\le t)=t^{1/(n-1)}\). Appendix~\ref{app:delivery} proves Lemma~\ref{cor:field} and gives the contact conditions used below.

For \(\kappa\)-almost every threshold \(t\), \eqref{eq:clear} and \eqref{eq:contact} give \(n\EE[Q\one_{\{Q>t\}}]=1-t^{n/(n-1)}\). This equals the probability that at least one of \(n\) independent copies \(Q_i\) exceeds \(t\). Integrating over thresholds and using the fact that \(\kappa\) has no atoms gives
\[
 n\EE[QG(Q)]=\int_0^1(1-t^{n/(n-1)})\dif\kappa(t)
 =\EE\max_i G(Q_i).
\]
In any implementation of \(q\), the left side is the expected score of the winner, counting zero if the seller keeps the good. This score never exceeds the highest score. Since the expectations coincide, the scores agree almost surely. Sum over goods and apply \eqref{eq:account} at \(u\), which vanishes on \(Z\), to obtain \eqref{eq:revenue}. Appendix~\ref{app:unique} proves uniqueness of the minimizing law, which identifies the scores used in Theorem~\ref{thm:main}.

\subsection{The same menu without a lottery}\label{sec:nodraw}

Suppose a buyer is promised a good with probability one half. With two buyers, the seller could give it to him whenever the other buyer's first bid exceeds one half. Trying this separately for each buyer could award the same good twice. I vary the entire assignment, keeping each buyer's probabilities fixed on average over his rivals' bids. This is a version of the prescribed marginals problem studied by \citet{GKRS}.

For two or more buyers with independent, atomless types and finitely many alternatives, \citet{CHLS} show that a BIC mechanism admits a deterministic counterpart with the same interim allocation probabilities and utilities. Appendix~\ref{app:draw} gives a direct argument for the auction here. It preserves symmetry across buyers and goods and delivers the prescribed interim probabilities at every report, including exceptional reports. The seller charges the fraction of reported value in \eqref{eq:payment}.

Can two optimal auctions give the same type different interim utilities? Section~\ref{sec:gains} considers a seller who attaches different weights to the buyers' rents. At any strictly positive cost of rent the buyer's interim utility is unique. Putting a cost of one on each buyer's rent gives the last assertion of Theorem~\ref{thm:main}.

\subsection{Computing revenue, rents and scores}\label{sec:raw}

The seller can bound his revenue before he knows the menu. By \eqref{eq:revenue} he needs the expected highest score for one good. Divide the range of each bid into \(L\) equal intervals. With two goods the interval containing the second bid selects a row of a table. The seller interpolates along that row to score the first bid, then interchanges the bids to score the second. With more goods the sorted interval indices of the other bids select the row. The unknowns are the scores at interval endpoints. The face values, monotonicity in the own bid and the bound \(d+1\) on the sum of own derivatives in Lemma~\ref{cor:field} give linear restrictions.

Why minimize a score when the seller wants to maximize revenue? For any feasible table, \(d\) times the expected highest interpolated score for one good bounds revenue from above. The face values cancel the boundary terms in the payment formula and the derivative bound makes the deduction for rent nonnegative. Section~\ref{sec:exclusion} gives this calculation for the optimal scores and Appendix~\ref{app:tables} for any feasible table.

To tighten the bound I minimize an approximation to this expectation. If one buyer scores at most \(z\) with probability \(p\), all \(n\) do so with probability \(p^n\). I use the scores at cell centers and interpolate \(p^n\) linearly on \(B\) intervals, taking shorter intervals near one when there are many buyers. Matching the highest scores to the largest slopes of the interpolant gives the linear program in \eqref{eq:table-lp}. Adding and subtracting the error allowances in \eqref{eq:table-bound} gives upper and lower bounds on revenue.

A second program starts from rents at grid points. Differences between neighboring rents enter the supply constraints. Multilinear interpolation gives a lower bound on revenue. To estimate rents I also impose a supporting plane at each grid point and penalize a common slack in the supply constraints. The maximum of zero and these planes gives the convex rent estimate \(w\).

\begin{proposition}[Approximation]\label{thm:raw}
For \(L,B\ge2\), the first program with the partition in Appendix~\ref{app:tables} gives an interval containing \(\RevB\) of width at most
\[
 \frac{5d(d+1)}{8L}+\frac{25d}{16B^2}.
\]
For fixed \(d\), the seller can compute an interval of width at most \(\epsilon\) and approximate \(u\) within \(\epsilon\) uniformly over types in time polynomial in \(1/\epsilon\) and the bit length of \(n\).

Let \(B_L=\lceil\sqrt L\rceil\). With \(B=B_L\), any feasible solution of the rent program \eqref{eq:rent-grid} within \(1/L\) of its maximum per buyer gives an estimate \(w\) satisfying
\[
 \|w-u\|_\infty=O_d\bigl(L^{-1/(d+2)}\bigr).
\]
For fixed \(n,d\), tabulating local averages of any minimizing table in \eqref{eq:table-lp} gives scores \(S_{L,j}\) satisfying
\[
 \sup_{x\in K}|S_{L,j}(x)-\beta_j(x)|
 \le\eta_L=O_{n,d}\bigl(L^{-1/(3d(d+2))}\bigr).
\]
Given a buyer's bid vector, its cell indices, and the precomputed tables of scores and binomial coefficients, the seller can score all \(d\) goods in \(O(d\log d)\) arithmetic operations.
\end{proposition}

The first error term comes from dividing up the bids. The second comes from interpolating \(p^n\). With equal intervals for \(p\), the bound on the second error would grow with \(n\). For large \(n\), \(p^n\) is nearly flat except near one. Choosing shorter intervals there makes both errors uniform in \(n\). A further shortcut matters for the running time. If \(d/(n+1)\le\epsilon\), the seller can use \([R_0,W^*]\) directly.

Appendix~\ref{app:raw} proves the proposition. The revenue bound uses the table directly. The score bound requires averaging because moving a bid for another good across a cell boundary can change the row abruptly.

Close scores can leave the winner in doubt even when the revenue interval is narrow. Appendix~\ref{app:compute} uses the estimated rents to run the lottery in Section~\ref{sec:implement}. Under truthful bidding and with access to arbitrarily precise bids and random draws, the procedure almost surely determines the allocation and approximates payments to any prescribed accuracy after finitely many refinements. The polynomial bounds for revenue and rent approximation leave open how many refinements a draw will require.

\citet{DW} give an additive approximation scheme for BIC auctions with fixed \(d\) and i.i.d.\ buyers. Theorem~3 of the \href{https://arxiv.org/abs/2612.20462v1}{first version} approximates scores by finite sums.

\subsection{How much does a finite grid cost?}\label{sec:sharp-grid}

The seller faces two distinct questions. How much revenue does a finite calculation leave unaccounted for? How much does he actually forgo if he offers only finitely many chances of winning each good? The same feature of the optimal auction answers both questions. As a buyer raises his bid for one good from zero to one, his score for that good passes through every value from zero to one.

Divide each bid axis into \(L\) equal intervals. At each node \(x\), choose a rent \(0\le v(x)\le\sum_j x_j\), symmetric across goods, and interpolate multilinearly. For good \(j\), let \(s_e\) be the slope along an edge \(e\) parallel to axis \(j\). Give it weight \(\omega_e\) equal to \(1/L\) times the product of the trapezoidal weights in the other coordinates. Each transverse weight is \(1/L\) at an interior node and \(1/(2L)\) at an endpoint. For every set \(A\) of parallel edges impose
\begin{equation}\label{eq:grid-supply}
 \sum_{e\in A}\omega_e s_e
 \le \frac{1-(1-z_A)^n}{n}+\delta,\qquad
 z_A=\sum_{e\in A}\omega_e .
\end{equation}
The empty set requires \(\delta\ge0\). The numerator is the probability that at least one buyer falls in a set of mass \(z_A\). By symmetry one direction suffices. For any proposed array it is enough to check prefixes in descending order of slope.

Let \(P_L\) be the value of the linear program that maximizes \(n[J(v)-d\delta]\) subject to these restrictions. Signed slopes are allowed. The program bounds revenue from below even when the maximizing array describes no feasible auction.

\begin{proposition}[Sharp revenue approximation]\label{prop:sharp-grid}
For every integer \(L\ge1\), the maximum is attained and
\begin{equation}\label{eq:sharp-grid}
 \frac{nd(n-1)}{24(d+1)^n L^2}
 \le \RevB-P_L
 \le \frac{nd(d+1)}{8L^2}.
\end{equation}
\end{proposition}

For fixed \(n,d\), the error of this program is of exact order \(L^{-2}\). The upper bound comes from sampling the optimal rent. The error on the upper faces of the cube appears twice, once in revenue and once in the supply constraints. The two terms cancel. The lower bound comes from a restriction shared by all grid solutions. Along each line parallel to a bid axis, the corresponding slope takes at most \(L\) values almost everywhere.

\begin{corollary}[The revenue cost of finite interim allocation levels]\label{cor:finite-levels}
Let \(M\) be a BIC auction satisfying interim IR. Write \(q_{ij}\) for component \(j\) of buyer \(i\)'s interim allocation and put \(\bar q_j(x)=n^{-1}\sum_i q_{ij}(x)\). For each good \(j\), fix the other bids of the same buyer and vary \(x_j\). Suppose that on almost every such line \(\bar q_j\) takes at most \(L_j\) distinct values up to a null set. The levels may depend on the line, but the positive integers \(L_j\) are fixed. Then
\begin{equation}\label{eq:finite-levels}
 \RevB-R(M)\ge
 \frac{n(n-1)}{24(d+1)^n}\sum_{j=1}^d\frac{1}{L_j^2}.
\end{equation}
If buyer \(i\)'s own probability \(q_{ij}\) takes at most \(L_{ij}\) values in the same sense, the bound holds with \(L_j=1+\sum_i(L_{ij}-1)\).
\end{corollary}

In a symmetric auction \(\bar q_j\) is each buyer's probability of winning good \(j\). A deterministic auction can decide who wins at each bid profile and still offer a continuum of winning probabilities before rival bids are known. Appendix~\ref{app:sharp-grid} proves both results.

\section{The Cost of Dominant Strategies}\label{sec:dominant}

How much revenue does the seller lose if truthful bidding must remain optimal against every profile of rival bids?

\begin{theorem}[The cost of dominant strategies]\label{thm:gap}
For every \(n,d\ge2\),
\begin{equation}\label{eq:order}
 \RevB>\RevD>\RevS .
\end{equation}
The same strict inequalities hold if both revenue suprema impose ex post IR.
\end{theorem}

The first inequality follows from two features of a reversal. The difference in bids forces a change in winning probabilities under DSIC. The difference in scores puts a price on that change. A bundle discount gives the second inequality.

\subsection{Revenue loss and exclusion}\label{sec:exclusion}

Recall the set \(Z=\{x:u(x)=0\}\) of types who earn no rent in the auction of Theorem~\ref{thm:main}. Since \(u\) is symmetric across goods, continuous, convex and nondecreasing, \(Z\) is symmetric, closed, convex and downward closed.

In a single-good auction the seller can assess the cost of giving the good to a lower bidder by comparing virtual values. With several goods, compare the highest score with the expected score of the buyer who receives each good. For any feasible mechanism write
\begin{equation}\label{eq:lost}
 L_M(\xprof)=\sum_{j=1}^d\left[\max_i\beta_j(x_i)
                 -\sum_i\beta_j(x_i)a_{ij}(\xprof)\right].
\end{equation}
An unsold good contributes zero to the assigned score. Feasibility makes each summand nonnegative. The seller also pays a price for leaving rent to types in \(Z\).

\begin{proposition}[Revenue loss and exclusion]\label{prop:loss}
Every BIC, interim IR mechanism satisfies
\begin{equation}\label{eq:loss}
 \RevB-R(M)=\EE L_M(\Xprof)+(d+1)\sum_{i=1}^n\int_Z v_i(x)\dif x .
\end{equation}
In every optimal auction, a buyer's zero-rent types and his excluded types both form the set \(Z\) up to null sets. Thus
\[
 \PP(v_i(X_i)=0)=\frac{1}{d+1},\qquad
 \PP(\text{no good is sold})=\left(\frac{1}{d+1}\right)^n .
\]
\end{proposition}
\begin{proof}
For \(v\in\mathcal U\), integrate \((x_j-\beta_j)\partial_jv\) by parts in \(x_j\). The boundary terms vanish since \(\beta_j=x_j\) at both endpoints. Sum over goods and use \eqref{eq:div} to get
\begin{equation}\label{eq:account}
 J(v)=\int_K\beta\cdot\nabla v\dif x-\int_K(k-\Div\beta)v\dif x
     =\int_K\beta\cdot\nabla v\dif x-k\int_Z v\dif x .
\end{equation}

Apply \eqref{eq:account} to \(v_i\). Since \(q_i=\nabla v_i\) almost everywhere, the first integral is the expected total score assigned to buyer \(i\). Summing over buyers and subtracting from \eqref{eq:revenue} gives \eqref{eq:loss}.

In any optimum, even an asymmetric one, both losses vanish. Thus almost every type in \(Z\) earns zero rent and has \(q_i(x)=\nabla v_i(x)=0\) since \(v_i\ge0\). Almost surely, each good with a positive maximum score goes to a buyer attaining it.

Almost every type outside \(Z\) has at least one positive score. Indeed \(\partial_j\beta_j=0\) almost everywhere on \(\{\beta_j=0\}\), while the own derivatives sum to \(k\) off \(Z\) by \eqref{eq:div}. A buyer with a positive score leads strictly on that good whenever all rivals lie in \(Z\), an event of probability \(|Z|^{n-1}>0\). By Fubini, almost every such type has a chance to trade and hence earns positive rent, since an interior zero of a nonnegative differentiable rent has zero gradient. Thus no sale occurs exactly when all buyers lie in \(Z\), up to a null set. Independence and \(|Z|=1/(d+1)\) give the two probabilities.

\end{proof}

Uniformity matters twice. The volume \(1/(d+1)\) of \(Z\) is also its probability. And under a smooth density \(f\), integration by parts in \eqref{eq:account} would give rent the weight \((k-\Div\beta)f+(x-\beta)\cdot\nabla f\). With uniform values this reduces to \(k\one_Z\).

With two goods and two buyers, moving from separate sales to an optimal auction raises each buyer's probability of exclusion from \(1/4\) to \(1/3\). The probability of selling nothing rises from \(1/16\) to \(1/9\). As buyers enter, both no-sale probabilities fall to zero, while the two exclusion probabilities stay fixed.

\paragraph{The average score.}
To obtain a reversal, I need a buyer who can win a good with a bid below the separate reserve. Hold his bid for good \(j\) at \(s\) and average \(\beta_j\) over his remaining bids. Write this average as \(\bar\beta_j(s)\). Integrating \eqref{eq:div} over \(\{x_j\le s\}\) gives \(\bar\beta_j(s)\) from coordinate \(j\) and \(s\) from each other coordinate. Their sum is \(k(s-|Z\cap\{x_j\le s\}|)\). Thus for every \(s\in[0,1]\),
\begin{equation}\label{eq:slab}
 \bar\beta_j(s)=2s-k|Z\cap\{x_j\le s\}|
             =2s-1+\PP(X^{(j)}>s\mid X\in Z),
\end{equation}
where \(X^{(j)}\) is coordinate \(j\) of \(X\).

The second equality uses \(k|Z|=1\). Relative to the single-good virtual value \(2s-1\), the average score rises by the fraction of excluded types who value good \(j\) above \(s\).

At \(s=1/2\) the virtual value vanishes. The cube \([0,1/2]^d\) has volume \(2^{-d}<1/(d+1)\), so by symmetry a positive fraction of excluded types value good 1 above \(1/2\). Thus \(\bar\beta_1(1/2)>0\). By continuity, some bids below \(1/2\) also earn a positive score.

\subsection{A reversal against the same rivals}

A DSIC bundle discount can let a buyer win good 1 with a bid below \(1/2\). Can he win that good alone and then lose everything by raising his bid for it and lowering his other bids against the same rivals?

Let \(e_1=(1,0,\ldots,0)\) and put
\[
 r_d=(d+1)^{-1/d},\qquad \delta_d=r_d-\tfrac12>0 .
\]
The largest first coordinate in \(Z\) is at least \(r_d\). Otherwise symmetry would put \(Z\) inside a cube of volume less than \(|Z|\). Downward closure therefore gives \(r_de_1\in Z\).

\begin{proposition}[A reversal]\label{lem:opponents}
There are nonempty open sets \(A,B,W\) in the interior of \(K\), with \(B\subset Z\), and a number \(\gamma>0\) such that for every \(x\in A\), \(y\in B\) and \(w\in W\),
\[
 x_1<\tfrac12<y_1,\qquad y_1-x_1>\delta_d,\qquad x_j>y_j\quad(j>1),
\]
\[
 \beta_1(x)>\beta_1(w)+\gamma,\quad \beta_1(w)>\gamma,\qquad
 \beta_j(w)>\beta_j(x)+\gamma\quad (j>1).
\]
Fix any buyer and any optimal auction. For almost every \((x,y,z)\in A\times B\times W^{n-1}\), with probability one over the lottery the buyer wins just good 1 at \((x,z)\) and nothing at \((y,z)\).
\end{proposition}

\begin{proof}
By \eqref{eq:slab} and continuity, an open set of interior reports has \(x_1<1/2\) and \(\beta_1(x)>0\). By Lemma~\ref{cor:field}, choose one with \(\beta_j(x)<1\) for all \(j>1\). Since \(r_d>x_1+\delta_d\), an interior point \(y\) of \(Z\) sufficiently close to \(r_de_1\) satisfies all the bid comparisons. Such points exist by convexity and positive volume.

Let a rival bid 1 on goods \(j>1\). His scores there stay at 1 as his first score rises continuously from 0 to 1. Choose his first bid to give him a score of \(\beta_1(x)/2\). By continuity we can move his report into the interior and take neighborhoods \(A,B,W\) with a common margin \(\gamma>0\). All scores vanish on \(B\). For any fixed buyer and optimal auction, \eqref{eq:loss} and Fubini's theorem now give the stated allocations.
\end{proof}

Why does type \(y\) have no incentive to report \(x\)? For buyer 1 with two goods, BIC gives, for almost every \(y\in B\) and every \(x\in A\),
\[
 0=v_1(y)\ge v_1(x)+(y_1-x_1)q_{11}(x)-(x_2-y_2)q_{12}(x).
\]
For almost every \(x\in A\), \(q_{11}(x)\ge |W|^{n-1}>0\). Since \(y\) values good 1 more than \(x\) does, BIC requires \(q_{12}(x)>0\) too. This chance of winning good 2, which \(y\) values less, comes entirely from facing rivals outside \(W^{n-1}\).

Now fix any optimal auction. For almost every \((x,y,z)\) in the product set, the gain to \(x\) from reporting \(y\) and the gain to \(y\) from reporting \(x\) sum to \(y_1-x_1\), since the payments cancel. One type therefore gains more than \(\delta_d/2\) at those rival bids.

\subsection{A uniform bound on the loss}

Could DSIC auctions approach \(\RevB\) without attaining it? Merely ruling out the exact reversal would leave this question open. With probability \(\varepsilon\in(0,1)\) give all the goods free to a buyer chosen uniformly at random, and otherwise run the optimal auction. Every report now offers a chance of trade against every profile of rival bids. Revenue and the gains from deviations both scale by \(1-\varepsilon\). The new auction is BIC and still violates DSIC.

\begin{proof}[Proof of the first inequality in Theorem~\ref{thm:gap}]
Fix \(A,B,W,\gamma\) as in Proposition~\ref{lem:opponents}. In any DSIC, interim IR mechanism \(M\), adding the two incentive constraints for \((x,y,z)\in A\times B\times W^{n-1}\) cancels payments and gives weak monotonicity,
\[
 (x-y)\cdot\big(a_1(x,z)-a_1(y,z)\big)\ge0 .
\]
With allocations \(e_1\) and \(0\) the left side would be \(x_1-y_1<-\delta_d\). Since \(\|x-y\|_\infty\le1\), it follows that
\[
 \|a_1(x,z)-e_1\|_1+\|a_1(y,z)\|_1\ge\delta_d .
\]
At \(x\), each unit of probability shifted away from buyer 1 on good 1, or toward him on any other good, costs at least \(\gamma\) in score. At \(y\), giving him any good costs at least \(\gamma\) per unit of probability. Hence
\[
 L_M(x,z)+L_M(y,z)\ge\gamma\delta_d .
\]
Average independently over \(x\in A\) and \(y\in B\), then integrate over \(z\in W^{n-1}\). Since \(A\cap B=\varnothing\) and \(L_M\ge0\), \eqref{eq:loss} gives
\begin{equation}\label{eq:strictloss}
 \RevB-R(M)\ge
 \gamma\delta_d\min\{|A|,|B|\}\,|W|^{n-1}>0 .
\end{equation}
The sets and the score margin may depend on \(n,d\). For a given market the bound holds for every \(M\), so \(\RevB>\RevD\). By Theorem~\ref{thm:main}, imposing ex post IR leaves \(\RevB\) unchanged.
\end{proof}

\subsection{Joint and separate sales}

\citet[Section~5.3]{KSTZ} show by duality that separate sales are suboptimal under BIC for independent values with smooth positive densities. For sufficiently many buyers, \citet[Proposition~4]{JMM} improve on separate auctions with reserves by offering a bundle discount. The following DSIC offer works for every \(n,d\ge2\) in the uniform model.

\begin{proof}[Proof of the second inequality in Theorem~\ref{thm:gap}]
Start with separate auctions and keep a good when the highest bid equals the reserve. If all of buyer 1's rivals bid at most \(1/2\) on each of the first two goods, offer him either good for \(1/2\) or both for \(7/8\). Leave all other goods unchanged. His menu for the first two goods depends only on rival bids. Truthful bidding selects his best option, including buying neither. His rivals already lose both goods whenever he gets the offer, so their allocations and payments never change.

Conditional on the offer, the seller loses \(1/8\) when both values exceed \(1/2\) (probability \(1/4\)). He gains \(3/8\) when one exceeds \(1/2\) and the other lies between \(3/8\) and \(1/2\) (probability \(1/8\)). He never loses in the remaining cases, so the expected gain is at least \(1/64\). The offer occurs with probability \(4^{1-n}\). This DSIC, ex post IR auction therefore earns at least \(\RevS+4^{1-n}/64\).
\end{proof}

The discount applies on an event whose probability falls exponentially in \(n\). In Section~\ref{sec:markets} I show how much more the seller can gain by tailoring the discount to the competing bids.

\section{Who Gains from Bayesian Incentives?}\label{sec:gains}

Suppose the seller wants to replace separate auctions with reserves of \(1/2\). He could raise revenue by switching to the auction in Theorem~\ref{thm:main}. Why should buyers agree? With two goods the switch would exclude a third of each buyer's types, up from a quarter.

I allow the seller to give up some of his maximum revenue and ask when he and every buyer can strictly gain. The comparison is ex ante. A buyer may prefer the old auction once he learns his values.

\begin{theorem}[Gains to the seller and the buyers]\label{thm:pareto}
Let \(M\) be a DSIC, interim IR auction. There is a deterministic BIC, ex post IR auction \(M'\) such that
\[
 R(M')>R(M),\qquad \overline U_i(M')>\overline U_i(M)\quad\text{for every }i
\]
if and only if \(W(M)<W^*\). In particular, every revenue-maximizing DSIC auction admits such an improvement. If \(M\) is inefficient, gives all buyers equal ex ante utilities and earns \(R(M)\ge R_0\), the seller can make the improvement with nonnegative payments while keeping the buyers' ex ante utilities equal.
\end{theorem}

The improvement may involve rebates. The result with nonnegative payments applies to separate sales with reserves of \(1/2\) and to any symmetric DSIC revenue maximizer.

Removing the reserves would raise surplus but cost the seller \(d2^{-n}/(n+1)\) in revenue. To see how he can share the gains and still come out ahead, I vary the weight on each buyer's rent.

\subsection{Putting a price on rent}

At a fixed allocation, another dollar of rent costs a dollar of revenue. If the seller also values buyer \(i\)'s utility at \(1-\rho_i\) per dollar, the net cost is \(\rho_i\). For \(\rho=(\rho_1,\ldots,\rho_n)\ge0\), write
\[
 \mathcal W_X(\rho)=
 \sup_{M\in X}\left\{W(M)-\sum_i\rho_i \overline U_i(M)\right\},
 \qquad X\in\{\mathrm B,\mathrm D\},
\]
where the two classes impose BIC and DSIC, respectively, and both impose interim IR. Thus \(\WB(\one)=\RevB\), \(\WD(\one)=\RevD\), and \(\WB(0)=\WD(0)=W^*\).

\begin{proposition}[The cost of rent]\label{prop:weighted}
For every \(\rho\ge0\), a deterministic BIC auction with ex post IR and nonnegative payments attains \(\WB(\rho)\). In every BIC auction attaining it, the fraction of buyer \(i\)'s types excluded from trade is
\begin{equation}\label{eq:mass}
                  \frac{\rho_i}{d+\rho_i}.
\end{equation}
If \(\rho_i>0\), his interim utility is unique at every type. If at least one \(\rho_i\) is positive, then \(\WD(\rho)<\WB(\rho)\).
\end{proposition}

With two goods the seller excludes a third of a buyer's types when a dollar of his rent costs a dollar. At half that cost, the excluded fraction falls to a fifth. At zero cost almost every type has a chance to trade. The other buyers' weights have no effect on this fraction.

\paragraph{Why exclude at least this many types?}
Fix an auction attaining \(\WB(\rho)\) and a buyer with rent \(v\) and cost \(r=\rho_i>0\). Then \(v(0)=0\), since a positive minimum rent could be taxed away. On reports \(x\) with \(v(x)>c\), add an entry fee \(c>0\) to his payment. Otherwise withhold his goods and charge him nothing. Leave all other buyers' allocations and payments unchanged. He can opt out by reporting zero. Entry pays at most \(v(x)-c\), attained by truth telling whenever \(v(x)>c\). This BIC, interim IR comparison reduces his rent by \(w=\min\{v,c\}\), so the change in his allocation is \(-\nabla w\) almost everywhere. Optimality and integration by parts give
\[
 r\int_K w\dif x\le\int_K x\cdot\nabla w\dif x
 =\sum_j\int_{x_j=1} w\dif S-d\int_K w\dif x
 \le dc-d\int_K w\dif x .
\]
Divide by \(c\) and let \(c\downarrow0\). At most \(d/(d+r)\) of his types earn positive rent. Almost every type earning zero rent has zero allocation.

\paragraph{Why is the bound exact?}
As in Lemma~\ref{cor:field}, the sum of the own derivatives of this buyer's scores equals \(d+r\) almost everywhere on his positive-rent set and vanishes almost everywhere on its complement. Each score rises from zero to one along its own coordinate, so the positive-rent set has volume \(d/(d+r)\). Appendix~\ref{app:weights} constructs these scores jointly for buyers with different costs and proves that every maximizer of this objective gives the buyer the same rent.

A positive cost for even one buyer creates a reversal. For that buyer replace the cutoff \(1/2\) in Section~\ref{sec:dominant} by \(r/(1+r)\). His excluded set is too large to fit below this cutoff in every coordinate. Yet some bids below it for good 1 earn a positive score. Holding rivals' bids fixed gives the same conflict with dominant strategies.

At \(\rho=\one\) the auction in Section~\ref{sec:bound} attains \(\WB(\one)\). Thus Proposition~\ref{prop:weighted} identifies each buyer's rent in every revenue optimum with \(u\). Taking gradients and using the payment formula proves the remaining uniqueness assertion in Theorem~\ref{thm:main}.

\subsection{Making every buyer better off}

I use one observation about implementation in both results. Appendix~\ref{app:draw} turns any BIC, interim IR auction into a deterministic BIC auction satisfying ex post IR. It preserves every interim allocation and payment. A buyer receives his minimum rent as a fixed rebate. When all rents are normalized the payments are nonnegative.

\begin{proof}[Proof of Theorem~\ref{thm:pareto}]
Let \(p\) be the vector of expected payoffs in \(M\), starting with the seller. Suppose no BIC auction satisfying interim IR raises all \(n+1\) payoffs strictly. The BIC payoff set contains \(p\) and is convex since the seller can randomize. It is disjoint from the open convex set \(p+(0,\infty)^{n+1}\). Separation therefore gives nonnegative weights, at least one positive, at which \(p\) maximizes the weighted sum of BIC payoffs.

No buyer can have more weight than the seller. A fixed rebate to that buyer would then raise the weighted sum without affecting incentives. The seller's weight must therefore be positive. Normalize it to one and write \(\gamma_i\) for buyer \(i\)'s weight. The objective is
\[
 R(M)+\sum_i\gamma_i\overline U_i(M)
 =W(M)-\sum_i(1-\gamma_i)\overline U_i(M).
\]
If any \(\gamma_i<1\), Proposition~\ref{prop:weighted} rules out a DSIC optimum. Hence every weight equals one and \(M\) maximizes surplus. Conversely, if \(M\) is efficient, a strict gain for everyone would require more than the entire surplus. The implementation observation gives the deterministic, ex post IR improvement in the inefficient case.

Under efficient trade, buyer \(i\)'s interim probability of winning good \(j\) is \(x_j^{n-1}\) almost everywhere. His rent is therefore \(\sum_j x_j^n/n+b_i\), where \(b_i\ge0\). The seller earns \(R_0-\sum_i b_i\), strictly less than separate sales with reserves. Thus every DSIC revenue maximizer is inefficient.

\emph{Equal utilities and no subsidies.} Suppose \(M\) is inefficient, all buyers have equal ex ante utilities and \(R(M)\ge R_0\). I first match the seller's revenue and then raise it slightly. Put the same cost \(r\in[0,1]\) on every buyer's rent. For \(r>0\) use the deterministic auction in Proposition~\ref{prop:weighted} with \(\rho=r\one\). Permuting buyers preserves the objective, so uniqueness of rents gives each buyer the same ex ante utility. At zero use separate auctions without reserves. All these auctions have nonnegative payments and satisfy ex post IR.

Let \(U(r)\) denote total buyer utility, \(W(r)\) surplus and \(R(r)=W(r)-U(r)\) revenue. These payoffs are continuous in \(r\). By the compactness argument in Appendix~\ref{w:sec:clear}, any limiting pair of surplus and total utility is optimal at the limiting cost. Uniqueness of rents identifies the pair at positive cost. At zero, efficiency and normalization identify it.

For \(0\le r<s\le1\), the two auctions exclude different fractions of types by \eqref{eq:mass}. Neither auction is optimal at the other cost. Comparing their objectives gives
\[
 r[U(r)-U(s)]<W(r)-W(s)<s[U(r)-U(s)].
\]
Thus \(U(r)\) falls strictly and \(R(r)\) rises strictly from \(R_0\) to \(\RevB\). Theorem~\ref{thm:gap} gives \(R(M)<\RevB\), so there is a unique \(r<1\) with \(R(r)=R(M)\).

At this cost the buyers strictly gain in total. For \(r=0\) this follows from efficiency of the new auction. For \(r>0\), Proposition~\ref{prop:weighted} gives
\[
 R(r)+(1-r)U(r)>R(M)+(1-r)\sum_i\overline U_i(M).
\]
The two revenues agree and \(1-r>0\). Since buyers have equal ex ante utilities in each auction, each gains strictly. Raising \(r\) slightly preserves those gains and raises the seller's revenue.
\end{proof}

This proof also identifies every DSIC payoff vector on the BIC Pareto frontier. The seller earns \(R_0-\sum_i b_i\) and buyer \(i\) earns \(d/[n(n+1)]+b_i\), for some \(b_i\ge0\). Separate second-price auctions without reserves followed by fixed rebates \(b_i\) attain each such vector.

\paragraph{A floor on total buyer utility.}
Suppose the seller must leave buyers at least \(a\ge0\) in total ex ante utility. BIC gives a strictly higher revenue supremum than DSIC exactly when \(a<U(0)=d/(n+1)\). Below this threshold choose \(r\in(0,1]\) with \(U(r)=\max\{a,U(1)\}\). In either class \(X\), revenue is bounded by \(\mathcal W_X(r\one)-(1-r)a\). The BIC auction at \(r\) attains its bound since \(U(r)=a\) or \(r=1\). Proposition~\ref{prop:weighted} gives the strict gap. At or above the threshold, separate second-price auctions without reserves and fixed rebates totaling \(a-U(0)\) attain the surplus bound \(W^*-a\) in both classes.

\section{Competition and Market Size}\label{sec:markets}

With two goods and a hundred buyers, a buyer near the top on one good is rarely near the top on both. With a hundred goods and two buyers, each expects to win fifty goods under efficient trade. How costly are dominant strategies in each market?

Write \(\Delta_{n,d}=\RevB-\RevD\). Even a seller who auctions the goods separately without reserves earns \(R_0\). Since interim IR bounds revenue by \(W^*\), Theorem~\ref{thm:gap} gives
\begin{equation}\label{eq:coarse}
 0<\Delta_{n,d}\le W^*-R_0=\frac{d}{n+1}.
\end{equation}
For fixed \(d\) this proves that the revenue gap vanishes. How fast does it vanish, and what if the number of goods grows too?

\begin{theorem}[Goods per buyer]\label{thm:scale}
Put \(\lambda=d/n\). Uniformly over \(n,d\ge2\),
\begin{equation}\label{eq:scale}
 \Delta_{n,d}\asymp
 \begin{cases}
    \lambda^2,&0<\lambda\le1,\\
    \sqrt{\lambda\log(1+\lambda)},&\lambda>1 .
 \end{cases}
\end{equation}
Here \(\asymp\) means that the ratio is bounded above and below by positive absolute constants. In particular,
\[
 \Delta_{n,d}\to0\ \Longleftrightarrow\ d/n\to0,\qquad
 \Delta_{n,d}\to\infty\ \Longleftrightarrow\ d/n\to\infty .
\]
\end{theorem}

For fixed \(d\) the gap falls as \(1/n^2\), a full order faster than the upper bound in \eqref{eq:coarse}. If instead the seller adds one good for each new buyer, the gap stays bounded away from zero even though separate sales earn a fraction of efficient surplus tending to one.

\subsection{Why the gap is quadratic when buyers are plentiful}

For bounded \(\lambda\) I quantify the reversal in Section~\ref{sec:dominant}. For large \(\lambda\) I compare the two revenue shortfalls from efficient surplus in Section~\ref{sec:info}.

Write a bid as \(1-s/n\) and call \(s\) its shortfall. For fixed \(c>0\) and \(n>c\), the highest rival bid has shortfall above \(c\) with probability \((1-c/n)^{n-1}\to e^{-c}\). A shortfall of order one therefore leaves a buyer a substantial chance of winning.

In Section~\ref{sec:dominant} all rivals bid in one open set, an event that can become exponentially rare. I now pair reports with high bids on two goods. At one report the buyer's scores call for him to win just one good. At the other he raises his bid on that good and his scores call for him to win nothing. Conditional on these reports, the probability of a reversal stays bounded away from zero. The two incentive constraints then force a loss of at least a constant times \(1/n\) in scores.

For small \(\lambda\), the probability of the relevant own reports is of order \(\lambda^2\). Multiplying by the loss per reversal and summing over \(n\) buyers gives the order \(\lambda^2\). Appendix~\ref{app:ratio} controls how often each report enters the sum. Comparing the optimal BIC auction with separate sales gives the matching upper bound
\[
 0<\Delta_{n,d}<\RevB-\RevS\le\frac{2d(d-1)}{(n+1)(n+2)}.
\]

\subsection{Gains from joint selling}

How much of the extra revenue from joint selling survives under dominant strategies?

\begin{proposition}[The gains over selling separately]\label{pair:th:main}
For every fixed \(d\ge2\), as \(n\to\infty\),
\begin{align}
 \RevD&=\RevS+\frac{\Kpair}{n^2}\CD+o(n^{-2}),\\
 \RevB&=\RevS+\frac{\Kpair}{n^2}\CB+o(n^{-2}).
\end{align}
The constants are independent of \(d\). They satisfy
\begin{equation}\label{pair:eq:constintro}
 \CD=\frac{25\sqrt6}{36}\arctan\sqrt{\frac32}-\frac76,\qquad
 8\log 2-4-\frac1{45}\ \le\ \CB\ \le\ 8\log 2-4.
\end{equation}
Equation \eqref{pair:eq:Bdef} characterizes \(\CB\) exactly. The same expansions hold when both classes are restricted to deterministic allocations, nonnegative payments and ex post individual rationality.
\end{proposition}

Dividing the two gains gives
\[
 \frac{\RevD-\RevS}{\RevB-\RevS}\longrightarrow \frac{\CD}{\CB}\in[0.220,0.224].
\]
The ratio of total revenues tends to one. Of the additional revenue the seller can earn by selling jointly, he retains about \(22\%\) under dominant strategies.

Why the factor \(\Kpair\)? For a given pair, a buyer has both shortfalls below \(c\) with probability \(c^2/n^2\). The chance that some buyer is this close on both goods is of order \(1/n\), as is the discount that matters to him. A third high bid by the same buyer contributes a lower-order term.

\paragraph{A discount under dominant strategies.}
Consider a buyer with shortfalls \(s,t\) on two goods. Fix the competing bids and let \(a,b\) be the shortfalls of the highest rival bids, counting the reserve as a bid. In separate auctions the prices he faces near the top are \(1-a/n\) and \(1-b/n\). Discount the pair by \(z/n\). In units of \(1/n\), the buyer chooses among the payoffs
\[
 0,\qquad a-s,\qquad b-t,\qquad a+b+z-s-t.
\]
A buyer already winning the first good can now take the second even if his bid falls short of its price by as much as \(z/n\).

A buyer willing to take both goods at their separate prices also gets the discount. After accounting for changes in allocation and rent, Appendix~\ref{pair:sec:dsic} gives the conditional contribution to the limiting coefficient at \(a,b\) as
\[
 abz-\tfrac12(a+b)z^2-\tfrac12z^3 .
\]
Maximizing over \(z\ge0\) gives the discount \(h(a,b)/n\), where
\begin{equation}\label{eq:discount}
 h(a,b)=\frac{\sqrt{(a+b)^2+6ab}-(a+b)}3 .
\end{equation}
The upper bound allows lotteries. Offering the best menu to each buyer separately could commit one good to two buyers. Appendix~\ref{pair:sec:construction} reconciles these menus while preserving the leading gain.

\paragraph{Winning probabilities under Bayesian incentives.}
Keep the buyer's shortfalls \(s,t\) fixed and now average over the rival bids before comparing reports. Suppose \(s<t\). In separate auctions his limiting probabilities of winning the two goods are \(e^{-s}\) and \(e^{-t}\), since \((1-s/n)^{n-1}\to e^{-s}\). In the limiting problem in Appendix~\ref{pair:sec:bic}, choosing both probabilities freely at each type would give
\[
 e^{-s},\qquad e^{-(s+t)/2}.
\]
The first stays the same and the second rises. A stronger bid for the first good would improve the buyer's chances on the second, with no effect in the opposite direction.

Why must the seller depart from these targets? In shortfall units the two probabilities must be the negatives of the partial derivatives of the same convex rent function. The derivative of the first target with respect to \(t\) is zero, while that of the second with respect to \(s\) is strictly negative. The seller therefore has to adjust the targets jointly. Equation~\eqref{pair:eq:Bdef} measures the smallest cost of doing so. This cost determines \(\CB\).

Under DSIC, each buyer must prefer truthful reporting at every pair of rival prices. Under BIC the seller can vary the allocation across rival bids while delivering the promised probabilities on average.

\subsection{The gain from deviating}\label{sec:deviate}

With \(d\) fixed, the seller's loss vanishes as buyers enter. What about a buyer's largest gain from deviating after seeing rival bids? Ignoring null sets, define
\begin{equation}\label{eq:regret}
 D(M)=\max_i\ \underset{x,r,z}{\operatorname{ess\,sup}}\,
             [U_i(x,r;z)-U_i(x,x;z)]_+ .
\end{equation}
For \(g\ge0\), \(D(M)>g\) if and only if some buyer gains more than \(g\) on a set of triples \((x,r,z)\) of positive Lebesgue measure. If utilities are defined at every profile, the ordinary supremum is at least \(D(M)\).

\begin{proposition}[The gain from deviating]\label{prop:competition}
For every \(n,d\ge2\) and every optimal BIC auction,
\[
 D(M)\ge c_d\equiv\frac12\left[\left(\frac{1}{d+1}\right)^{1/d}-\frac12\right]>0.
\]
With two goods, \(D(M)\ge\sqrt{2}/6\). Both bounds double under ex post IR. For fixed \(n,d\) and either IR requirement, imposing \(D(M)\le\varepsilon\) for any \(\varepsilon\ge0\) below the corresponding bound strictly lowers the supremum of BIC revenue.
\end{proposition}

\begin{proof}
Let \(a=\inf\{s:\bar\beta_1(s)>0\}\) and \(b=\max_{y\in Z}y_1\). As in the proof of Proposition~\ref{lem:opponents}, \(a<1/2<r_d\le b\). Fix \(0<\delta<b-a\). There is an open set of interior reports with \(\beta_1(x)>0\) and \(x_1<\min\{1/2,b-\delta\}\). By Lemma~\ref{cor:field}, choose one with \(\beta_j(x)<1\) for all \(j>1\). Since \(be_1\in Z\), we can take \(y\) in the interior of \(Z\) close enough to \(be_1\) that \(y_1-x_1>\delta\), \(y_1>1/2\) and \(y_j<x_j\) for \(j>1\). The construction in Proposition~\ref{lem:opponents} now gives \(A,B,W,\gamma\) with \(\delta\) in place of \(\delta_d\).

For \(d=2\), Lemma~\ref{cor:field} gives \(b\le2/3\) since the first score vanishes on \(Z\), equals 1 at \(x_1=1\) and rises at rate at most 3. If \(a=0\), then \(b-a\ge r_2>\sqrt{2}/3\). Otherwise, for \(0<s<a\), \eqref{eq:slab} gives \(|Z\cap\{x_1\le s\}|=2s/3\). Since \(Z\) is closed and lies in \([0,2/3]^2\), it contains the entire strip \([0,a]\times[0,2/3]\) and, by symmetry, its transpose. Hence \(b=2/3\). The convex hull of the two strips covers the square except for a triangle with legs \(b-a\), so
\[
 \frac13=|Z|\ge\frac49-\frac{(b-a)^2}{2},\qquad b-a\ge\frac{\sqrt{2}}3 .
\]

Now fix a BIC auction with \(D(M)\le\varepsilon\). On almost every triple in \(A\times B\times W^{n-1}\), each of the two opposite deviations gains at most \(\varepsilon\). Adding the two constraints gives weak monotonicity with right side \(-2\varepsilon\). Under interim IR, the proof of \eqref{eq:strictloss} therefore gives the same revenue bound with \(\delta_d\) replaced by \(\delta-2\varepsilon\) whenever \(2\varepsilon<\delta\).

Under ex post IR, a truthful \(x\) earns nonnegative utility. Since \(L_M(x,z)\ge\gamma\|a_1(x,z)-e_1\|_1\), the deviation by \(y\) alone gives
\[
 U_1(y,y;z)+\varepsilon\ge U_1(y,x;z)\ge(y-x)\cdot a_1(x,z)
 \ge\delta-L_M(x,z)/\gamma .
\]
The integral of \(U_1(y,y;z)\) over \(W^{n-1}\) is at most \(v_1(y)\). Averaging over \(A\) and \(B\), integrating over \(W^{n-1}\) and using \(B\subset Z\) in \eqref{eq:loss} gives
\[
 |W|^{n-1}(\delta-\varepsilon)
 \le\left(\frac{1}{\gamma|A|}+\frac{1}{k|B|}\right)(\RevB-R(M)).
\]
For all \(d\), \(b-a>2c_d\). With two goods we have the stronger bound \(b-a\ge\sqrt{2}/3\). Thus for any cap below the stated threshold we can choose \(\delta<b-a\) with \(\delta>2\varepsilon\) under interim IR or \(\delta>\varepsilon\) under ex post IR. The sets and score margin depend on \(n,d,\delta\) alone. The revenue loss therefore has a strictly positive lower bound common to all BIC auctions satisfying the cap and the given IR requirement. In particular, no optimum under that IR requirement satisfies the cap.
\end{proof}

The rival bids that make the deviation profitable may become rare as buyers enter. The lower bound on the size of the gain depends only on the number of goods.

\subsection{Which types have a chance to trade?}\label{sec:entry}

With two goods, entry leaves a third of each buyer's types excluded. Does it change which third? Write \(Z_n=\{x:u_n(x)=0\}\) for the zero-rent set in Theorem~\ref{thm:main}. Up to a null set, this is the set of excluded types for each buyer in every optimal BIC auction.

\begin{proposition}[Entry and exclusion]\label{prop:entry}
For every finite \(n,d\ge2\), there is a nonempty open interval \(I\subset(0,1)\) with the following property. Fix any first value \(s\in I\). In every optimal BIC auction, the buyer is excluded on one open set of remaining values in \((0,s)^{d-1}\) and has a positive chance of trade on another. Both sets have positive volume.

For fixed \(d\), let \(Q=[0,r_d]^d\), where \(r_d=(d+1)^{-1/d}\). Then \(|Z_n\triangle Q|>0\) at every finite \(n\), and as \(n\to\infty\),
\[
 |Z_n\triangle Q|=O_d(n^{-1/2}),\qquad
 d_H(Z_n,Q)=O_d(n^{-1/(d+1)}),
\]
where \(d_H\) denotes Hausdorff distance.
\end{proposition}

Starting from any finite market, enough entry gives some excluded types a chance to trade and takes it away from an equal mass of other types. The highest value alone then predicts exclusion with vanishing error. Theorem~\ref{thm:main} gives all buyers the same interim menu almost everywhere, so each wins at most \(d/n\) goods in expectation. Across types with a chance to trade, the average probability of winning anything is at most \((d+1)/n\).

Appendix~\ref{app:entry} compares two score fields. Up to a null set, the difference in their divergences identifies the types the highest-value rule misclassifies.

\section{Information about Rival Bids}\label{sec:info}

Proposition~\ref{prop:competition} considers deviations after a buyer sees all rival bids. How much revenue must the seller give up to keep buyers truthful after they see a specified subset of bids? I consider markets with many goods per buyer.

For each buyer \(i\), fix a set \(I_i\) of \(k_i\) rivals whose bids he sees. Let \(J_i\) be his remaining rivals. For every \(i\), type \(x\), report \(r\) and vector of observed bids \(z_{I_i}\), require
\begin{equation}\label{eq:partial}
 \EE\big[U_i(x,x;z_{I_i},X_{J_i})\big]
 \ge \EE\big[U_i(x,r;z_{I_i},X_{J_i})\big],
\end{equation}
where rival bids enter in their original order. The expectation is over the independent truthful bids of \(J_i\). As before, \(U_i\) averages over the lottery. For every report \(r\) and every \(z_{I_i}\), buyer \(i\)'s realized payment must be jointly integrable over the unobserved bids \(X_{J_i}\) and the lottery. These are unilateral comparisons with observed bids held fixed. They allow two buyers to see each other's bids and impose no order of moves.

Buyers decide whether to participate knowing their values, before seeing any rival bids. Let \(R_{\mathcal I}\) be the revenue supremum under interim IR and \eqref{eq:partial} for \(\mathcal I=(I_1,\ldots,I_n)\). Empty observation sets give BIC. Observing every rival gives DSIC.

First measure how far revenue falls short of efficient surplus \(W^*=nd/(n+1)\). The difference between two such shortfalls gives the cost of additional information.

\begin{theorem}[Information about rival bids]\label{mg:th:info}
Let \(\lambda=d/n\to\infty\). For \(0\le k\le n-1\), define \(\sigma_{n,k}>0\) by
\begin{equation}\label{mg:eq:sigma}
 \sigma_{n,k}^2=\frac{2}{(n+1)(2n-k+1)(2n-k+2)} .
\end{equation}
For fixed \(n\) and any choice of the sets \(I_i\),
\begin{equation}\label{mg:eq:info}
 W^*-R_{\mathcal I}\sim\sqrt{d\log\lambda}\sum_{i=1}^n \sigma_{n,k_i}.
\end{equation}
The same formula holds with \(n\) varying if the buyers are partitioned into groups and each buyer sees precisely the bids of the other members of his group. In both cases a deterministic auction with ex post IR and nonnegative payments attains the bound to first order. For arbitrary sets with \(n\) varying, the right side of \eqref{mg:eq:info} remains an asymptotic lower bound on the loss.
\end{theorem}

\subsection{What one more rival costs the seller}

Fix \(n\). Buyer \(i\) may see buyer \(j\)'s bids even if \(j\) never sees \(i\)'s.\footnote{At zero error, the \(k\)-tolerance condition of \citet[Definitions~1 and~4]{LL} requires \eqref{eq:partial} for every set of at most \(k\) rivals. Here each buyer has one specified set \(I_i\).} Changing which \(k\) rivals he observes leaves the leading term unchanged. Giving him information about one more rival, holding all other buyers' information fixed, costs the seller
\[
  \big(\sigma_{n,k+1}-\sigma_{n,k}\big)\sqrt{d\log\lambda}
\]
to first order, for \(k<n-1\). The cost rises with \(k\) because \(\log\sigma_{n,k}\) is strictly increasing and strictly convex in \(k\) by \eqref{mg:eq:sigma}. With at least three buyers the last rival's bids therefore cost more to reveal than the first rival's.

\subsection{Why information is costly}\label{sec:intinfo}

Consider one good sold by second-price auction without a reserve. Let \(X\) be the buyer's value, \(M\) the highest rival bid and \(Z\) the highest of the \(k\) rival bids he observes. Take \(Z=0\) if \(k=0\). His surplus is \(S=(X-M)_+\). Given his value \(x\), it has expectation \(x^n/n\) before he sees any bids. Once he sees all of them he knows \(S\). For any \(k\) his conditional expected surplus is
\[
 f(x,Z)=\EE[S\mid X=x,Z]=\int_Z^{\max\{x,Z\}} t^{\,n-k-1}\dif t .
\]
For \(t>Z\), the integrand is the chance that all unobserved bids fall below \(t\).

Suppose the highest observed bid rises from \(z\) to \(z'>z\). A buyer with \(x\le z\) earns zero either way. A buyer with \(x>z'\) loses \(\int_z^{z'} t^{n-k-1}\dif t\) in expected surplus. A fee depending on the observed bids can offset the change in the mean across types. It leaves the difference between these two types intact.

To separate the two effects, let
\[
 H=f(X,Z)-\EE[S\mid X]-\EE[S\mid Z]+\EE S .
\]
Independence gives \(\EE[H\mid X]=\EE[H\mid Z]=0\). After subtracting \(\EE[S\mid Z]\) from \(f(X,Z)\), the two remaining terms, \(\EE[S\mid X]-\EE S\) and \(H\), are uncorrelated. By Lemma~\ref{mg:lem:variance},
\begin{equation}\label{eq:interaction}
 \sigma_{n,k}^2
   =\EE_Z\Var_X f(X,Z)
   =\sigma_{n,0}^2+\EE H^2 .
\end{equation}
The second term measures how much the observed bids change the return to having a higher value. It explains why conditioning the fee on those bids still leaves the seller facing more variation across buyer types.

\paragraph{An auction attaining the bound.}
Fix \(n\). For each buyer, sum his conditional expected surpluses across goods to obtain \(T(x;Z)=\sum_j f(x_j,Z_j)\). Here \(Z_j\) is the highest bid he sees on good \(j\). A report qualifies if \(T(x;Z)\) covers a fee \(F\) set from the observed bids alone. For each good, find the highest bid among \emph{all} buyers. If the highest bidder qualifies, he wins. Otherwise the seller keeps the good.

Why let a buyer who fails to qualify block another buyer's purchase? This rule leaves a qualifying buyer facing exactly the same competition as in separate second-price auctions. His conditional win probabilities support \(T\) at his report. Below the threshold he wins nothing. Together these allocations support the convex utility \((T-F)_+\). As in \eqref{eq:payment}, the seller collects the required expected payment by charging a fraction of the reported value of the goods delivered.

I set \(F\) below the conditional mean of \(T\) by slightly more than \(\sigma_{n,k}\sqrt{d\log\lambda}\), with a floor of zero. Across values and observed bids, \(T-\EE[T\mid Z]\) has variance \(d\sigma_{n,k}^2\). A margin of just over \(\sqrt{\log\lambda}\) standard deviations makes failure rare enough that the surplus lost from withholding goods is of lower order than the rent.

With many buyers, the seller can often replace a bidder who fails to qualify at little cost. When buyers observe each other within groups, I choose the entrants jointly in each group and award each good to the highest bidder among the entrants.

The seller can also simplify the fee. As \(n\) grows, variation in the conditional mean \(\EE[T\mid Z]\) accounts for only an \(O(1/n)\) share of the variance of \(T\) (Appendix~\ref{mg:sec:groups}). I therefore use one fee per group, subtracting the same margin from the unconditional mean \(d/[n(n+1)]\). The seller chooses the entrants who add the most expected surplus net of these fees, given the competition from other groups. The appendix proves that distributions of competing bids consistent with those choices exist.

\paragraph{Why the seller has to leave this rent.}
A buyer can shade his bids slightly, making reports with low conditional surplus more common. At the lower report he gets the reported type's payoff plus the amount he shaded on each good he wins. Truthfulness must give him at least as much in expectation. The seller could respond by serving these reports less often. But they also occur under truthful bidding, where passing over the highest bidder costs surplus. For fixed \(n\), Appendix~\ref{mg:sec:lower} shows that near the optimum buyer \(i\) must earn at least \(\sigma_{n,k_i}\sqrt{d\log\lambda}\) to first order. For growing \(n\) the bound applies to total rent after summing over buyers.

\subsection{From BIC to DSIC}\label{mg:th:main}

With one buyer per group the seller faces the BIC constraints. With all buyers in one group he faces the DSIC constraints. Substituting \(k_i=0\) and \(k_i=n-1\), respectively, in \eqref{mg:eq:info} gives
\begin{align}
 W^*-\RevB
  &\sim \frac{n}{(n+1)\sqrt{2n+1}}\,\sqrt{d\log\lambda},\label{mg:eq:b}\\
 W^*-\RevD
  &\sim n\sqrt{\frac{2}{(n+1)(n+2)(n+3)}}\,\sqrt{d\log\lambda}.\label{mg:eq:d}
\end{align}
Subtracting the first shortfall from the second gives the bound in Theorem~\ref{thm:scale} for \(\lambda\to\infty\). If \(n\) also grows, both the gap and the BIC shortfall are asymptotic to \(\sqrt{\lambda\log\lambda/2}\). Switching from DSIC to BIC then recovers half the DSIC shortfall.

What if each buyer sees only the other members of his half of the market? Let \(R_2\) be the revenue supremum with two equal groups. Substituting \(k_i=n/2-1\) into \eqref{mg:eq:info} gives
\[
 \frac{\RevB-R_2}{\RevB-\RevD}\longrightarrow\frac13
 \qquad\text{as }n\to\infty,\quad d/n\to\infty .
\]

Where does the shortfall go? For fixed \(n\) with arbitrary observation sets, or for groups with varying \(n\), almost all of it goes to buyers as rent. Any auction within \(o(\sqrt{\lambda\log\lambda})\) of the revenue supremum loses only \(o(\sqrt{\lambda\log\lambda})\) in surplus. For fixed \(n\), buyer \(i\)'s expected rent is then asymptotic to \(\sigma_{n,k_i}\sqrt{d\log\lambda}\) (Corollary~\ref{mg:cor:rent}).

\clearpage
\section{Conclusion}\label{sec:conclusion}

In the opening example, the report that wins good 1 alone against some rival bids must also offer a chance of winning good 2 against others. Otherwise the excluded type, who values good 1 more, would profit by imitating the winner. When rival bids reveal that the choice is between good 1 and nothing, the gains from switching reports sum to the difference in values for good 1. Payments can shift these gains between the two types but leave their sum unchanged. Every optimal BIC auction exhibits such a reversal. More generally, every BIC auction attaining \(\WB(\rho)\) exhibits a reversal for each buyer with \(\rho_i>0\).

Who gains when the seller switches to Bayesian incentives? Starting from any inefficient DSIC auction, the seller can raise his expected revenue and every buyer's ex ante utility (Theorem~\ref{thm:pareto}). Suppose instead that he pursues revenue alone in each class. Let \(d/n\to\infty\), write \(\Delta=\RevB-\RevD\), and take a BIC auction \(M_{\mathrm B}\) and a DSIC auction \(M_{\mathrm D}\) within \(o(\Delta)\) of their respective revenue suprema. By Theorem~\ref{thm:scale} and Corollary~\ref{mg:cor:rent}, each loses only \(o(\Delta)\) in surplus. Since total buyer utility equals surplus less revenue,
\[
 \sum_i\big[\overline U_i(M_{\mathrm D})-\overline U_i(M_{\mathrm B})\big]
    =\Delta+o(\Delta).
\]
To first order, the seller's extra revenue comes from a fall in the buyers' total ex ante utility.

For sufficiently large \(d/n\), a different BIC auction can make the seller and every buyer strictly better off than under \(M_{\mathrm D}\). Indeed, \(M_{\mathrm D}\) is eventually inefficient. An efficient auction earns at most \(R_0\), with \(W^*-R_0=d/(n+1)\), whereas \eqref{mg:eq:d} gives \(W^*-R(M_{\mathrm D})=o(d/n)\). But if each buyer must keep at least his ex ante utility under \(M_{\mathrm D}\), the seller can gain at most \(W^*-W(M_{\mathrm D})=o(\Delta)\).

With a fixed number of goods, the absolute revenue gap vanishes as buyers enter. Yet dominant strategies preserve only about \(22\%\) of the BIC gain over separate sales.

What DSIC auction maximizes revenue in a given finite market? The pair discount in \eqref{eq:discount} captures the leading DSIC gain over separate sales as \(n\) grows at fixed \(d\). Even with two goods the seller must coordinate the menus offered to buyers competing for the same pair. With more goods he must also decide what to offer a buyer who comes close to winning three or more goods at once.

\clearpage
\begingroup
\setstretch{1.04}\footnotesize
\setlength{\bibsep}{3pt plus .5pt}
\phantomsection
\endgroup

\clearpage
\appendix
\setstretch{1.12}\small

\counterwithin{proposition}{section}

\counterwithin{lemma}{section}
\counterwithin{corollary}{section}
\counterwithin{equation}{section}
\setlength{\jot}{4pt}

\section*{Guide to the Appendices}
\addcontentsline{toc}{section}{Guide to the Appendices}

\noindent\hyperref[app:auction]{\textbf{A. The optimal Bayesian auction}}\dotfill\pageref{app:auction}\par
For Theorem~\ref{thm:main}, I select a menu, implement it first with a lottery and then without one, and identify the law that determines the scores. For the uniqueness of interim rents, see also Appendix~\ref{app:welfare}.

\medskip
\noindent\hyperref[app:reports]{\textbf{B. Comparing reports on different rays}}\dotfill\pageref{app:reports}\par
A two-good example shows how an allocation that is monotone along every ray can violate weak monotonicity across rays.

\medskip
\noindent\hyperref[app:welfare]{\textbf{C. Optimal auctions with different costs of rent}}\dotfill\pageref{app:welfare}\par
I construct the scores in Proposition~\ref{prop:weighted} and prove the strict comparison of weighted objectives. Section~\ref{sec:gains} uses this result to prove Theorem~\ref{thm:pareto}.

\medskip
\noindent\hyperref[app:markets]{\textbf{D. Competition and market size}}\dotfill\pageref{app:markets}\par
I bound the gap in Theorem~\ref{thm:scale}, derive the gains in Proposition~\ref{pair:th:main} and study exclusion under entry in Appendix~\ref{app:entry} (Proposition~\ref{prop:entry}).

\medskip
\noindent\hyperref[app:many]{\textbf{E. The cost of observing rival bids}}\dotfill\pageref{app:many}\par
I prove Theorem~\ref{mg:th:info} and complete the comparison in Theorem~\ref{thm:scale} for markets with many goods per buyer.

\medskip
\noindent\hyperref[app:raw]{\textbf{F. Computation and approximation}}\dotfill\pageref{app:raw}\par
I prove the approximation bounds in Propositions~\ref{thm:raw} and~\ref{prop:sharp-grid}, derive the cost of finite allocation levels in Corollary~\ref{cor:finite-levels} and describe how to run the lottery in Section~\ref{sec:implement}.

\medskip
\noindent\hyperref[app:lean]{\textbf{Formal Verification}}\dotfill\pageref{app:lean}\par

\clearpage
\section{The optimal Bayesian auction}\label{app:auction}

\subsection{Selecting a menu for each threshold law}\label{app:fixed}

I solve the single-buyer problem once for all positive rent costs \(r\), including \(r=1\) in \eqref{eq:F} and the buyer-specific costs in Proposition~\ref{prop:weighted}. Until the proof of Lemma~\ref{prop:clear}, set \(k=d+r\). For a threshold law \(\kappa\) put \(C=C_\kappa\) and define
\[
 J_r(v)=\int_K[x\cdot\nabla v-rv]\dif x,\qquad
 E_C(v)=\int_K C(\nabla v)\dif x-J_r(v).
\]
Thus \(J_1=J\). Paying for higher winning probabilities at cost \(C\) leaves the seller the objective \(-E_C\).

\begin{lemma}\label{lem:fixed}
For every \(r>0\) and every \(\kappa\), \(E_C\) has a unique minimizer \(u_{\kappa,r}\) on \(\mathcal U\). It is symmetric across goods, belongs to \(\mathcal U_0\) and varies continuously in the uniform norm as \(\kappa\) varies weakly. For \(w\in\mathcal U_0\),
\begin{equation}\label{eq:rent-stab}
 \|w-u_{\kappa,r}\|_\infty^{d+2}
 \le \frac{2e^r(4d)^{d+1}}{r}\big[E_C(w)-E_C(u_{\kappa,r})\big].
\end{equation}
For each \(j\), \(Q=\partial_j u_{\kappa,r}(X)\) satisfies \(\PP(Q=0)\ge r/k\) and \(Q\le s\) almost surely if \(\supp\kappa\subseteq[0,s]\). Write \(u_\kappa=u_{\kappa,1}\).
\end{lemma}

The reflection argument below gives a smooth approximation to the buyer's rent. A comparison in both directions gives \eqref{eq:rent-stab} even for laws with atoms or gaps in their support.

\subsubsection{A reflected obstacle problem}

Call a law smooth if it has a strictly positive smooth density on \([0,1]\) admitting smooth even reflection at both endpoints. For such a law, extend \(a(p)=\kappa([0,p])\) by \(a(-p)=-a(p)\) and \(a(p+2)=a(p)+2\). Write \(A(p)_j=a(p_j)\), and let \(C_e\) be its primitive with \(C_e(0)=0\). Then \(C_e=C_\kappa\) on \(K\), and \(\lambda I\le DA\le\Lambda I\) for some \(0<\lambda\le\Lambda\). Define
\[
 L_\epsilon(x)=\epsilon\sum_{j=1}^d\log\!
 \sum_{b\in2\mathbb Z}\exp((b x_j-b^2/2)/\epsilon),\qquad 0<\epsilon<1.
\]
This function is smooth and convex. The terms at 0 and 2 and the remaining Gaussian tails give \(0\le L_\epsilon\le d\epsilon\log4\) on \(K\). I seek \(w_\epsilon\) for which \(w_\epsilon-|x|^2/2\) is 2-periodic in each coordinate and
\begin{equation}\label{eq:pde}
 \Div A(\nabla w_\epsilon)=k-r\exp((L_\epsilon-w_\epsilon)/\epsilon).
\end{equation}

Write \(w_\epsilon=|x|^2/2+h\). Over periodic \(H^1\) functions on \([-1,1]^d\), minimize
\[
  \int\left[C_e(x+\nabla h)-C_e(x)-x\cdot\nabla h+rh+
  r\epsilon\exp((L_\epsilon-|x|^2/2-h)/\epsilon)\right]\dif x .
\]
The integrand is periodic. Uniform convexity bounds the gradient terms below by \(\lambda|\nabla h|^2/2\) plus a bounded coefficient times \(\nabla h\). Since \(r>0\), Jensen's inequality for the exponential controls the mean of \(h\) in the negative direction, and the linear term controls it in the positive direction. Weak lower semicontinuity and strict convexity give a unique minimizer. Variations by bounded periodic test functions give \eqref{eq:pde} weakly.

For a bound independent of \(\epsilon\), consider \(v(x)=\sum_j\int_0^{x_j}a^{-1}(t)\dif t\). It satisfies \(A(\nabla v)=x\) and the required periodic condition. Choose \(M\) so that \(v-M\le L_\epsilon\le v+M\), uniformly for \(0<\epsilon<1\). Their divergence is \(d=k-r\), so the two translates are a subsolution and a supersolution. Testing with the truncated positive part of the difference and using monotonicity yields \(v-M\le w_\epsilon\le v+M\).

For fixed \(\epsilon\), local difference quotients give \(w_\epsilon\in W^{2,2}_{\rm loc}\) by uniform ellipticity and the bounded right side. The weak equation for \(z=\partial_jw_\epsilon\) is
\[
 \Div(DA(\nabla w_\epsilon)\nabla z)=
  r\epsilon^{-1}e^{(L_\epsilon-w_\epsilon)/\epsilon}(z-\partial_jL_\epsilon).
\]
The zeroth-order coefficient and known forcing are locally bounded. Interior boundedness and H\"older estimates for this linear equation make the gradient locally H\"older continuous. Schauder estimates then give smoothness \citep{GT}.

Reflection places each face of \(K\) in the interior of the extended domain. Uniqueness gives invariance under coordinate permutations and reflection about zero. The translation law is \(w_\epsilon(x+2z)=w_\epsilon(x)+2z\cdot x+2|z|^2\) for \(z\in\mathbb Z^d\). Hence \(\partial_jw_\epsilon=0,1\) at \(x_j=0,1\), respectively.

To see convexity, suppose the midpoint difference \(w_\epsilon((x+y)/2)-(w_\epsilon(x)+w_\epsilon(y))/2\) takes a positive value. Translate both points to put the midpoint in one period box. The quadratic part sends the difference to minus infinity as \(|x-y|\to\infty\), so a positive maximum is attained.

At such a maximum the gradients at the two ends and the midpoint agree. Differentiating in a common translation gives the midpoint Hessian at most the average of the end Hessians. Tracing against the common matrix \(DA\) gives the same ordering of the left sides of \eqref{eq:pde}. Convexity of \(L_\epsilon\) and strict increase and concavity of \(s\mapsto-r e^{-s/\epsilon}\) give a strictly larger right side at the midpoint than the end average. This contradiction proves convexity.

It follows that \(\nabla w_\epsilon\in K\) on \(K\). From \eqref{eq:pde},
\[
 0\le D^2w_\epsilon\le(k/\lambda)I,\qquad
  w_\epsilon\ge L_\epsilon-\epsilon\log(k/r) .
\]
Take a \(C^1(K)\) subsequential limit \(u_0\) and let \(b=A(\nabla u_0)\). The limit is nonnegative and convex. Its Lipschitz field \(b\) has normal coordinate values 0 and 1 on opposite faces, and
\begin{equation}\label{eq:ob}
 0\le\partial_j b_j,\qquad \Div b\le k,\qquad
 \Div b=k\text{ almost everywhere on }\{u_0>0\}.
\end{equation}
For the last identity the exponential in \eqref{eq:pde} tends uniformly to zero on compact subsets of the positive set. The slack integrates to \(k-d=r>0\), so the zero set \(Z_0\) is nonempty and \(u_0(0)=0\) by monotonicity. On \(Z_0\), the gradient vanishes almost everywhere, as do \(b\) and its derivatives. Thus \(k|Z_0|=r\).

For any nonnegative Lipschitz \(v\) with \(\nabla v\in K\) almost everywhere, the face values of \(b\), integration by parts and Fenchel's inequality give
\begin{equation}\label{eq:fenchel}
 -E_C(v)=\int_K[b\cdot\nabla v-C(\nabla v)]\dif x
 -\int_K(k-\Div b)v\dif x\le\int_K C^*(b)\dif x .
\end{equation}
Here \(C^*(y)=\max_{p\in K}\{p\cdot y-C(p)\}\). Equality holds at \(u_0\) since \(b=A(\nabla u_0)\) and the slack vanishes off \(Z_0\). Strict convexity of \(C\) fixes any minimizing gradient almost everywhere. Adding a constant \(c\) raises \(E_C\) by \(rc\), so \(u_0\) is the unique minimizer and the entire family converges to it.

\subsubsection{Comparing two rents}

Keep the smooth law for now. Take \(w\in\mathcal U_0\) and put \(D(p,y)=C(p)+C^*(y)-p\cdot y\). By \eqref{eq:fenchel}, the loss from using \(w\) is
\begin{equation}\label{eq:rent-gap}
 \ell=E_C(w)-E_C(u_0)=\int_K D(\nabla w,b)\dif x+k\int_{Z_0} w\dif x .
\end{equation}
For \(h=w,u_0\), let \(h^*(p)=\max_{x\in K}\{x\cdot p-h(x)\}\). For \(0<t<1\) put
\[
 h_t(y)=\max_{p\in K}\{y\cdot p-(1-t)h^*(p)-t C(p)\},\qquad
 T_t(x)=(1-t)x+t b(x).
\]
Both \(h^*\) and \(C\) take values in \([0,d]\) on \(K\). Since \(h\) has supporting slopes in \(K\), \(\|h_t-h\|_\infty\le dt\). Choosing \(p=0\) gives \(h_t\ge0\), and strong convexity in the cost gives \(h_t\) a Lipschitz gradient.

At \(y=T_t(x)\), the objective is a weighted average of \(x\cdot p-h^*(p)\) and \(b(x)\cdot p-C(p)\). The slope \(\nabla h(x)\) maximizes the first term. The optimizer of the average must therefore do at least as well on the second, so
\[
 D(\nabla h_t(T_t(x)),b(x))\le D(\nabla h(x),b(x))\quad\text{a.e.}
\]
For \(h=u_0\), the slope \(\nabla u_0(x)\) maximizes both terms at every \(x\). Write \(v_t=(u_0)_t\), so \(\nabla v_t(T_t(x))=\nabla u_0(x)\).

The map \(T_t\) preserves faces and maps \(K\) onto \(K\). Indeed, for interior \(y\), Brouwer's theorem gives a fixed point of \(x\mapsto\Pi_K(x+y-T_t(x))\), where \(\Pi_K\) projects onto \(K\). This point lies off the faces and solves \(T_t(x)=y\). The image is closed. The inverse \(x=(y-tA(\nabla v_t(y)))/(1-t)\) is Lipschitz, so \(T_t\) is bi-Lipschitz.

Put \(b_t=b\circ T_t^{-1}\). Almost everywhere \(Db=DA(\nabla u_0)D^2u_0\) is similar to a positive semidefinite matrix. Its eigenvalues \(\lambda_i\) sum to at most \(k\). The eigenvalues of \(Db_t(T_t(x))\) are \(\lambda_i/(1-t+t\lambda_i)\). By concavity and the arithmetic-geometric mean inequality,
\[
 \Div b_t\le \frac{k}{1+tr/d}\le k-tr,\qquad
 \det DT_t\le(1+tr/d)^d\le e^{tr}.
\]

Take \((h,g)=(w,u_0)\) or \((u_0,w)\) and let \(\xi=(h-g_t)_+\). The fields \(b,b_t\) have identical normal traces. Integration by parts and \(0\le\xi\le h\) give
\[
 \int_K (b-b_t)\cdot\nabla\xi\dif x
 \le -tr\int_K\xi\dif x+k\int_{Z_0}h\dif x .
\]
On \(\{\xi>0\}\) the integrand on the left equals
\[
 D(\nabla h,b_t)+D(\nabla g_t,b)-D(\nabla h,b)-D(\nabla g_t,b_t).
\]
Drop the first two terms. If \(g=u_0\), the last term vanishes. If \(h=u_0\), both \(D(\nabla h,b)\) and \(\int_{Z_0}h\) vanish, and changing variables by \(T_t\) bounds the integral of \(D(\nabla g_t,b_t)\) by \(e^{tr}\int_K D(\nabla w,b)\). Thus \eqref{eq:rent-gap} gives \(tr\int_K\xi\le e^r\ell\) in both orders.

Let \(m=\|w-u_0\|_\infty>0\). Choose the order so \(h-g\) attains \(m\), and set \(t=m/(4d)\). Since \(h-g\) is 1-Lipschitz in each coordinate and \(\|g_t-g\|_\infty\le dt\), we have \(\xi\ge m/2\) on a box of side \(t\) adjoining a maximizer. This proves \eqref{eq:rent-stab}.

\subsubsection{Arbitrary threshold laws}

For any two laws, \(\|C_\kappa-C_\nu\|_\infty\le dW_1(\kappa,\nu)\). The minimizer for one cost therefore incurs a loss of at most \(2dW_1(\kappa,\nu)\) at the other. Smooth laws are dense. For example, take \(Y\sim\kappa\) and an independent standard normal \(N\). Then \(\operatorname{dist}(Y+\sigma N,2\mathbb Z)\) has a smooth law and converges to \(Y\) as \(\sigma\downarrow0\). By \eqref{eq:rent-stab}, smooth approximations to any law give a uniformly Cauchy sequence of rents. Their gradients converge almost everywhere by convexity. Passing to the limit gives optimality and \eqref{eq:rent-stab} for every normalized competitor. Every minimizer is normalized since subtracting its value at zero reduces the cost by \(r\) times that value. This proves uniqueness, symmetry and continuous dependence. Closedness of \(\{0\}\) gives \(\PP(Q=0)\ge r/k\).

If \(\kappa\) is the law of \(sY\) for \(0<s\le1\) and \(Y\) has smooth law \(\nu\), its scalar cost equals \(s c_\nu(p/s)\) up to \(s\) and has slope one thereafter. The field for \(\nu\) supports this cost at the slopes of \(s u_{\nu,r}\). Equality in \eqref{eq:fenchel} and uniqueness give \(u_{\kappa,r}=s u_{\nu,r}\). Approximation extends this conclusion to all \(\nu\). At \(s=0\) the energy is \(\int_K[rv+\sum_j(1-x_j)\partial_jv]\dif x\), minimized uniquely at zero. This proves Lemma~\ref{lem:fixed}.

Return to \(r=1\) and \(k=d+1\).

\subsubsection{Binding supply constraints}

\begin{proof}[Proof of Lemma~\ref{prop:clear}]
Before maximizing over \(v\), the objective in \eqref{eq:F} is affine in \(\kappa\). Both \(H(t)\) and \((p-t)_+\) are 1-Lipschitz in \(t\), so \(F\) is convex and \(2d\)-Lipschitz in the first Wasserstein distance \(W_1\). This distance metrizes weak convergence on \([0,1]\), so compactness gives a minimum.

For laws \(\kappa,\nu\) and \(0<h<1\), let \(\kappa_h=(1-h)\kappa+h\nu\). Evaluating both objectives at \(u_\kappa\) bounds \([F(\kappa_h)-F(\kappa)]/h\) from below by \(d\int D_\kappa\dif(\nu-\kappa)\). Using \(u_{\kappa_h}\) gives the upper bound \(d\int D_{\kappa_h}\dif(\nu-\kappa)\).

As \(h\) tends to zero, Lemma~\ref{lem:fixed} gives \(u_{\kappa_h}\to u_\kappa\) uniformly. At interior differentiability points of the limit, left and right secants bound each slope and force it to converge. Thus \(D_{\kappa_h}(t)\to D_\kappa(t)\) for each \(t\). Bounded convergence gives
\begin{equation}\label{eq:direction}
 \left.\frac{d}{dh}F(\kappa_h)\right|_{h=0+}=d\int D_\kappa\dif(\nu-\kappa).
\end{equation}
At a minimizer the derivative is nonnegative. Taking \(\nu=\delta_t\) gives \(D_\kappa(t)\ge\int D_\kappa\dif\kappa\) for every \(t\), with equality on \(\supp\kappa\) by continuity. If the right endpoint of the support were \(s<1\), Lemma~\ref{lem:fixed} would give \(D_\kappa(s)=H(s)>0=D_\kappa(1)\). Hence the endpoint is 1 and the minimum slack is zero.

Zero slack on the support gives \(J(u_\kappa)=F(\kappa)\). Take another minimizer \(\nu\). Since \(u_\kappa\) satisfies all the supply constraints, its objective at \(\nu\) is at least \(J(u_\kappa)=F(\nu)\). Hence \(u_\kappa=u_\nu\) by Lemma~\ref{lem:fixed}.
\end{proof}

\subsection{Delivering the menu and ranking the buyers}\label{app:delivery}

Fix a minimizing law \(\kappa\) and a good \(j\). Put \(Q=q_j(X)\) and let \(Y_0=T^{n-1}\) for a uniform draw \(T\).

\begin{lemma}\label{lem:lottery}
There is a lottery for one copy of good \(j\) that gives each buyer his promised probability \(q_j(x)\) at every report \(x\).
\end{lemma}

\begin{proof}[Proof of Lemma~\ref{lem:lottery}]
By \eqref{eq:H} and Lemma~\ref{lem:fixed}, \(D_\kappa'(0+)=-\PP(Q=0)<0\). Since \(D_\kappa\ge0\), we have \(D_\kappa(0)>0\), or \(\EE Q<1/n\). Raise the low probabilities to a floor \(a>0\) such that \(\EE\max(Q,a)=1/n\). The floor exists and is unique since the expectation is continuous, increases at rate at least \(\PP(Q=0)\), and reaches 1 at \(a=1\). Let \(\mu\) be the law of \(\widehat Q=\max(Q,a)\). Then \(P_0(t)=\EE\pos{\widehat Q-t}\le H(t)\) by \eqref{eq:clear} for \(t\ge a\) and by \(P_0(t)=1/n-t\) for \(t<a\). Thus \(\widehat Q\) lies below \(Y_0\) in convex order. A martingale coupling exists by \citet{Strassen}.

Starting at any \(z\in[0,1]\), run a sequence of mean-preserving lotteries as in \citet{CW}. At stage \(l\ge1\), set \(h=2^{-l}\) and visit \(r=h,2h,\ldots,1-h\) in turn. Let \(P\) be the current curve of expected excess when the initial law is \(\mu\). For each visit \((l,r)\), use a deterministic rational estimate of \(H(r)-P(r)\) within \(h\), retaining that decision when computing longer prefixes. If the estimate is at most \(2h\), skip this point.

If the estimate exceeds \(2h\), the tangent \(L(t)=H(r)+H'(r)(t-r)\) lies above \(P\) at \(r\) and strictly below \(P=H\) at 0 and 1 by strict convexity of \(H\). By convexity of \(P\), the set where \(L>P\) is an interval \((b,c)\) with \(0<b<r<c<1\).

Replace each draw \(y\in(b,c)\) by \(c\) with probability \((y-b)/(c-b)\) and by \(b\) otherwise. This preserves its mean. The new curve agrees with \(P\) outside \((b,c)\) and is linear inside, so it equals \(\max(P,L)\). Whether we skip \(r\) or make the replacement, the gap at \(r\) is now at most \(3h\) and never increases. Both curves are 1-Lipschitz, so after stage \(l\),
\begin{equation}\label{eq:sweep}
 0\le H(t)-P_l(t)\le 5\,2^{-l}\quad(0\le t\le1).
\end{equation}
For every starting value \(z\), the resulting bounded martingale converges to a priority with mean \(z\). The finite transitions are measurable, so taking limits on convergent paths gives a measurable kernel \(K_\infty(z)\). When the starting law is \(\mu\), the priority has law \(\Law(Y_0)\) by \eqref{eq:sweep}, since expected excess at all thresholds determines the law.

For each buyer \(i\), independently draw a priority from \(K_\infty(z_i)\), where \(z_i=\max(q_j(x_i),a)\). Select the highest priority, breaking ties by buyer index. Deliver the good to the selected buyer with probability \(q_j(x_i)/z_i\). Truthful rivals draw independent priorities with the continuous law of \(Y_0\). Thus at every report \(x_i\), buyer \(i\) ranks first with probability \(z_i\) and receives the good with probability \(q_j(x_i)\).
\end{proof}

\subsubsection{The score distribution}

For a minimizing law \(\kappa\), let \(G(t)=\kappa([0,t])\) and \(Q=q_j(X)\). I first relate the distribution of \(Q\) to the weights on the supply constraints. I then use the binding constraints to show why the highest scores win.

\begin{lemma}\label{lem:occupation}
For every law \(\kappa\) and each coordinate \(j\),
\(\Law(Q_\kappa)\ge\kappa/k\).
\end{lemma}
\begin{proof}
First take a positive smooth density with a smooth even extension at the endpoints. Appendix~\ref{app:fixed} constructs the corresponding continuously differentiable rent. On almost every line parallel to axis \(j\), \(q_j\) rises continuously from 0 to 1 and \(b_j(x)=\kappa([0,q_j(x)])\) rises at rate at most \(k\).

Fix \(0\le r<s\le1\). On any such line, \(b_j\) rises by \(\kappa((r,s))\) between the last point where \(q_j=r\) and the first where \(q_j=s\). Hence the part of the line with \(r<q_j<s\) has length at least \(\kappa((r,s))/k\). Integrating over lines proves the inequality on intervals and hence on Borel sets.

Approximate any law by such smooth laws. Uniform convergence of rents implies almost sure convergence of the slopes. Testing against nonnegative continuous functions gives the result.
\end{proof}

Now let \(\kappa\) minimize \(F\). At every \(t\in(0,1)\cap\supp\kappa\), the convex function \(t\mapsto\EE\pos{Q-t}\) touches \(H\) from below. Its left and right derivatives, \(-\PP(Q\ge t)\) and \(-\PP(Q>t)\), must both equal \(H'(t)\). Thus
\begin{equation}\label{eq:contact}
 \PP(Q=t)=0,\qquad \PP(Q\le t)=t^{1/(n-1)} .
\end{equation}
Also \(\PP(Q=1)\le\lim_{t\uparrow1}H(t)/(1-t)=0\), and \(D_\kappa(0)>0\) by the proof of Lemma~\ref{lem:lottery}. Thus \(0\notin\supp\kappa\), and Lemma~\ref{lem:occupation} rules out atoms of \(\kappa\). By \eqref{eq:contact} and \(\PP(Q=0)\ge1/k\), the support lies in \([k^{-(n-1)},1]\). For support points \(r<s\),
\[
 G(s)-G(r)\le k\PP(r<Q\le s)
 =k\big(s^{1/(n-1)}-r^{1/(n-1)}\big)
 \le \frac{k^{n-1}}{n-1}(s-r).
\]
Both the power bound and the Lipschitz bound for \(G(s)-G(r)\) extend to \(0\le r<s\le1\), since \(G\) is constant on each interval outside \(\supp\kappa\).
By \eqref{eq:clear}, \(1\in\supp\kappa\). Hence \(G(p)<1\) for \(p<1\), so \(\beta_j(X)<1\) almost surely. On \(Z\), zero is a supporting slope and has least norm. Thus every score there equals \(G(0)=0\).

Approximate \(\kappa\) by the smooth laws in the proof of Lemma~\ref{lem:occupation}. Their distribution functions converge uniformly to \(G\) since \(\kappa\) has no atoms. At a given report the approximating rents may converge even when their slopes do not. Appendix~\ref{app:regular} uses secants to show that the \emph{scores} converge uniformly on the closed cube, for every choice of supporting slopes in \(K\).

Thus \(\beta_j\) is continuous and inherits the face values, monotonicity, and Lipschitz bound in \(x_j\). On compact subsets of \(\{u>0\}\) the approximating rents are eventually positive, so their scores have divergence \(k\) there. Integration by parts passes this identity to the limit. On \(Z\) the scores vanish, so each \(\partial_j\beta_j\) vanishes almost everywhere there. Integrating over the cube gives \(k(1-|Z|)=d\), by the face values. This proves \eqref{eq:div} and Lemma~\ref{cor:field}.

\subsection{Regularity at each report}\label{app:regular}

Put \(L_G=k^{n-1}/(n-1)\) and \(C=2(k+dL_G)\).
To compare scores from different supporting slopes, restrict two convex rents \(f,v\) to a coordinate line. Suppose \(\|f-v\|_\infty\le e\) and let \(p_f,p_v\) be supporting slopes in \([0,1]\). For \(s,s+h\in[0,1]\), \(h>0\), the supporting inequalities give
\[
 p_v(s)\le \frac{v(s+h)-v(s)}h
 \le \frac{f(s+h)-f(s)}h+\frac{2e}h
 \le p_f(s+h)+\frac{2e}h .
\]
The backward secant gives \(p_v(s)\ge p_f(s-h)-2e/h\) when \(s-h\ge0\). For any continuous distribution function \(G\) on \([0,1]\), write \(\omega_G\) for its modulus of continuity. Suppose \(G(p_f)\) is uniformly within \(\alpha\) of a \(k\)-Lipschitz function \(b\) on the line, with \(b(0)=0,b(1)=1\). Monotonicity gives
\begin{equation}\label{eq:raw-secant}
 |G(p_v(s))-b(s)|\le kh+\alpha+\omega_G(2e/h) .
\end{equation}
When \(s+h>1\), use \(G(p_v(s))\le1=b(1)\) for the upper bound. When \(s-h<0\), use the lower bound 0. For a minimizing law, \(\omega_G(z)\le L_G z\) by the contact bound.

Apply \eqref{eq:raw-secant} to the reflected approximations of Appendix~\ref{app:fixed}. Their rents converge uniformly to \(u\), and their distribution functions converge uniformly to \(G\) because \(\kappa\) has no atoms. Their own-coordinate scores have Lipschitz constant \(k\) and the two stated boundary values. At fixed \(h>0\), both \(e\) and \(\alpha\) tend to zero uniformly over coordinate lines. Letting \(h\downarrow0\) proves uniform convergence of the fields on the closed cube, for every selection of supporting slopes of \(u\).

It follows that \(\beta_j\) is \(k\)-Lipschitz in coordinate \(j\) and has the same two boundary values. Relabeling the symmetric rent gives another such selection. Its scores therefore agree at every report after the same relabeling.

For \(x,y\in K\) at distance \(r=\|x-y\|_\infty\), compare the two coordinate lines through them. Their rents differ by at most \(dr\) at equal own coordinates. Applying \eqref{eq:raw-secant} with \(\alpha=0\) and moving the own coordinate by at most \(r\) gives
\[
 |\beta_j(x)-\beta_j(y)|\le k(r+h)+2L_G dr/h .
\]
Taking \(h=\sqrt r\) for \(0<r\le1\) gives
\begin{equation}\label{eq:grid-reg}
 |\beta_j(x)-\beta_j(y)|\le C\sqrt{\|x-y\|_\infty}.
\end{equation}

\subsection{Why the threshold law is unique}\label{app:unique}

Near a coordinate axis all but one score are small. Along the remaining coordinate, a smooth approximation takes the buyer through the entire range of winning probabilities. This observation gives a bound on the error in a trial law and, at zero error, uniqueness.

\begin{proof}[Proof of uniqueness of the threshold law in Theorem~\ref{thm:main}]
Fix any minimizing law \(\kappa\), let \(G\) be its distribution function and write \(u=u_\kappa\), \(\beta=G(q)\), \(Z=\{u=0\}\) and \(V=J(u)=F(\kappa)\). Take any law \(\nu\) with \(F(\nu)-V\le\delta\), where \(\delta>0\). Since all supply slacks at \(u\) are nonnegative, the value at \(u\) in \eqref{eq:F} for \(\nu\) is at least \(J(u)\). Thus \(E_{C_\nu}(u)-E_{C_\nu}(u_\nu)\le\delta\). Applying \eqref{eq:rent-stab} with \(r=1\) and \(2e<6\) gives, for \(v=u_\nu\),
\begin{equation}\label{eq:rent-modulus}
 \|u-v\|_\infty\le M_\delta=\bigl[6(4d)^{d+1}\delta\bigr]^{1/(d+2)} .
\end{equation}

First let \(\nu\) be smooth as in Appendix~\ref{app:fixed}. Put \(p=\nabla v\), \(a=G_\nu(p)\) and \(Z_v=\{v=0\}\), where \(G_\nu\) is the trial distribution function.
Suppose \(0<M_\delta<1/4\). Write \(H_v=D^2v\), \(f=G_\nu-G\), \(z_j=f(p_j)\) and \(\Phi(p)=\sum_j\int_0^{p_j} f(t)\dif t\). Apply \eqref{eq:raw-secant} to \(u,v\) with step \(\sqrt{M_\delta}\). This gives, component by component,
\[
 |a_j-\beta_j-z_j|=|G(p_j)-\beta_j|\le E_0=(k+2L_G)\sqrt{M_\delta}.
\]
The Lipschitz constant here is that of the optimal distribution function \(G\), which is fixed as the trial law varies.

Set \(I=\int_K z^\top H_v z\dif x\). Since \(\nabla[\Phi(p)]=H_v z\) almost everywhere, integration by parts along each coordinate gives
\[
 \int_K(a-\beta)^\top H_v z\dif x
 =k\int_K(\one_{Z_v}-\one_Z)\Phi(p)\dif x\le kd M_\delta .
\]
Indeed \(p=0\) almost everywhere on \(Z_v\) and \(-\Phi(p)\le\sum_jp_j\). On each coordinate line, \(Z\) is an initial interval if nonempty. There \(0\le v\le M_\delta\), so integrating the own derivative along the interval gives at most \(M_\delta\). Also \(\int_K\operatorname{tr} H_v\dif x=d\) by the face values of \(p\). Cauchy--Schwarz for the positive semidefinite Hessian gives \(I\le kdM_\delta+dE_0\sqrt I\), hence \(I\le2kdM_\delta+d^2E_0^2\).

Consider the strip \(x_i\le r\) for all \(i\ne j\). For these \(i\), \(|z_i|\le2kr+E_0\) by the own-coordinate bounds on \(a_i,\beta_i\). Integrating \(z_j^2(H_v)_{jj}\) first along coordinate \(j\) integrates \(f^2\) from 0 to 1, since \(p_j\) rises from 0 to 1. The integral of the trace on the strip is at most \(dr^{d-2}\), by integrating each diagonal entry along its own coordinate. Write \(z_j e_j=z-(z-z_je_j)\) and bound its quadratic form by twice the sum of the two quadratic forms on the right. This gives
\[
 r^{d-1}\int_0^1 f(t)^2\dif t\le 2I+2d^2(2kr+E_0)^2r^{d-2}.
\]
Take \(r=M_\delta^{1/d}\ge\sqrt{M_\delta}\). It follows that
\[
 \int_0^1 f(t)^2\dif t\le C_1M_\delta^{1/d},\qquad
 C_1=4kd+2d^2(k+2L_G)^2+2d^2(3k+2L_G)^2.
\]
The same integral bound holds for any law with \(F(\nu)-V\le\delta\) and \(0<M_\delta<1/4\). Approximate it by smooth laws. The hinge costs converge uniformly and \(H\) is continuous, so \(F\) converges. Increase \(\delta\) by a vanishing amount if needed and use almost everywhere convergence of the distribution functions.

If the two distribution functions differ by \(a_0>0\) at a point, monotonicity of \(G_\nu\) and the Lipschitz bound on \(G\) preserve at least half that difference over a one-sided interval of length \(a_0/(2L_G)\). Take the interval to the right for \(G_\nu>G\) and to the left otherwise. The endpoint values of \(G\) ensure room. Thus
\begin{equation}\label{eq:law-modulus}
 \|G_\nu-G\|_\infty\le\gamma_\delta,\qquad
 \gamma_\delta=
 \begin{cases}
  (8L_G C_1 M_\delta^{1/d})^{1/3},& M_\delta<1/4,\\
  1,& M_\delta\ge1/4.
 \end{cases}
\end{equation}
If \(\nu\) also minimizes \(F\), let \(\delta\downarrow0\). Then \(G_\nu=G\), proving uniqueness and extending both estimates to \(\delta=0\).
\end{proof}

\subsection{A deterministic implementation}\label{app:draw}

\begin{proof}[Proof of deterministic implementation in Theorem~\ref{thm:main}]
Take the allocation lottery from Section~\ref{sec:implement}. Symmetrize over buyers and goods, which preserves the canonical interim probabilities \(q(x)\). Write \(p_A\) for the probability of each feasible assignment \(A\), including assignments that withhold goods. Consider symmetric kernels \(h\) with \(h_A\ge0\), \(\sum_A h_A=1\) and
\begin{equation}\label{pu:eq:marginals}
  \int_{K^{n-1}} h_A(x_i,x_{-i})\dif x_{-i}
     =\int_{K^{n-1}} p_A(x_i,x_{-i})\dif x_{-i}
     \quad\text{for all }i,A\text{ and a.e. }x_i.
\end{equation}
These conditions define a nonempty weak-star compact convex subset of a finite product of unit balls of \(L^\infty\). Indeed, \(p\) belongs to this set, and one tests \eqref{pu:eq:marginals} against integrable functions of \(x_i\). Take an extreme point.

If it randomizes on a set of positive volume, two assignments \(A,B\) both have probability above some \(\epsilon>0\) on a set \(E\) of positive volume. Restrict \(E\) to a box disjoint from all its nontrivial images under buyer and good permutations, retaining positive volume. A countable collection of such boxes covers the profiles with all coordinates distinct, a set of full measure.

Take small nonzero translations \(v_1,v_2\), each in one coordinate of the indicated buyer's report. Continuity of translation in \(L^1\) gives a positive-volume set \(D\) such that
\[
  D,\quad D+v_1,\quad D+v_2,\quad D+v_1+v_2
\]
all lie in \(E\). Shrink \(D\) to have diameter less than both translation lengths, keeping positive volume. The four sets are disjoint. Give them signs \(+,-,-,+\) and set the signed function \(H\) to zero elsewhere. Conditional on buyer 1's report, the terms cancel in pairs along \(v_2\). Conditional on any other buyer's report, they cancel along \(v_1\).

Add \(\epsilon H\) to \(h_A\) and subtract it from \(h_B\), copying the change to the disjoint images with the corresponding permutations of assignments. Either sign preserves symmetry, feasibility and \eqref{pu:eq:marginals}, contradicting extremality.

The kernel is deterministic almost everywhere. Take a Borel representative and withhold all goods on the invariant null set generated by any failures of feasibility, symmetry or determinism. By \eqref{pu:eq:marginals}, the resulting rule delivers each buyer's interim probabilities at almost every report.

Let \(N\) be the common null set of own reports at which the promised interim probabilities fail, enlarged to be invariant under the good permutations. If exactly one buyer \(i\) reports a point \(x\in N\), allocate good \(j\) to that buyer when \((\max_{\ell\ne i}x_{\ell j})^{n-1}\le q_j(x)\) and otherwise withhold it. If two or more reports lie in \(N\), withhold everything. Against truthful rivals the displayed power is uniform and the other exceptional reports occur with probability zero. The resulting deterministic rule is symmetric and delivers the promised probabilities at every report.

Charge the fraction in \eqref{eq:payment} of the reported value of the bundle delivered. Since \(0\le u(x)\le x\cdot q(x)\), payments are nonnegative, respect ex post IR and have the prescribed interim means even when \(x\cdot q(x)=0\). Preserving interim probabilities preserves the expected score assigned on each good. Hence a positive maximum score still wins almost surely.
\end{proof}

\paragraph{Other interim menus.}
For any BIC, interim IR auction, start with its own allocation lottery and omit the symmetry conditions and permutation copies. Repair the exceptional reports using a separate null set \(N_i\) and menu \(q_i\) for each buyer. Put \(b_i=v_i(0)\). Apply the same payment rule to \(v_i-b_i\), then rebate \(b_i\) to buyer \(i\) at every profile. This preserves \(q_i(x)\) and \(P_i(x)\) at every report and gives ex post IR. If all \(b_i=0\), all payments are nonnegative.

\clearpage
\section{Comparing reports on different rays}\label{app:reports}

Consider the virtual VCG rule in \citet[Section~4.2]{Adachi} with two buyers and two goods. For independent uniform values on \([0,1]\), equations (8), (9), and (13) there give the virtual value of a nonzero report \(x\) as
\[
 R(x)=\tfrac12\bigl(3-\|x\|_\infty^{-2}\bigr)x.
\]
On any ray \(x=\alpha s\) with \(s\) a nonnegative unit vector and \(\alpha>0\), the coefficient on \(s\) is \((3\alpha-1/(\alpha\|s\|_\infty^2))/2\). It increases strictly with \(\alpha\), as required by Condition~1. Holding the rival's bid fixed, the chance of winning each good with \(s_j>0\) is therefore nondecreasing along the ray. This gives (17). Lemma~1(b) there covers the origin.

Fix the rival's bid at \(z=(0.2,0.9)\) and compare \(x=(0.4,0.8)\) with \(y=(0.5,0.2)\). Then
\[
 R(x)=\left(\frac{23}{80},\frac{23}{40}\right),\quad
 R(y)=\left(-\frac14,-\frac1{10}\right),\quad
 R(z)=\left(\frac{143}{810},\frac{143}{180}\right).
\]
At \(x\) the buyer wins only the first good, and at \(y\) he wins neither. For the allocation \(a(r,z)\) this gives
\[
 (x-y)\cdot\bigl(a(x,z)-a(y,z)\bigr)=x_1-y_1=-0.1.
\]

Weak monotonicity in \citet[equation~(16)]{Adachi} requires this expression to be nonnegative. Monotonicity on all rays from the origin, as in (17), leaves the comparison of these two reports on different rays unrestricted. All the score comparisons are strict, so the violation persists on an open set of triples.

\clearpage
\section{Optimal auctions with different costs of rent}\label{app:welfare}\label{app:weights}

When buyers have different costs of rent, a single price schedule for winning probabilities need no longer clear the market. I first solve each buyer's menu problem at a given schedule. I then choose the schedules jointly so that the seller can deliver the promised probabilities and assign each good to a buyer with the highest score whenever that score is positive.

\subsection{One buyer}

For \(v\in\mathcal U\), integration by parts gives the following expression for the functional of Appendix~\ref{app:fixed}, also at \(r=0\).
\[
 J_r(v)=\sum_j\int_{x_j=1} v\dif S-(d+r)\int_K v\dif x .
\]

Let \(G:[0,1]\to[0,1]\) be continuous, nondecreasing with \(G(0)=0\), \(G(1)=1\). Set
\[
     C_G(p)=\sum_j\int_0^{p_j}G(t)\dif t .
\]
Think of \(G(p_j)\) as the score needed for winning probability \(p_j\). When applied to a vector \(G\) acts coordinatewise.

\begin{lemma}[Scores for a given schedule]\label{w:lem:one}
For \(r>0\) there is \(u\in\mathcal U_0\) maximizing \(J_r(v)-\int C_G(\nabla v)\). The score \(\beta=G(\nabla u)\) has a continuous version on \(K\). Write \(k=d+r\) and \(Z=\{u=0\}\). Then
\begin{align}
  &0\le\beta_j(x)\le x_j,\quad \beta_j|_{x_j=1}=1,\quad
      0\le\partial_j\beta_j\le k,\quad
     \Div\beta=k\one_{K\setminus Z},\label{w:eq:score}\\
  &\beta|_Z=0,\qquad |Z|=r/k,\qquad
  G(p)=\beta(x)\quad(p\in K\cap\partial_Ku(x)). \label{w:eq:score2}
\end{align}
Own-coordinate derivatives are weak derivatives and the bounds hold also as increment bounds on each line. For every \(v\in\mathcal U\),
\begin{equation}\label{w:eq:identity}
  J_r(v)=\int_K\beta\cdot\nabla v\dif x-k\int_Zv\dif x.
\end{equation}
The maximizer is unique. Both \(u\) and \(\beta\) are symmetric across goods and depend continuously in uniform norm on \(G\) for fixed \(r\). For \(r=0\) take \(\beta(x)=x\) and, when \(G\) is strictly increasing, \(u(x)=\sum_j\int_0^{x_j}G^{-1}(z)\dif z\).
\end{lemma}

\begin{proof}
For \(r>0\), apply Lemma~\ref{lem:fixed} to the law with distribution function \(G\). First suppose this law is smooth as in Appendix~\ref{app:fixed}. The construction there gives all the field identities and boundary values, leaving the upper bound by the bid to prove.

For the comparison with raw bids put \(z=(\beta_j-x_j-\delta)_+\) for \(\delta>0\). Its support stays away from both \(j\)-faces and from the zero set by the boundary values and the zero slopes in the latter set. The zero slopes there also follow by continuity and convexity of the zero set of positive volume. Differentiate the constant divergence weakly along \(j\), using the constant normal data at all other faces. Testing against \(z\) gives
\[
 0=\int_K\sum_l\partial_j\beta_l\,\partial_l z
   =\int_K\sum_l\frac{G'(\partial_l u)}{G'(\partial_j u)}
                    |\partial_l z|^2+\int_K\partial_j z .
\]
This test follows first by integration by parts with smooth tests away from the zero set and the \(j\)-faces, then by approximation in \(H^1\). The last integral is zero. Hence \(z=0\), proving \(\beta_j\le x_j\).

Now approximate continuous \(G\) uniformly by such smooth schedules. By Lemma~\ref{lem:fixed} the rents converge uniformly to the unique maximizer \(u\). Apply \eqref{eq:raw-secant} to their coordinate lines, taking \(\alpha\) equal to the uniform error in the schedule. Letting that error tend to zero and then \(h\downarrow0\) proves uniform convergence of the fields to \(G(p)\) for every choice \(p\in K\cap\partial_K u(x)\). This gives continuity, symmetry, the face values, the bound by the bid and the own-coordinate increment bounds. Taking \(p=0\) on \(Z\) gives \(\beta|_Z=0\).

On compact subsets of \(\{u>0\}\) the approximating rents are eventually positive, so their divergence identity passes to the limit weakly. On \(Z\) each own derivative vanishes almost everywhere. Integrating gives \(k(1-|Z|)=d\), and integration by parts gives \eqref{w:eq:identity}. The same secant estimate gives continuous dependence of the scores on \(G\). At \(r=0\) and strictly increasing \(G\), the stated rent maximizes \(x\cdot p-C_G(p)\) pointwise in its slope.

\end{proof}

\subsection{Clearing a market with different weights}\label{w:sec:clear}

Buyers with different costs of rent may face different schedules. I first let the seller award the good with probabilities that vary continuously with the scores below one. In the limit all the probability goes to buyers with the highest score whenever it is positive.

For integers \(m\ge2\) write \(g(t)=t/(1-t)\) on \([0,1)\) and put
\[
  A_i^m(t_1,\ldots,t_n)=
      \frac{g(t_i)^m}{m^{-m}+\sum_l g(t_l)^m}.
\]
At scores of one, divide the good equally among those with score one. These probabilities are feasible. Use as candidate score laws the compact convex set of probability measures on \([0,1]\) stochastically dominated by uniform. In particular there is no atom at one. Given a vector of such laws \(\mu_l\), take independent \(B_l\sim\mu_l\). For buyer \(i\) define
\[
   F_i^m(t)=\EE A_i^m(t,B_{-i}),\qquad G_i^m=(F_i^m)^{-1}
\]
with \(t\) in slot \(i\). The function \(F_i^m\) is continuous strictly increasing from zero to one. For each fixed \(m\) it is continuous in the input laws in uniform norm. In fact for each fixed \(t\) the integrand is continuous almost surely in the limiting vector by absence of mass at one. Pointwise convergence of monotone functions to a continuous function on a compact interval gives uniform convergence. Inversion is continuous here by strict increase.

For each \(i\) apply Lemma~\ref{w:lem:one} at \(r=\rho_i\) and \(G_i^m\). Return the law of the first component of \(\beta_i^m(X_i)\), the same on every good. This is a continuous self-map of the product of the candidate sets since \(\beta_{ij}^m\le x_{ij}\). The Schauder--Tychonoff fixed point theorem in the weak topology on measures gives a fixed point. At this point assign every good according to \(A^m\) on the buyers' scores. The interim allocation to buyer \(i\) at \(x\) is exactly
\[
  q_i^m(x)=F_i^m(\beta_i^m(x))\in\partial_Ku_i^m(x)
\]
componentwise, by independence and Lemma~\ref{w:lem:one}. A supporting slope in \(K\) exists at each point by interior limits. The proportional payments in \eqref{eq:payment}, applied to each buyer's own menu, implement the normalized rents with nonnegative payments and ex post IR.

Take a sequence of fixed points with \(m\to\infty\) and a subsequence on which the laws converge. Each law on coordinate \(j\) dominates \(1/(d+\rho_i)\) times Lebesgue measure, by the own Lipschitz bound and endpoint values on every line. This holds for \(\rho_i=0\) as well since then \(\beta_i^m=x\). The property passes to the limit.

In particular the maximum of the independent limiting rival scores has full support \([0,1]\). Write \(F_i\) for its distribution function. Its quantile \(G_i\) is continuous on \([0,1]\), with endpoint values zero and one. Explicitly for \(p>0\) take \(\inf\{b:F_i(b)\ge p\}\) and set \(G_i(0)=0\).

At any interior continuity point \(t\) of \(F_i\), \(F_i^m(t)\to F_i(t)\) along this subsequence. Couple each rival score to its limit by a common quantile draw, independently across rivals. When the limiting maximum is strictly on either side of \(t\), the ratio formula tends to the corresponding zero or one. This proves the convergence. Consequently \(G_i^m\to G_i\) uniformly. To see this, bracket a quantile by nearby continuity points whose distribution function values straddle \(p\), using full support. Use only the upper bracket if \(G_i(p)=0\) and only the lower one if \(G_i(p)=1\). Then use monotonicity and continuity of the limiting quantile.

For positive weights the rents and scores converge uniformly by the lemma. For zero weights \(\beta_i=x\), and the limiting normalized rent is
\[
                  u_i(x)=\sum_j\int_0^{x_j} F_i(t)\dif t
\]
by dominated convergence. The limiting score laws are therefore exactly the laws of \(\beta_i(X_i)\) for all buyers.

Pass to a weak-star subsequential limit \(a\) of the bounded allocations on the full profile space. The gradients of the interim rents converge almost everywhere, so \(\EE_{-i}a_i(x,X_{-i})=\nabla u_i(x)\) almost everywhere, and feasibility passes to the limit.

To implement the menu at every report, take a Borel representative and withhold all goods on the null set where feasibility fails. At exceptional own reports where the average fails to support the utility, select a supporting vector in \(K\). If there is exactly one such buyer, give him the probabilities in this vector and allocate nothing to his rivals. With two or more exceptional reports withhold everything. These sets and a minimum-norm selection of supporting slopes are measurable by the continuous utilities and the closed inequalities over a countable dense set. The repair preserves all interim allocations at ordinary reports. Use the same proportional payments as above.

\paragraph{Compactness.}
The same limit argument shows that pairs of surplus and total buyer utility from BIC auctions with normalized rents form a compact set. From any sequence, extract uniformly converging rents by normalization and the common Lipschitz bound. At each interior differentiability point of the limit, the supporting allocations converge to its gradient, so payoffs converge by bounded convergence. The feasible allocations on the full profile space have a weak-star converging subsequence by separability of \(L^1\). Testing against indicators of sets of one buyer's reports identifies the limiting interim allocations almost everywhere. The repair above implements the limit.

\paragraph{Optimality.}
For almost every profile the limiting allocation \(a\) constructed from the fixed points assigns a good to a highest score whenever its maximum is positive. Indeed the assignment to strictly lower scores tends to zero and the total assignment tends to one at a positive maximum, by uniform convergence of the score maps and the ratio formula. Bounded convergence on these sets passes the properties through weak-star convergence. This gives
\begin{equation}\label{w:eq:weighted}
 \WB(\rho)=\EE\sum_j\max_i\beta_{ij}(X_i).
\end{equation}
For an upper bound apply \eqref{w:eq:identity} to each buyer's interim rent and use feasibility, taking \(\beta_i=x\) directly at a zero weight. The constructed auction reaches the bound since \(u_i\) vanishes on its own exclusion set and allocation maximizes the score sum. All constructed rents vanish at zero, so Appendix~\ref{app:draw} gives a deterministic implementation with the same objective, nonnegative payments and ex post IR. For any other optimum the highest-score condition holds almost surely and each positive-cost buyer's rent is zero on \(Z_i\).

\subsection{Which features do all optima share?}\label{w:sec:shared}

For any optimal allocation and almost every \(x\) the highest-score condition forces
\[
 F_i(\beta_{ij}(x)-)\le q_{ij}(x)\le F_i(\beta_{ij}(x)).
\]
At a score of zero the lower endpoint means zero. Independence of rival scores justifies both bounds, including when a tie can occur. Since \(F_i\) has full support this implies \(G_i(q_{ij}(x))=\beta_{ij}(x)\).

For \(\rho_i>0\), optimality gives \(v_i(0)=0\) and \(v_i=0\) almost everywhere on \(Z_i\), hence everywhere on this convex set of positive volume by continuity. Since \(G_i(\nabla v_i)=\beta_i\) almost everywhere, \(\nabla v_i\) maximizes \(\beta_i\cdot p-C_{G_i}(p)\) pointwise almost everywhere. By \eqref{w:eq:identity}, \(v_i\) therefore solves the single-buyer problem. Lemma~\ref{w:lem:one} identifies the rent at every type and hence the interim allocation and payment almost everywhere. On \(Z_i\) the gradients vanish almost everywhere. Outside \(Z_i\) a zero gradient would give a global minimum by convexity. When the cost of rent is zero, the buyer wins each good with positive probability for almost every own type by full support and \(\beta_i=x\). This proves \eqref{eq:mass}.

\subsection{The weighted revenue comparison}

\begin{proof}[Proof of Proposition~\ref{prop:weighted}]
Take \(i\) with \(r=\rho_i>0\). By Lemma~\ref{w:lem:one} his scores have divergence \(d+r\) off \(Z_i\) and zero on \(Z_i\) almost everywhere. Integrating over \(x_1\le s\) as in \eqref{eq:slab} gives
\[
 \bar\beta_{i1}(s)=(1+r)s-r+r\PP(X^{(1)}>s\mid X\in Z_i).
\]
Put \(c=r/(1+r)\). Since \((1+1/r)^d>1+d/r\), \(|Z_i|=r/(d+r)>c^d\). By symmetry \(\bar\beta_{i1}(c)>0\).

As in Proposition~\ref{lem:opponents}, choose interior reports \(x,y\) with \(x_1<c<y_1\), \(\beta_{i1}(x)>0\), \(y\in\operatorname{int}Z_i\) and \(y_j<x_j\) for \(j>1\).

For each rival \(\ell\), set all bids but the first to one and choose the first so that his score on good 1 is \(\beta_{i1}(x)/2\). All his other scores are one, whereas \(\beta_{ij}(x)\le x_j<1\). Continuity gives open neighborhoods \(A,B,W_\ell\) with \(B\subset Z_i\), a common score margin \(\gamma>0\) and a common bid difference \(\delta>0\).

By \eqref{w:eq:weighted} and \eqref{w:eq:identity}, the loss in assigned scores bounds the loss in the objective from below, with \(\beta_\ell(x)=x\) at zero cost. Repeating \eqref{eq:strictloss} gives
\[
 \WB(\rho)-\WD(\rho)\ \ge\
    \gamma\delta\min\{|A|,|B|\}\prod_{\ell\ne i}|W_\ell|>0 .\qedhere
\]
\end{proof}

\clearpage
\section{Competition and market size}\label{app:markets}

\subsection{The revenue gap when the number of goods varies}\label{app:ratio}

In this subsection write \(W=W^*\), \(\Delta=\Delta_{n,d}\), and \(\lambda=d/n\). When \(\lambda\) stays bounded, I use the scores from the optimal BIC auction to measure the cost of changing the winner. The size of the loss depends on how often a buyer has a chance to win two goods. When \(\lambda\) diverges, I use the rent estimates in Appendix~\ref{app:many}.

\subsubsection{Revenue losses and scores near the top of the cube}
Write \(s_{ij}=n(1-x_{ij})\) for bid shortfalls. A lower shortfall is a higher bid. The normalized shortfall of the canonical virtual value for good \(j\) is
\[
       \psi_j(s)=n\{1-\beta_j(\mathbf1-s/n)\}.
\]
The symmetric score field of Theorem~\ref{thm:main} obeys the following properties. Its shortfall satisfies \(\psi_j\ge s_j\), is Lipschitz along \(s_j\) with values zero and \(n\) at the two endpoints, and
\[
 \sum_j\partial_j\psi_j\le d+1
 \quad\text{almost everywhere, with equality whenever } \min_j s_j<n/(d+1)
 \text{ a.e.}
\]
The bounds follow from Lemma~\ref{cor:field} and the test for \(\beta_j\le x_j\) in the proof of Lemma~\ref{w:lem:one}, applied to the smooth approximations of Appendix~\ref{app:fixed}. For the equality, a positive score rules out exclusion, and \(\beta_j>0\) within distance \(1/(d+1)\) of the upper face by the slope bound.

Integrate the divergence over the first \(m\) shortfalls in \([0,S]\) and the rest in \([0,n]\). The latter coordinates each contribute one to the average divergence. By symmetry, for every \(m\le d\) and \(0<S\le n\),
\begin{equation}\label{sc:eq:face}
 \EE[\psi_1(S,s_{-1})\mid s_2,\ldots,s_m\le S]\le (1+1/m)S.
\end{equation}
The expression denotes evaluation at the stated first coordinate. Equality holds for \(S<n/(d+1)\). In particular
\begin{equation}\label{sc:eq:tail}
 \frac{t}{4n}\le \Pr(\psi_j<t)\le\Pr(\psi_j\le t)\le \frac tn\qquad(0<t\le n).
\end{equation}
Indeed, conditional on \(s_j=s\), the mean score shortfall is at most \(2s\) by \eqref{sc:eq:face}. Markov's inequality gives the lower bound \(n^{-1}\int_0^{t/2}(1-2s/t)\dif s=t/(4n)\). The upper bound uses \(\psi_j\ge s_j\).

Fix a BIC, interim IR mechanism with revenue \(R\) and allocation probabilities \(a_{ij}\) given all bids. Let \(u_j=\min_i s_{ij}\), \(v_j=\min_i\psi_j(s_i)\), and \(v_{-i,j}=\min_{r\ne i}\psi_j(s_r)\). Equations \eqref{eq:revenue} and \eqref{eq:loss} give
\begin{align}
 W-\RevB&=\frac dn\,\EE(v_1-u_1),\label{sc:eq:W}\\
 \RevB-R&\ge\frac1{2n}\sum_i\EE B_i,\label{sc:eq:B}\\
 B_i&=\sum_j[(v_{-i,j}-\psi_j(s_i))_+(1-a_{ij})
                  +(\psi_j(s_i)-v_{-i,j})_+a_{ij}].\nonumber
\end{align}
For the second inequality, a loss by a unique best score costs at least its score margin times the probability lost, including sales withheld. The sum of the terms on worse scores is also at most the score loss. Adding may count that loss twice.

\paragraph{Accounting relative to separate sales.}
With \(m_j=\min\{u_j,n/2\}\), treat the reserve as a dummy bidder with shortfall \(n/2\). Write
\[
 C_j=\sum_i(s_{ij}-m_j)a_{ij}+(n/2-m_j)(1-\textstyle\sum_i a_{ij}),
 \qquad C=\sum_j C_j .
\]
Thus \(C\ge0\) measures the loss in shortfall units relative to picking a minimum on each good. Let \(V_i\) be \(n\) times buyer \(i\)'s interim utility in shortfall coordinates and let \(q_{ij}=-\partial_j V_i\) be his interim win probabilities almost everywhere. Subtracting \(n\RevS=\EE\sum_j(n-2m_j)\) from expected payments in these units and multiplying by \(n\) gives
\begin{equation}\label{pair:eq:account}
 n^2(R-\RevS)=n\EE\sum_i\left(\sum_j s_{ij}q_{ij}-V_i\right)-2n\EE C .
\end{equation}
Here \(\EE[s_{ij}q_{ij}]=\EE[s_{ij}a_{ij}]\) by conditioning on the buyer's bids.

\begin{lemma}[Finite revenue bounds]\label{sc:lem:rent}
For every BIC auction satisfying interim IR, with \(a_0=2\) and \(a_{1/2}=12\),
\begin{equation}\label{sc:eq:finite}
 R-\RevS+\frac{\theta}{n}\EE C
 \le \frac{a_\theta d(d-1)}{(n+1)(n+2)}
 \quad(\theta=0,\tfrac12),\qquad
 W-R\ge\frac{nd}{2(n+d-1)(n+d)} .
\end{equation}
\end{lemma}
\begin{proof}
Call a buyer's smallest shortfall his favorite. Fix his other shortfalls and let \(T\) be their minimum. Over the range where good \(j\) is his favorite,
\[
 \int_0^T(sq_{ij}-V_i)\dif s=-T V_i(T)\le0 .
\]
This accounts for the entire rent term, since the favorite is unique almost surely. Only the other goods can contribute a positive gain.

Put \(\alpha=2-\theta\), \(c=1-1/\alpha\) and
\[
 z_j=\min\{m_j,\ c\min_{i:\,j\text{ is not }i\text{'s favorite}}s_{ij}\},
 \qquad\min\varnothing=+\infty.
\]
After dividing \eqref{pair:eq:account} by \(n\), adding \(\theta\EE C\) to both sides and dropping the favorite integrals, the coefficient on allocating \(j\) to a buyer who prefers another good is \(s_{ij}-\alpha(s_{ij}-m_j)=\alpha(m_j-cs_{ij})\). The other coefficients, including the dummy's, are nonpositive. By feasibility,
\[
 n(R-\RevS)+\theta\EE C\le\alpha\sum_j\EE(m_j-z_j).
\]
For \(0<t<n/2\), the event \(z_j\le t<m_j\) requires a buyer with shortfall \(s\in(t,t/c]\) on this good, a still smaller shortfall on another good and all rivals above \(t\) on \(j\). A union bound gives
\[
 \Pr(z_j\le t<m_j)
 \le (1-t/n)^{n-1}\int_t^{\min(n,t/c)}(d-1)s/n\dif s
 \le\frac{(d-1)(c^{-2}-1)}{2n}t^2(1-t/n)^{n-1}.
\]
Integrate using \(\int_0^n t^2(1-t/n)^{n-1}\dif t=2n^2/[(n+1)(n+2)]\). The factor \(\alpha(c^{-2}-1)\) equals 12 for \(\theta=1/2\), as claimed. For \(\theta=0\) it gives a preliminary bound with coefficient 6.

For \(\theta=0\), the bound in terms of \(m_j-z_j\) gives \(nR\le\sum_j\EE(n-2z_j)\), where \(2z_j\ge u_j\). For \(0<t<n/2\), suppose one buyer's shortfall on \(j\) lies in \((t,2t]\), all his other shortfalls exceed \(2t\) and so do all rival shortfalls on \(j\). Then \(u_j\le 2t<2z_j\). The \(n\) choices of buyer are disjoint. Thus
\[
 n(W-R)\ge\sum_j\EE(2z_j-u_j)
 \ge 2d\int_0^{n/2} t(1-2t/n)^{n+d-2}\dif t
 =\frac{n^2d}{2(n+d-1)(n+d)} .
\]

It remains to sharpen the first coefficient when \(\theta=0\). It suffices to bound the revenue of the optimal BIC menu \((u,q)\). Fix the other values, let \(r\) be their maximum and write \(s=x_j\). Suppress the fixed values in \(u\) and \(q_j\). Keeping the boundary term where \(j\) becomes the favorite gives
\[
 \int_0^1(1-\max\{s,r\})q_j(s)\dif s
 =\int_r^1 u(s)\dif s-(1-r)u(0)
 \le\int_r^1u(s)\dif s .
\]
Summing over \(j\) counts the rent once almost everywhere. Hence, with \(Y_j=(X_j+\max_\ell X_\ell)/2\),
\[
 J(u)\le\sum_j\EE\big[\pos{2Y_j-1}q_j(X)\big].
\]
For \(1/2\le y\le1\), the conditional length of \(\{s:Y_j>y\}\) is \(1-y+(r-y)_+\). Bounding \((r-y)_+\) by the sum of the other positive parts gives
\[
 \PP(Y_j>y)\le1-y+\tfrac12(d-1)(1-y)^2 .
\]
Split \(q_j\) at \(t=y^{n-1}\) and use \eqref{eq:H}. Then
\[
 \EE[q_j(X)\one_{\{Y_j>y\}}]
 \le H(t)+t\PP(Y_j>y)
 \le \frac{1-y^n}{n}+\frac{d-1}{2}y^{n-1}(1-y)^2 .
\]
Integrate from \(1/2\) to 1 and multiply by \(2nd\). The first term gives exactly \(\RevS\). Extending the second integral down to zero gives
\[
 \RevB-\RevS\le nd(d-1)\int_0^1y^{n-1}(1-y)^2\dif y
 =\frac{2d(d-1)}{(n+1)(n+2)} .\qedhere
\]
\end{proof}

For \(n\to\infty\) and \(\lambda\to\lambda_0<\infty\), the second bound gives
\(\liminf (W-\RevB)/\lambda\ge 1/[2(1+\lambda_0)^2]\).
If \(\lambda\to0\), this ratio tends to one since \(W-\RevS=d(1-2^{-n})/(n+1)\) and \(\RevB-\RevS=O(\lambda^2)\).

\subsubsection{A reversal of fixed size in shortfall units}

Consider any sequence \(n\to\infty\), \(\lambda\to\lambda_0<\infty\). I pass to subsequences when selecting constants. The conclusion is a strictly positive limit inferior, proved by ruling out a subsequence with vanishing normalized gap.

\begin{lemma}[A supply of strong scores]\label{sc:lem:supply}
If \(0<\lambda_0<\infty\), then for any fixed interval \(0<a<b\),
\[
 \liminf n\,\Pr\{s_1\in(a,b),\ \psi_1\le b\}>0.
\]
If \(\lambda_0=0\) then on every fixed \([0,M]\),
\[
 \sup_{0\le t\le M}\EE|\psi_1(t,s_{-1})-2t|\longrightarrow0.
\]
In either case every fixed open subinterval of \((0,\infty)\) contains score shortfalls with probability at least a positive constant times \(1/n\) for all large \(n\).
\end{lemma}

\begin{proof}
In the first case take \(S\) in the middle third of \((a,b)\). By \eqref{sc:eq:face} and \(\psi_1\ge S\), if \(m\) is sufficiently large but fixed then
\[
 \Pr\{\psi_1(S,\cdot)\le b\mid s_2,\ldots,s_m\le S\}\ge1/2.
\]
Let \(N\) count all other shortfalls at most \(S\). By symmetry the same statement weighted by \(\binom N{m-1}\) holds unconditionally:
\[
 \EE\left[\binom N{m-1}\one_{\{\psi_1(S,\cdot)\le b\}}\right]
       \ge\tfrac12\binom{d-1}{m-1}(S/n)^{m-1}.
\]
The right side stays bounded away from zero uniformly on the chosen interval. The second moment of the weight is bounded there, by expanding the square into factorial moments of the binomial count. Cauchy--Schwarz gives a fixed positive probability. Integration proves the assertion.

When \(\lambda_0=0\), let \(I\) be the buyer with smallest true shortfall on the first good. By \eqref{sc:eq:face}, \(\EE\psi_1(s_I)\le 2\EE u_1\). Since \(\EE u_1=n/(n+1)\), \eqref{sc:eq:W} and the estimate in Lemma~\ref{sc:lem:rent} give
\[
 0\le\EE(\psi_1(s_I)-v_1)
 \le\EE u_1-\frac{W-\RevB}{\lambda}
 =\frac{n2^{-n}}{n+1}+\frac{\RevB-\RevS}{\lambda}=O(\lambda).
\]
Conditional on the two smallest shortfalls \(s<t\le M\), their buyers have independent uniform remaining coordinates. For all large \(n\) their mean score shortfalls are \(2s\) and \(2t\) by equality in \eqref{sc:eq:face}. Replace \(v_1\) by the smaller of these two score shortfalls and use Jensen's inequality for the first. The density of the two smallest shortfalls is \((1-1/n)(1-t/n)^{n-2}\), bounded away from zero on the triangle. Thus
\begin{equation}\label{sc:eq:weak}
 \int_0^M \EE[(2t-\psi_1(t,\cdot))_+^2]\dif t
 =4\int_0^M\int_0^t \EE(2s-\psi_1(t,\cdot))_+\dif s\dif t=O_M(\lambda).
\end{equation}
Put \(p(t)=\EE(2t-\psi_1(t,\cdot))_+\). Since \(\psi_1\) is nondecreasing along this line, \(p(s)\ge p(t)-2(t-s)\) for \(s\le t\). Thus \(p\ge p(t)/2\) on \([t-p(t)/4,t]\). By Jensen's inequality and \eqref{sc:eq:weak}, \(p(t)^3=O_M(\lambda)\) uniformly. The mean absolute error equals \(2p(t)\) for large \(n\) by \eqref{sc:eq:face}. For the final claim in the positive-ratio case, apply the first claim on a smaller interval and use \(\psi_1\ge s_1\). At zero ratio use shortfalls whose doubles lie strictly inside the desired interval.
\end{proof}

\begin{lemma}[Two reports]\label{sc:lem:reports}
Along a further subsequence there are fixed \(c>0\), \(M<\infty\), an interval \((a,b)\subset(0,M)\) and, for each good \(j\), two sets of shortfall reports \(X_j,Y_j\) each of probability at least \(c\min(\lambda,1)/n\). For \(x\in X_j\) and \(y\in Y_j\),
\[
 s_j(x)-s_j(y)\ge c,\qquad s_j(x),s_j(y)\le M,\qquad
 \psi_j(x)\le a-c,\qquad \psi_j(y)\ge b+c .
\]
Here \(s_j(x)\) denotes the \(j\)th coordinate of a shortfall report \(x\). The sets can be chosen equivariantly over goods. For some fixed \(\eta>0\) and \(K<\infty\), every report \(x\) or \(y\) used on \(j\) satisfies
\begin{equation}\label{sc:eq:thin}
 \min_{k\ne j}s_k\ge\eta,\qquad \sum_{k\ne j} e^{-s_k/200}\le K.
\end{equation}
The two uniform conditional laws on \(X_j,Y_j\) admit a coupling for which, with a fixed \(C_0<\infty\),
\begin{equation}\label{sc:eq:compare}
 C_0^{-1}\le s_k(x)/s_k(y)\le C_0\qquad(k\ne j).
\end{equation}
\end{lemma}
\begin{proof}
First suppose \(0<\lambda_0<\infty\). By Lemma~\ref{sc:lem:rent}, \(\EE(v_1-u_1)\) stays positive. From \eqref{sc:eq:tail}, \(\Pr(v_1>t)\le e^{-t/8}\). Thus for some \(\delta>0\) and finite \(M_0\) the event \(u_1\le M_0\), \(v_1-u_1>10\delta\) has probability bounded away from zero. Partition \([0,M_0]\) into finitely many intervals of length at most \(\delta\). On a subsequence one such interval, with left endpoint \(t\), has a fixed positive share of this event. The buyer with the highest bid on good 1 then satisfies \(s_1\in[t,t+\delta]\) and \(\psi_1>t+10\delta\).

By a union bound these restrictions give \(Y_1\) with probability at least a constant times \(1/n\). Take \(X_1\) with \(s_1\in(t+2\delta,t+3\delta)\) and \(\psi_1\le t+3\delta\) by Lemma~\ref{sc:lem:supply}. Use the interval \((t+5\delta,t+7\delta)\).

Now suppose \(\lambda_0=0\). For \(Y_1\) require \(s_1\in[1,1.01]\) and \(\psi_1\ge1.95\). By \eqref{sc:eq:weak}, the probability of lying in this strip and failing the score requirement is at most \(C_1\lambda/n\) for a fixed \(C_1\). Fix \(H>2\). Within the strip require exactly one other shortfall in \([2,H]\) and all the rest above \(H\). Before imposing the score requirement this has probability
\[
 \frac{0.01(d-1)(H-2)}{n^2}(1-H/n)^{d-2}.
\]
Since \(d-1\ge d/2\), choosing \(H\) large enough leaves at least a constant times \(\lambda/n\) after imposing it.

For \(X_1\) take \(s_1=S\in[1.05,1.06]\) and a second shortfall \(s_k\le S\). By \eqref{sc:eq:face} with \(m=2\) and \(\psi_1\ge S\), at least a sixth of the conditional reports have \(\psi_1\le1.6S\). Requiring \(s_k\ge 1/20\) costs less than a twentieth. Requiring all remaining shortfalls above \(H\) costs \(o(1)\) conditionally and makes the choices of \(k\) disjoint. Summing over \(k\) gives the required lower bound.

Use \((a,b)=(1.8,1.86)\) in this case.

It remains to pair the reports. For \(m\) independent uniform draws on \([A,n]\) with order statistics \(z_{(r)}\), retain only draws satisfying
\[
 \frac{r}{Lm}\le\frac{z_{(r)}-A}{n-A}\le\frac{Lr}{m}
       \qquad(1\le r\le m).
\]
For \(m=0\) there is no restriction. The probability discarded is bounded uniformly in \(m\) by
\(\sum_{r\ge1}[(e/L)^r+\exp(-Lr/8)]\) for \(L\ge2\), by applying the binomial upper and lower tail bounds at the two cutoffs. When \(\lambda_0>0\), apply this restriction to the \(d-1\) remaining shortfalls given the first, with \(A=0\). Its cost before the score restrictions is at most this bound times \(M/n\). When \(\lambda_0=0\), apply it to the \(d-2\) shortfalls above \(H\), with \(A=H\). The rectangles before the score restrictions have total probability \(O_H(\lambda/n)\). In both cases a sufficiently large fixed \(L\) preserves the required lower bounds.

This restriction also gives \eqref{sc:eq:thin}. Since \(m/n\) is bounded and \(A\) is fixed, \(z_{(r)}\) is bounded below by a positive constant times \(r\) for large \(n\). The exponential sum is bounded by a geometric series. At zero ratio there is in addition one shortfall in \([1/20,H]\), which also covers \(d=2\) when no coordinates remain to sort.

Draw a report from each conditional law and sort the coordinates other than the first in each report. Assign equal ranks to the same goods by a common uniform permutation. Symmetry preserves both marginal laws. The ratios in \eqref{sc:eq:compare} are bounded in both directions by \(\max\{L^2,20H\}\) in the second case and \(L^2\) in the first. Relabel goods to obtain all the sets, reducing \(c\) as necessary.
\end{proof}

\begin{lemma}[Common rivals]\label{sc:lem:rivals}
For every such \(x,y\) the following event has probability bounded below by a positive constant independent of \(n,x,y,j\) for large \(n\):
\[
   a<v_{-i,j}< b,\qquad
   v_{-i,k}<\tfrac12\min(s_k(x),s_k(y))\quad(k\ne j).
\]
\end{lemma}
\begin{proof}
Select one rival with score shortfall in \((a,b)\) on good \(j\) and require all remaining rivals to have true shortfall above \(b\) on \(j\). The choices are disjoint by \(\psi_j\ge s_j\) and the probability is bounded below by Lemma~\ref{sc:lem:supply}. Conditional on this event and the identity of the selected rival, the remaining rivals are independent subject to the stated restriction.

Write \(t_k=\min(s_k(x),s_k(y))\). Each remaining rival has probability at least \(t_k/(32n)\) of a score shortfall below \(t_k/2\) on \(k\), by \eqref{sc:eq:tail} and subtraction of at most \(b t_k/(2n^2)\) for the forbidden joint event, using independent true bids.

Use at least \(n/3\) of these rivals for goods with \(t_k>T\). The probability of any failure there is at most
\(\sum_{t_k>T}e^{-t_k/96}\), at most \(2K\exp[-T(1/96-1/200)]\) by \eqref{sc:eq:thin}. Fix \(T\) to make this less than one half. At most \(2K e^{T/200}\) goods remain. Give each a separate group of at least a fixed positive fraction of the rivals left over. Since \(t_k\ge\eta\), the required event for each group has probability bounded below uniformly. Multiplying the finitely many bounds proves the assertion.
\end{proof}

\begin{proof}[Proof of Theorem~\ref{thm:scale}]
For the bounded-ratio lower bound, draw a good \(j\) uniformly and a pair of reports from the coupling in Lemma~\ref{sc:lem:reports}. Draw rivals independently of both. In Lemma~\ref{sc:lem:rivals} the score-based choice for this buyer wins exactly \(j\) at \(x\) and nothing at \(y\). If \(a(x),a(y)\) denote his actual allocation vectors, DSIC requires
\[
             (x-y)\cdot(a(x)-a(y))\le0
\]
in shortfall units, by adding the two incentive inequalities. With the score-based choices the left side is at least \(c\). On \(j\), the change in that expression costs at most \(M[(1-a_j(x))+a_j(y)]\). On each other coordinate the reduction is at most \(C_0[s_k(x)a_k(x)+s_k(y)a_k(y)]\) by \eqref{sc:eq:compare}. The corresponding score losses in \(B_i\) have weights at least \(c\) on \(j\) and at least half the respective own shortfalls elsewhere. Consequently \(B_i(x)+B_i(y)\) is bounded below by a positive constant on the common rival event. This argument allows arbitrary probabilities and all transfers.

A report belongs to at most \(1+K e^{M/200}\) of the sets in either family, by \eqref{sc:eq:thin}. After the uniform draw of \(j\), the two marginal densities relative to the truthful law are therefore at most a fixed constant times \(1/\min(\lambda,1)^2\). Hence \(\EE B_i\) under truthful play is bounded below by a positive constant times \(\min(\lambda,1)^2\). Summing over buyers as in \eqref{sc:eq:B} proves the lower bound on the subsequence.

A violation of the uniform bound on a bounded interval of market ratios would yield a sequence with normalized gap tending to zero, hence a converging ratio subsequence to which the proof applies. Bounded \(n,d\) are covered by Theorem~\ref{thm:gap}. The upper bound on bounded ratios follows from Lemma~\ref{sc:lem:rent} and \(\RevD\ge\RevS\).

For \(\lambda\to\infty\), apply Theorem~\ref{mg:th:info} to singleton groups and to a single group. Subtracting \eqref{mg:eq:b} from \eqref{mg:eq:d} gives
\[
 \frac{\Delta}{\sqrt{\lambda\log\lambda}}
  =n^{3/2}\left[
   \sqrt{\frac{2}{(n+1)(n+2)(n+3)}}-
   \frac{1}{(n+1)\sqrt{2n+1}}
   \right]+o(1).
\]
The coefficient is strictly positive for \(n\ge2\) and tends to \(1/\sqrt2\). This proves the uniform bounds by subsequences.
\end{proof}

\subsection{Gains over separate sales for a fixed number of goods}\label{app:pairs}

I now prove Proposition~\ref{pair:th:main}. For this result \(d\) is fixed and \(n\) tends to infinity. I first show why only pairs of goods enter the leading term. The next two steps treat dominant strategies and Bayesian incentives in turn.

\subsubsection{The role of two high bids}\label{pair:sec:scale}
Use \eqref{pair:eq:account} and the shortfalls, allocation costs and utilities defined there. Whenever \(R\ge\RevS\), Lemma~\ref{sc:lem:rent} with \(\theta=1/2\) gives \(n\EE C\le24d(d-1)\).

Under DSIC, fix the rival bids and write \(V_i(s_i)\) for \(n\) times the buyer's truthful expected utility at these rivals, after subtracting the conditional utility of the all-zero valuation. The subtraction adds a report-independent amount to his payment with nonnegative mean by interim individual rationality. It preserves DSIC and interim participation. Thus an upper bound for normalized mechanisms applies to all mechanisms.

Under BIC, \(V_i\) denotes \(n\) times the interim utility. In either case \(V_i\) is nonnegative, convex, nonincreasing and coordinatewise 1-Lipschitz. These properties follow from its representation as a supremum of affine functions. Write \(q_{ij}=-\partial_j V_i\) almost everywhere. Under DSIC this is \(a_{ij}\) conditional on rivals, and under BIC it is the interim probability.

In the DSIC case let \(R\) now denote revenue after normalization. Equation~\eqref{pair:eq:account} still holds since \(\EE[s_{ij}q_{ij}]=\EE[s_{ij}a_{ij}]\) in either case.

Hereafter let \(\ell=n^{1/6}\), let \(L\) be independent and uniform on \([\ell,2\ell]\), and call shortfalls at most \(L\) high bids. The random cutoff is used only to prove upper bounds. Take a uniform buyer index \(i\), fix a pair of coordinates \(j,k\), and write \((s,t)\) for these coordinates. Average over the other coordinates in \([0,n]\) and, when conditioning on rivals, over their bids. Let \(A\) be the event that all the buyer's other coordinates exceed \(L\). Define
\begin{equation}\label{pair:eq:two}
 I_L(V)=\int_{[0,L]^2}\big[V(s,t)-V(s,L)-V(L,t)\big]\dif s\dif t .
\end{equation}
By integration by parts this equals the integral of \(s q_s+tq_t-V\) on the square. Here \(q_s,q_t\) denote the probabilities of the first and second good of the pair.

\begin{lemma}\label{pair:lem:edges}
For \(R\ge\RevS\), let \(a,b\) be the minima of the rivals' shortfalls on \(j,k\), each capped at \(n/2\). In the conditional DSIC case use
\(e_s(u)=\one_{\{u<a\}}\) and \(e_t(u)=\one_{\{u<b\}}\).
In the interim BIC case use \(e_s(u)=e_t(u)=r_n(u)=(1-u/n)^{n-1}\) for \(u\le2\ell\).
Then
\[
 \eta=\int_0^L |q_s(u,L)-e_s(u)|\dif u
       +\int_0^L |q_t(L,u)-e_t(u)|\dif u
 \quad\text{satisfies}\quad \EE\eta=O_d(\ell^{-1/2}).
\]
Consequently, \(V(s,L)-V(L,L)\) differs from \(\int_s^L e_s(u)\dif u\) by at most \(\eta\), and likewise for the other edge.
\end{lemma}
\begin{proof}
Let \(a_{-i,j}=\min(n/2,\min_{r\ne i}s_{rj})\) and put
\[
 c_{ij}=(a_{-i,j}-s_{ij})_+(1-a_{ij})+
                (s_{ij}-a_{-i,j})_+a_{ij}.
\]
For each good, losing bidders' terms sum to at most \(C_j\). A winning benchmark bidder's term is also at most \(C_j\), since every alternative, including withholding, costs at least the distance to the runner-up. Hence \(\sum_i c_{ij}\le2C_j\) almost surely. Integrating over two own shortfalls with density \(1/n^2\), Lemma~\ref{sc:lem:rent} gives
\(\EE_{i,\mathrm{rest}}\int_0^n\int_0^n c_{ij}\dif s\dif t=O_d(1)\),
where the expectation includes rivals. On the edge \(t=L\) the expected weighted integral is therefore \(O_d(1/\ell)\). Discarding an interval of radius \(\ell^{-1/2}\) about \(a\) makes the weight \(|s-a|\) at least \(\ell^{-1/2}\). This proves the claim for realized allocations. Conditional averaging gives the BIC claim since \(\PP(a>u)=r_n(u)\) on these edges. The last assertion follows by absolute continuity on lines.
\end{proof}

\subsection{The dominant-strategy coefficient}\label{pair:sec:dsic}

I first let the seller choose a menu for one buyer conditional on the rival bids. This gives an upper bound because two such menus may promise the same good to different buyers. I then construct menus that can be honored simultaneously and attain this bound to first order.

\subsubsection{An upper bound conditional on rivals}
Define
\[
 h(a,b)=\frac{\sqrt{(a+b)^2+6ab}-(a+b)}3,\qquad
 F(a,b)=ab h-\tfrac12(a+b)h^2-\tfrac12 h^3,\quad h=h(a,b).
\]
Then \(ab=(a+b)h+\frac32h^2\), so \(F=(a+b)h^2/2+h^3\). The nonnegative root \(h\) is increasing in each argument and at most \(\min(a,b)\). For example, differentiating the equation in \(a\) gives \((b-h)/(a+b+3h)\) off the origin.

Write \(c_a(s,q)=(a-s)_+(1-q)+(s-a)_+q\), and set
\[
 J_L(V\mid a,b)= I_L(V)-
  2\int_{[0,L]^2}\big[c_a(s,q_s)+c_b(t,q_t)\big]\dif s\dif t.
\]
The costs measure how much the allocation differs from winning exactly when the buyer beats the best rival. The following inequality allows arbitrary probabilities and does not require the conditional menu to be deterministic.

\begin{samepage}
\begin{lemma}\label{pair:lem:localD}
Suppose \(a,b\le L/2\). Let \(V\) be a nonnegative convex utility on the square, with slopes in \([-1,0]^2\). Let \(\eta\) bound the uniform errors of \(V(s,L)-V(L,L)\) and \(V(L,t)-V(L,L)\) relative to \((a-s)_+\) and \((b-t)_+\). Then
\[
 J_L(V\mid a,b)\le F(a,b)+(2ab+h^2)\eta .
\]
For zero edge errors, equality is attained by
\begin{equation}\label{pair:eq:menuD}
 V_h(s,t)=\max\{0,a-s,b-t,a+b+h-s-t\}.
\end{equation}
\end{lemma}
\end{samepage}

\begin{proof}
Subtracting \(V(L,L)\) increases \(I_L\) by \(L^2 V(L,L)\), so normalize it to zero. Put \(W=V-V(s,L)-V(L,t)\), \(H=V(a,b)\),
\(P(s)=V(s,b)-V(s,L)\) and \(Q(t)=V(a,t)-V(L,t)\). On the rectangle \(s<a,t<b\), the slope bounds and edge estimates imply
\[
 W(s,t)\le \min\{P(s)+\eta,Q(t)+\eta,H+2\eta\}.
\]
Drop both nonnegative costs there. For \(a,b>0\), weight the three bounds by \(h/b,\allowbreak h/a,\allowbreak 3h^2/(2ab)\), respectively. They sum to one. Integrating gives at most
\[
 h\int_0^a P(s)\dif s+h\int_0^b Q(t)\dif t
       +\tfrac32h^2H+2ab\eta .
\]

On the strip \(s<a,t>b\), drop the first cost. Integration in \(t\) gives
\(\int_b^L(t-b)q_t\dif t=\int_b^L[V(s,t)-V(s,L)]\dif t\).
The strip's contribution is at most
\[
 -\int_0^a\int_b^L[V(s,t)-V(s,L)]\dif t\dif s
 \le -\tfrac12\int_0^a P(s)^2\dif s
 \le -h\int_0^a P(s)\dif s+\tfrac12 ah^2.
\]
Here \(0\le P(s)\le L-b\), and the difference in brackets is at least \((P(s)-(t-b))_+\). The other strip gives the analogous bound with \(Q\) and \(b\).

On \(s>a,t>b\), integrating both costs gives the negative integral of \(3V-V(s,L)-V(L,t)\), a nonnegative integrand before the minus sign. Keep just the triangle \((s-a)+(t-b)\le h\). There \(V\ge H-(s-a)-(t-b)\), and both edge terms are at most \(\eta\). The contribution is at most \(-\frac32h^2H+h^3+h^2\eta\). Adding the four bounds proves the inequality. If \(ab=0\), the first rectangle has zero area and the remaining contributions are nonpositive.

For \eqref{pair:eq:menuD}, \(W=(h-(s-a)_+-(t-b)_+)_+\). On the first rectangle \(W=h\) and both costs vanish. Each strip has a linear decline over length \(h\) and the corner is precisely the triangle used above. Thus every bound binds. More generally the same calculation with a discount \(z\le L-\max(a,b)\) gives \(abz-(a+b)z^2/2-z^3/2\). Its unique maximizer is \(h(a,b)\).
\end{proof}

\paragraph{From a pair to the auction.}
Call a buyer active if at least two of his bids are high. For a fixed buyer and pair let \(G\) be the event that no rival is active and \(a,b\le K=16\log\ell\). For large \(n\), \(K\le L/2\). I claim
\begin{equation}\label{pair:eq:dsic-upper}
 n^2(R-\RevS)\le
  \sum_{j<k}\EE\big[\one_A\one_G J_L(V_i\mid a,b)\big]+o(1).
\end{equation}
To see this, first charge terms \(s_{ij}a_{ij}\) with \(s_{ij}>L\) against \(2C_j\). When \(s_{ij}\ge2m_j\) the loser's own cost suffices. The remaining terms contribute at most
\(dn\int_\ell^n s e^{-s/4}\dif s=o(1)\) after the factor \(n\) in \eqref{pair:eq:account}. A good may enter both this calculation and the calculation for a pair. I next check that the two charges together do not exceed the available cost.

On a profile with exactly one active buyer and exactly two high bids from him, consider either good of that pair. If the active buyer has the highest bid but wins with probability less than one, the cost \(c_a\) uses \((a-s)\) per unit assigned elsewhere. If he is worse, the cost uses just his own probability. A rival allocation with shortfall \(v>L\) has, after that charge, at least \(v-a\) per unit left in either case. On \(G\), \(2(v-a)\ge v\). This pays all high-shortfall terms on the good simultaneously. No other buyer-pair receives a charge on this profile. The same accounting applies to the second good.

For a buyer with exactly one high bid the remaining integral is \(-L V_i(L)\le0\) on the corresponding line. With no high bids it is nonpositive as well. With three or more high bids its positive part contributes \(O_d(n^2 L^4/n^3)=o(1)\) uniformly in the cutoff. With exactly two, the factor \(1/n^2\) in the pair's density cancels the \(n^2\) in front of the average over a uniform buyer. The integral of the remaining terms is \(I_L\). The positive part of \(I_L\) is at most \(2L^3\) by its original form. Omitting \(G^c\) thus costs at most
\[
 O_d\big(\ell^3(\ell^2/n+e^{-K/2})\big)=o(1)
\]
by a union bound over rivals and the two minima. This proves \eqref{pair:eq:dsic-upper}.

Lemmas~\ref{pair:lem:edges} and \ref{pair:lem:localD} imply that each pair contributes at most \(\EE F(a,b)+O_d(K^2/\sqrt{\ell})+o(1)\). The two rival minima are independent and converge in law to independent unit exponentials \(E_1,E_2\). Their tails are bounded by \(e^{-u/2}\). Since \(F\) grows at most cubically, the limiting bound is \(\CD=\EE F(E_1,E_2)\). For independent exponentials the sum has third moment \(24\) and the first coordinate's share is uniform and independent of the sum. Homogeneity gives
\[
 \CD=24\int_0^1 F(v,1-v)\dif v
 =\frac49\left[2\int_0^1(1+6v(1-v))^{3/2}\dif v-5\right].
\]
The substitution \(2v-1=\sqrt{5/3}\sin\theta\) gives \eqref{pair:eq:constintro}.

\subsubsection{Reconciling the conditional menus}\label{pair:sec:construction}
The following rule reconciles the buyers' menus at every profile, including ties. For the construction alone fix \(L=n^{1/7}\), \(p=L/2\). A bidder with at least two shortfalls at most \(L\) is active. Call the others specialists. A specialist qualifies on good \(j\) if his shortfall is strictly below \(p\) on \(j\). He can qualify on at most one good. Break ties between specialists in increasing order of buyer index.

For a triple of distinct indices sorted in increasing order, designate the member of rank one plus the sum of the indices modulo three, with the remainder taken before adding one. Each triple has one designated member. For a fixed pair, at least \((n-2)/3-3\) other bidders are designated in the corresponding triples. Indeed the third index ranges over three intervals separated by the fixed pair. Within each interval one residue class works.

I specify the mechanism successively by the number of active buyers. When evaluating a report as a specialist on \(j\), keep its \(j\)th shortfall and replace all others by \(n\). This is a counterfactual report in the same mechanism with fewer active buyers.
\begin{enumerate}
\item[(0)] With no active buyer, give each good to its best qualifying specialist, if any.
\item[(1)] With one active buyer, put \(a_j=\min(p,\min_{r\ne i}s_{rj})\) for his rivals. Give him a set maximizing
\begin{equation}\label{pair:eq:allmenu}
 \sum_{j\in T}(a_j-s_{ij})+
 H(T),\qquad H(T)=\max\big(\{0\}\cup\{h(a_j,a_k): j,k\in T,\ j<k\}\big).
\end{equation}
Favor sets of greatest cardinality, then a fixed ordering of sets. Offer every other good to its best qualifying specialist as in (0).
\item[(2)] With two active buyers, give each active buyer each good he would win as a specialist on that good under (1), keeping all other reports fixed. For each unassigned good, select the best qualifying specialist among those designated in a triple with the two active buyers. Withhold if there is none.
\item[(3)] With three active buyers, give each of them the goods he would win as a specialist on each good under (2). Withhold the rest.
\item[(\(4+\))] With four or more active buyers, withhold everything.
\end{enumerate}

\begin{lemma}\label{pair:lem:dsic-mech}
These rules admit deterministic, nonnegative payments making the mechanism DSIC and ex post individually rational at all profiles.
\end{lemma}
\begin{proof}
Fix rivals. With no active rival the menu is \eqref{pair:eq:allmenu}. Each good with \(s_{ij}>L\) is strictly unprofitable even with a bonus, since \(h(p,p)<p\). At a specialist report only one good can be desirable and no bonus can apply. Rule (0) selects a maximizer at such reports, including price ties. The payment for \(T\) is \(|T|-(\sum_{j\in T}a_j+H(T))/n\). It is nonnegative, and the empty option ensures participation.

With one active rival, first consider a specialist bidder on \(j\). His winning indicator in (1) depends only on his \(j\)th shortfall. It is nonincreasing in that shortfall. Indeed, while he is best qualified, his shortfall equals the threshold \(a_j\) offered to the active rival. Increasing \(a_j\) strictly raises every option containing \(j\) and leaves every other option fixed. Once the specialist ceases to be best qualified he loses.

If he wins, his shortfall is strictly smaller than the active rival's on \(j\). Otherwise adding \(j\) to the rival's set would weakly increase the objective and ties favor larger sets. Consequently in (2) the two active buyers never both claim the same good.

With two active rivals, consider again a specialist on \(j\). If one active buyer claims \(j\) in (2), that claim requires his counterfactual specialist report to be best qualified under (1). As long as that report is best qualified, the threshold it induces on \(j\) equals its own bid shortfall. Varying the actual specialist's \(j\)th bid within this range changes no threshold. An improvement in the specialist's bid may therefore revoke a claim. It never creates a new one.

Both the availability of the residual good and the specialist's priority among designated bidders are monotone. His winning indicator again depends only on his \(j\)th shortfall and is nonincreasing. In (3) only the designated buyer of the active triple can claim any good, ensuring feasibility.

In the two cases with one or two active rivals, each coordinate indicator is thus a threshold rule, zero at all shortfalls at least \(p\). At reports with several high bids, (2) and (3), respectively, extend those same one-dimensional rules coordinate by coordinate. At a specialist report all other shortfalls exceed \(L\) and those coordinates lose.

Charge \(1-\alpha_j/n\) on a win when \(\alpha_j\) is the threshold in shortfall units, and zero on a loss. Either tie outcome at a threshold is optimal. The resulting additive menu makes truth optimal at every report. With three or more active rivals the buyer always gets nothing and pays zero. These cases exhaust the report space.
\end{proof}

\begin{lemma}\label{pair:prop:Dlower}
The mechanism in Lemma~\ref{pair:lem:dsic-mech} has
\(n^2(R-\RevS)\to\Kpair\CD\).
\end{lemma}
\begin{proof}
Withholding a good with probability of order \(n^{-2}\) could change the coefficient. I therefore bound the probability that too few specialists qualify. Except on a set of probability \(O_d(n^2 e^{-cL})\) for a constant \(c>0\), each pair of potential active buyers has, for each good, a designated qualifying specialist outside the pair. Indeed at least \(n/4\) indices are designated for large \(n\), and an index qualifies on \(j\) as a specialist with probability \((p/n)(1-L/n)^{d-1}\). Reports are independent across these indices. Also, with the same exponential accuracy, each good has at least two qualifying specialists. These bounds follow from the binomial distribution and a union bound. Losing any polynomial factor on these exceptional profiles has no effect.

With at most two active buyers all goods are then sold to buyers with shortfalls at most \(L\). Every \(V_i\) vanishes if all own shortfalls exceed \(L\), and on a line with exactly one high bid the integral of \(s q_s-V_i\) is zero because the utility at the cutoff is zero. Assignments with shortfalls exceeding \(L\) never occur. Each buyer's scaled utility is bounded by \(dL\) from the menus.

In the first term of \eqref{pair:eq:account}, buyers with at least three high coordinates thus contribute \(O_d(L^4/n)\). For a buyer with exactly two high bids, configurations with an active rival contribute \(O_d(L^5/n)\) by the union bound used in \eqref{pair:eq:dsic-upper}.

For the cost term, two or more active buyers have probability \(O_d(L^4/n^2)\), and three or more have probability \(O_d(L^6/n^3)\). The cost \(C\) is at most \(dL\) with two and at most \(dn\) in general. Their contributions after multiplication by \(n\) are \(O_d(L^5/n+L^6/n)\). Both vanish with the chosen cutoff. A single buyer high on three or more goods costs at most \(O_d(L^4/n)\), by the same counting argument. When nobody is active the allocation is efficient off the exponentially unlikely exceptions.

With exactly one active buyer high on precisely two goods, all other winners are the best rivals on the unassigned goods. The scaled utility on his two-dimensional square is \eqref{pair:eq:menuD} whenever both rival minima lie below \(p\). All other coordinates exceed \(L\). The entire allocation cost equals the two terms \(c_a+c_b\) on these goods, since displaced rivals always face the best available alternative.

Conditional on the buyer's index and pair, the probability that any good lacks a qualifying specialist among his rivals is \(O_d(e^{-c'L})\), uniformly over the pair's bids. The resulting square integral in \eqref{pair:eq:account} is \(F(a,b)\) by Lemma~\ref{pair:lem:localD}. The probability that another own coordinate is high or a rival is active tends to zero. Uniform integrability of \(F(a,b)\) follows from the exponential tail bound. Each pair therefore contributes \(\CD+o(1)\), as claimed.
\end{proof}

\subsection{The Bayesian coefficient}\label{pair:sec:bic}
Under BIC the two-dimensional choice concerns the buyer's interim probabilities. I first derive the limiting cost of departing from the two target probabilities in Section~\ref{sec:markets}. I then show how to approximate the minimizing menu by feasible menus in the finite auction.

\subsubsection{A two-dimensional problem}
Let \(Q=[0,\infty)^2\) with coordinates \((s,t)\). For \(j=s,t\), write \(u_j\) for the corresponding coordinate and \(u_{-j}\) for the other. Define
\[
 r_j=e^{-u_j},\qquad l_j=(u_j-u_{-j})_+,\qquad
 \lambda_j=r_j e^{l_j/2},\qquad
 \dkl(p\mid r)=p\log(p/r)-p+r .
\]
I use \(\dkl(0\mid r)=r\) for \(r>0\). Let \(\mathcal V\) consist of locally Lipschitz convex functions on \(Q\) whose negative partial derivatives \(q_s,q_t\) are in \([0,1]\) almost everywhere. Constants are immaterial. Define
\begin{equation}\label{pair:eq:Bdef}
 \CB=2-2\inf_{V\in\mathcal V}
        \int_Q \sum_{j=s,t}\dkl(q_j\mid\lambda_j)\dif s\dif t .
\end{equation}
The integrand is nonnegative. The separable benchmark \(V_0(s,t)=e^{-s}+e^{-t}\) has integral one, as follows from \(\int_Q(\lambda_j-r_j)=1\) and \(\int_Q l_jr_j=1\) for each \(j\).

An optimizer exists and is unique up to a constant. Normalize a minimizing sequence at the origin. The slope bounds give a locally uniformly convergent subsequence. Gradients converge almost everywhere at differentiability points of the limit by the two secant bounds for convex functions. Fatou's lemma gives attainment. Strict convexity of the integrand in the gradient gives uniqueness. Interchanging coordinates shows the normalized solution is symmetric.

\subsubsection{The supply cost}
Symmetrize the auction by a common random permutation of buyer labels before play, undoing it after play. The revenue and BIC constraints are preserved. Fix a good and a common interim probability \(q\). If \(U\) is uniform on \([0,1]\), feasibility implies
\begin{equation}\label{pair:eq:stop}
 \EE(q-z)_+\le \EE(U^{n-1}-z)_+,\qquad 0\le z\le1 .
\end{equation}
Indeed, if \(b=\PP(q>z)\), the left side is at most \((1-(1-b)^n)/n-bz\) by unit supply and independence. Maximization over \(b\) gives the right side. Integrating this inequality against nonnegative slope increments gives the same ordering for expectations of every increasing convex cost on \([0,1]\) with bounded slope.

I use the same identity for the upper bound and the construction. Write \(r_n(s)=(1-s/n)^{n-1}\) and \(r_{n,j}=r_n(s_j)\) for the interim win probabilities without reserves. Set
\[
 H_n(q)=(n-1)q^{n/(n-1)},\qquad \phi_n(q)=H_n(q)-nq/2,
\]
and \(D_H(q,r)=H(q)-H(r)-H'(r)(q-r)\). Since \(H_n'(r_{n,j})=n-s_j\) and \(R_0=\EE\sum_j(n-2s_j)r_{n,j}\), the revenue formula for a symmetric auction gives
\begin{align}
 R-R_0
 &=\EE\left[\sum_j s_j q_j-V\right]-2\EE\sum_jD_{H_n}(q_j,r_{n,j})\notag\\
 &\quad +2\EE\sum_j[\phi_n(q_j)-\phi_n(r_{n,j})] .\label{pair:eq:Pupper}
\end{align}
The expectation is over one buyer. The last two terms combine to \(\EE\sum_j(n-2s_j)(q_j-r_{n,j})\).

The last line vanishes if each \(q_j\) has the law of \(r_{n,j}\). In general it is at most \(2d\,2^{-n}\) by \eqref{pair:eq:stop}, since \((\phi_n)_+\) is increasing and convex and \(\min\phi_n=-2^{-n}\). Also \(n^2(\RevS-R_0)\to0\) for fixed \(d\).

For \(0\le s\le n\), \(0\le q\le1\), maximizing over \(q\) gives
\begin{equation}\label{pair:eq:tail}
 sq-2D_{H_n}(q,r_n(s))\le
 (2n-s)q-2H_n(q)\le 2(1-s/(2n))^n\le2e^{-s/2}.
\end{equation}
For \(s\le L\le2\ell\), uniformly in \(q\),
\begin{equation}\label{pair:eq:entropy}
 D_{H_n}(q,r_n(s))=\dkl(q\mid e^{-s})+O(1/n).
\end{equation}
Indeed,
\[
 D_{H_n}(q,r_n(s))=
 (n-1)(q^{n/(n-1)}-q)+(s-1)q+(1-s/n)^n .
\]
The first term differs from \(q\log q\) by at most \(q\log^2 q/[2(n-1)]\). The error in the last term is bounded by \(O(s^2 e^{-s}/n)\) in this range.

\subsubsection{Upper bound}
Return to the independent cutoff \(L\) of Appendix~\ref{pair:sec:scale}. Multiply \eqref{pair:eq:Pupper} by \(n^2\) and absorb the last line into an upper error of \(o(1)\). Then all coordinates above \(L\) contribute \(o(1)\) from above by \eqref{pair:eq:tail}. The regions with zero or one high bid contribute at most this error by nonnegativity of utility and the one-dimensional envelope identity. Three or more high coordinates cost \(O_d(\ell^4/n)\) from above. For each remaining pair the error from \eqref{pair:eq:entropy} is \(O(\ell^2/n)\). Its contribution is therefore at most the expected value on \(A\) of
\begin{equation}\label{pair:eq:BL}
 I_L(V)-2\int_{[0,L]^2}\sum_{j=s,t}\dkl(q_j\mid r_j)\dif s\dif t
\end{equation}
up to \(o(1)\).

The important boundary term can be calculated exactly. Splitting the square along the diagonal and integrating the nonfavorite coordinate gives
\[
 I_L(V)=\int_{[0,L]^2}\sum_{j=s,t}l_jq_j\dif s\dif t
       -\int_0^L s[V(s,L)+V(L,s)]\dif s .
\]
For instance on \(s<t\), integrate \((t-s)q_t\) to obtain the integral of \(V(s,t)-V(s,L)\). Combining the two triangles gives the formula. For any fixed \(M\), the expected subtracted term on \(A\) is at least \(2\int_0^M s e^{-s}\dif s-o(1)\) by Lemma~\ref{pair:lem:edges}, \(V(L,L)\ge0\), \(\PP(A)\to1\) and \(\int_s^L r_n(u)\dif u=(1-s/n)^n-(1-L/n)^n\). Taking \(M\to\infty\) makes this lower bound two.

For each coordinate,
\[
 l_j q_j-2\dkl(q_j\mid r_j)
   =2(\lambda_j-r_j)-2\dkl(q_j\mid\lambda_j).
\]
The positive terms integrate to four on \(Q\). The infimum of the sum of divergences on \([0,L]^2\) over all admissible utilities on that square increases to the infimum in \eqref{pair:eq:Bdef}. Restriction gives monotonicity and the upper bound. For the reverse inequality take near minimizers on expanding squares, normalize at zero and use the same compactness and Fatou argument as in \eqref{pair:eq:Bdef}. Thus \eqref{pair:eq:BL} contributes at most \(\CB+o(1)\) per pair. The bound is uniform over auctions earning at least \(\RevS\), so it bounds \(\RevB\).

\subsubsection{Menus that agree with separate sales in the tails}
I next show that any value in \eqref{pair:eq:Bdef} arbitrarily close to the optimum can be achieved with a smooth perturbation supported on a fixed square. This localization is what allows the same two-good calculation to apply for every fixed \(d\).

\begin{lemma}\label{pair:lem:smooth}
The infimum in \eqref{pair:eq:Bdef} is unchanged on restricting to symmetric \(V=V_0+w\) where \(w\) is smooth and nonnegative, is zero when either coordinate is at least some \(T\), and has zero normal derivative at each axis. The Hessian of \(V\) can be required to be positive definite everywhere, uniformly so on \([0,T]^2\). For these functions,
\begin{equation}\label{pair:eq:gain}
 2-2\int_Q\sum_j\dkl(q_j\mid\lambda_j)
   =\int_Q w-2\int_Q\sum_j\dkl(q_j\mid r_j).
\end{equation}
\end{lemma}
\begin{proof}
Consider a symmetric finite-energy utility. The integrals \(\int_Q l_j|q_j-r_j|\) are finite. To see this use \(zq\le\dkl(q\mid\lambda)+\lambda(e^z-1)\) with \(z=l_j/4\) on \(u_j>u_{-j}\), where \(\lambda_j e^{l_j/4}\) is integrable.

For almost every fixed \(t\), \(\int_t^\infty q_s(s,t)\dif s<\infty\), and \(V(s,t)\) has a finite limit as \(s\to\infty\). The uniform Lipschitz bound in \(t\) extends this assertion to every \(t\) and gives locally uniform convergence to a convex function of \(t\).

To identify this limit, fix \(M>0\). On \(0\le t\le M\) and \(s>M\), \(\lambda_t=e^{-t}\). By finite energy there are slices \(s\to\infty\) on which the integral of \(\dkl(q_t\mid e^{-t})\) over \([0,M]\) tends to zero. Since \(\dkl(p\mid r)\ge(p-r)^2/2\) for \(p,r\in[0,1]\), the limit function has derivative \(-e^{-t}\) there. This holds for every \(M\). Subtract a constant so that \(V(\infty,t)=e^{-t}\) and, by symmetry, \(V(s,\infty)=e^{-s}\).

Write \(w=V-V_0\). On \(s>t\),
\(w(s,t)=\int_s^\infty(q_s(v,t)-e^{-v})\dif v\).
Fubini's theorem and the preceding weighted integrability show that \(w\) is integrable on both triangles and
\(\int_Q w=\int_Q\sum_j l_j(q_j-r_j)\). The tilted divergence identity used above gives \eqref{pair:eq:gain} for this utility. Replacing \(V\) by \(\max(V,V_0)\) can only raise \eqref{pair:eq:gain}, because the negative part of \(w\) disappears and its divergence cost relative to \(r\) becomes zero on the replaced set. The two gradients agree almost everywhere on the equality set. I may thus take \(w\ge0\).

An integrable nonnegative Lipschitz function tends uniformly to zero at infinity, by disjoint balls around any hypothetical sequence bounded away from zero. For \(\epsilon>0\) replace \(V\) by \(\max(V-\epsilon,V_0)\). The perturbation now has compact support. The gain converges to the old gain as \(\epsilon\downarrow0\) by dominated convergence in \eqref{pair:eq:gain}. Mixing with an arbitrarily small positive weight on \(V_0\) gives a strictly positive lower Hessian bound on every compact square, in the sense of convexity after subtraction of a quadratic.

For smoothing, extend the resulting \(V\) to the plane by
\[
 V^e(s,t)=V(|s|,|t|)+|s|-s+|t|-t .
\]
This is convex. Indeed \(V(s,t)+s+t\) is convex and nondecreasing on the quadrant, so its composition with absolute values is convex. The extension of \(V_0\) is \(C^2\) with Hessian \(\operatorname{diag}(e^{-|s|},e^{-|t|})\).

Extend \(w\) evenly and convolve it with a nonnegative smooth, radially symmetric mollifier of small support. Adding this smoothed perturbation to \(V_0\) preserves a strictly positive Hessian on a fixed enlarged square, because the convolution of the extended baseline converges in \(C^2\) there and the mixture has a uniform positive lower bound. Elsewhere the result is the baseline. The normal derivatives of the perturbation vanish on the axes. The full utility's slopes therefore start at \(-1\) and increase along each own line to zero, so they remain admissible. The gain converges by almost-everywhere gradient convergence and bounded convergence on the enlarged square.
\end{proof}

\subsubsection{Implementing a two-good improvement in the finite auction}
Fix a perturbation \(w\) from Lemma~\ref{pair:lem:smooth}. Offer the buyer a choice between the baseline and a change to any one pair of goods. For \(s\in[0,n]^d\), put
\[
 W(s)=\max\{0,\max_{j<k}w(s_j,s_k)\},\qquad
 V_n(s)=\sum_j\int_{s_j}^n b(u)\dif u+W(s).
\]
The decreasing function \(b\) will be a small adjustment of \(r_n\). With exactly two shortfalls below \(T\), the perturbation equals \(w\) on that pair. Even with several high bids the buyer selects at most one pair. The choice of pair is independent of \(b\).

\begin{lemma}\label{pair:lem:calibration}
For all sufficiently large \(n\) there is a continuous \(b\) equal to \(r_n\) on \([T,n]\) such that
\[
 b(0)=1,\qquad \|b-r_n\|_{W^{1,\infty}[0,T]}=O_{w,d}(1/n).
\]
The resulting \(V_n\) is convex with slopes in \([-1,0]^d\), and for a uniform buyer each \(q_j=-\partial_j V_n\) has exactly the law of \(U^{n-1}\), \(U\) uniform on \([0,1]\).
\end{lemma}
\begin{proof}
Work with functions \(b\) on \([0,T]\) satisfying the endpoint conditions \(b(0)=1\), \(b(T)=r_n(T)\), and \(\operatorname{Lip}(b-r_n)\le\delta\) for a small fixed \(\delta>0\). Extend by \(r_n\) beyond \(T\). Convergence \(r_n\to e^{-s}\) in \(C^1[0,T]\) and strict convexity in Lemma~\ref{pair:lem:smooth} ensure that each option gives a convex utility, since it changes at most two coordinates. On each own line over \([0,T]\) it is strongly convex with a common modulus \(m>0\), independent of large \(n\) and of the other coordinates. This property is preserved by a maximum.

Each option has own slopes \(-1\) and \(-r_n(T)\) at the two endpoints because the perturbation has zero normal derivative there. Thus \(q_j\) decreases at speed at least \(m\) on the line, with downward jumps permitted. The endpoint values and the tails imply the slope constraints.

Let \(r_n^{-1}\) denote the decreasing inverse on \([r_n(T),1]\). Conditional on all other coordinates exceeding \(T\), the probability function on the line is \(b\). This event has probability \(1-\varepsilon=(1-T/n)^{d-1}\). Conditional on its complement, let \(H_b(z)\) be the mean length of the set of own shortfalls in \([0,T]\) for which \(q_j>z\). This is common to all goods by symmetry. The speed bound implies that \(H_b\) is decreasing and \(1/m\)-Lipschitz, with endpoint lengths \(T\) and zero. Also
\[
 \|H_b-H_{\tilde b}\|_\infty\le m^{-1}\|b-\tilde b\|_\infty .
\]
Indeed \(W\) is independent of \(b\) and the two probability functions differ by \(b-\tilde b\) almost everywhere on each line. Shifting the cutoff by the sup norm bounds the change in length by that amount divided by \(m\).

Define a map \(b\mapsto b_{\rm new}\) by taking its inverse to be
\[
 b_{\rm new}^{-1}(z)=
 \frac{r_n^{-1}(z)-\varepsilon H_b(z)}{1-\varepsilon}.
\]
The right side has the correct endpoints and differs from \(r_n^{-1}\) in \(W^{1,\infty}\) by \(O(\varepsilon)\), uniformly over the class. The derivatives of \(r_n^{-1}\) are bounded away from zero in magnitude and its second derivatives are uniformly bounded on this interval. Hence the displayed function is strictly decreasing, and its inverse differs from \(r_n\) in \(W^{1,\infty}\) by \(O(\varepsilon)\). To bound the derivative error, use the reciprocal derivative formula almost everywhere and the Lipschitz bound on \((r_n^{-1})'\) to compare at the two inverse arguments.

Thus for large \(n\) the map takes the class into itself. Inversion on this family is Lipschitz in sup norm by the lower bound on the absolute slopes of the inverses. The display and the estimate on \(H_b\) give a contraction with constant \(O(\varepsilon)\) on a closed subset of the sup-norm space of continuous functions.

At the fixed point the unconditional mean length above \(z\) in \([0,T]\) equals \(r_n^{-1}(z)\). Beyond \(T\), \(q_j=r_n(s_j)\). Therefore \(q_j\) has the claimed distribution on the entire interval.
\end{proof}

At any report choose a maximizing option in a fixed order and use the negative gradient of its utility as the probability vector. It gives a supporting slope even at ties, agrees with the almost-everywhere derivative and is measurable. Allocate each good to a highest \(q_j\) using a fixed tie rule. The rivals' draws of \(q_j\) are independent and continuous with distribution function \(z^{1/(n-1)}\), so at \emph{every} own report the winning probability is precisely \(q_j\). A type reporting \(x\) with shortfalls \(s\) pays the fraction
\[
 \frac{x\cdot q-V_n(s)/n}{x\cdot q}
\]
of the reported value of his realized bundle, taking the fraction to be zero at zero denominator. This lies in \([0,1]\) by the supporting inequality at the zero valuation, where \(V_n=0\), and by \(V_n\ge0\). The resulting interim rent is \(V_n(s)/n\). The supporting inequality at each report gives BIC. The mechanism is deterministic, has nonnegative payments and is ex post individually rational.

\paragraph{Revenue.}
By Lemma~\ref{pair:lem:calibration} the last line of \eqref{pair:eq:Pupper} vanishes. Also
\(\EE\int_{s_j}^n b(u)\dif u=\EE[s_j b(s_j)]\).
Substituting \(q_j=b(s_j)-\partial_j W\) therefore gives
\begin{equation}\label{pair:eq:finiteB}
 R-R_0=
 \EE\left[\sum_j s_j(-\partial_j W)-W\right]
 -2\EE\sum_j D_{H_n}(q_j,r_n(s_j)).
\end{equation}
The first expectation vanishes outside profiles with at least two coordinates below \(T\). Conditional on just one pair in that range, its integral over the pair is \(\int w\) by \eqref{pair:eq:two}. Three or more such coordinates contribute \(O_{w,d}(n^{-3})\).

Now consider the divergence term. On coordinates outside the perturbation with \(s_j\le T\), the adjustment is \(O(1/n)\), and the cost is \(O(1/n^2)\) by Taylor's formula on an interval bounded away from zero. The event \(s_j\le T\) has probability \(T/n\). On each isolated pair, \eqref{pair:eq:entropy} and uniform convergence of the adjusted slopes give the limiting divergence integral. For three or more coordinates below \(T\) all relevant divergence costs are bounded. Thus
\[
 \lim_{n\to\infty}n^2(R-\RevS)=
 \Kpair\left[\int_Q w-2\int_Q\sum_{j=s,t}\dkl(q_j\mid r_j)\right],
\]
where the probabilities on the right come from the fixed two-good utility. Lemma~\ref{pair:lem:smooth} proves the Bayesian lower bound by taking the supremum over these perturbations.

\subsubsection{Analytic bounds on the Bayesian constant}\label{pair:sec:bounds}
Write \(a=e^{-s/2}\) and \(b=e^{-t/2}\) in this subsection. Define the reference probabilities
\[
 Q_s^*=\frac{a(a+b)}{1+b},\qquad
 Q_t^*=\frac{b(a+b)}{1+a}.
\]
These are simply an auxiliary field. They need not be gradients of a common rent. Let \(g(v)=\log(1+e^{-v/2})\) for \(v\ge0\) and define
\[
 G_s=\log(Q_s^*/\lambda_s)=g(|s-t|)-g(t),\qquad
 G_t=g(|s-t|)-g(s).
\]
The vector \(G\) has zero divergence in the weak sense and zero normal component on the axes. Consequently \(\int_Q\sum_j G_j(q_j-r_j)=0\) for any compactly supported perturbation from Lemma~\ref{pair:lem:smooth}, by integration by parts. For each coordinate
\[
 \int_Q G_j r_j=\int_0^\infty e^{-v}g(v)\dif v=\tfrac12,\qquad
 \int_Q(Q_j^*-r_j)=2\log 2,\qquad
 \int_Q(\lambda_j-r_j)=1.
\]
For the first integral use \(\int_0^\infty[g(|s-t|)-g(t)]\dif t=\int_0^s g(v)\dif v\). For the second, \(Q_s^*-a^2=ab(1-a)/(1+b)\) and \(\dif s\dif t=4\dif a\dif b/(ab)\) with reversed limits. Substitution in \eqref{pair:eq:Bdef} yields
\begin{equation}\label{pair:eq:certificate}
 \CB=8\log 2-4-2\inf_{V}\int_Q
      \sum_{j=s,t}\dkl(q_j\mid Q_j^*),
\end{equation}
where the infimum is over the compact perturbations in Lemma~\ref{pair:lem:smooth}. This proves the upper bound.

For a lower bound take \(f(a)=a-a^2/2\) and
\[
 V=V_0+2f(a)f(b),\qquad
 q_s=a^2+a(1-a)f(b),\qquad q_t=b^2+b(1-b)f(a).
\]
The slopes have the required bounds. The Hessian has
\(V_{ss}=a^2(1-f(b))+a f(b)/2\),
\(V_{st}=ab(1-a)(1-b)/2\) and the transposed diagonal formula. Each diagonal is at least half the square of its own variable, which proves positive semidefiniteness. The perturbation and its derivatives decay as \(O(ab)\). The same integration by parts as in \eqref{pair:eq:certificate} is valid by taking squares to infinity. For the first coordinate,
\[
 q_s-Q_s^*=\frac{a(1-a)b^2(1-b)}{2(1+b)}\ge0,\quad
 \int_Q\frac{(q_s-Q_s^*)^2}{Q_s^*}
 =\int_0^1\int_0^1
 \frac{(1-a)^2 b^3(1-b)^2}{(1+b)(a+b)}\dif a\dif b
 \le\frac1{90}.
\]
Use \((1+b)(a+b)\ge b\) for the last step. The inequality
\(\dkl(q\mid p)\le(q-p)^2/(2p)\) for \(q\ge p>0\) follows by integrating the second derivative \(1/q\). Both integrals are finite. Applying the same integral identity to this trial utility in \eqref{pair:eq:Bdef} gives the lower bound. This completes the proof of Proposition~\ref{pair:th:main}.

\clearpage
\subsection{Which types are excluded as buyers enter?}\label{app:entry}

\begin{proof}[Proof of Proposition~\ref{prop:entry}]
Put \(k=d+1\), \(r=k^{-1/d}\), \(Q=[0,r]^d\). Suppress the index \(n\) on \(Z,u,q,\beta,G\) from Theorem~\ref{thm:main} and Section~\ref{sec:entry}. Let \(a_0\) be the largest \(s\) with \(s\mathbf 1\in Z\) and \(b_0=\max_{x\in Z}x_1\). By symmetry and downward closure,
\[
 [0,a_0]^d\subseteq Z\subseteq[0,b_0]^d,\qquad
 r/d\le a_0\le r\le b_0 .
\]
Indeed \(|Z|=r^d\), and averaging the points \(b_0e_j\in Z\) gives the first inequality for \(a_0\).

\paragraph{Finite markets.}
Write \(C=C_{\kappa_*}\), \(\psi(p)=\max_{x\in K}(x\cdot p-u(x))\). I use convexity of \(k\psi-C\) on \(K\). Lemma B.1 in the \href{https://arxiv.org/abs/2612.20462v1}{first version} proves this on \(\mathbb R^d\) for every threshold law. Here is a direct proof on the cube.

First take a smooth law in Appendix~\ref{app:fixed}, with the corresponding \(C,G,u\). Set \(f=(1-\epsilon)w_\epsilon+\epsilon|x|^2/2\) for the solution of \eqref{eq:pde} at rent cost one. For every interior \(p\), \(x\cdot p-f(x)\) has a unique maximizer by strong convexity of \(f\). The normal slopes 0 and 1 put it in the interior, where \(\nabla f(x)=p\). Put \(H=D^2 f\), \(B=D^2 C(\nabla f)\). The Hessians of \(w_\epsilon\) are uniformly bounded for this law by convexity and \eqref{eq:pde} and \(\nabla f-\nabla w_\epsilon=O(\epsilon)\). By \eqref{eq:pde},
\[
 \operatorname{tr}(BH)\le k+O(\epsilon),\qquad
 (k+O(\epsilon))H^{-1}\succeq B .
\]
The second bound follows by bounding the largest eigenvalue of \(H^{1/2}BH^{1/2}\) by its trace. Since \(D^2 f^*(\nabla f)=H^{-1}\) in the interior, \((k+c\epsilon)f^*-C\) is convex for some constant \(c\) depending on the law. Let \(\epsilon\downarrow0\) and then approximate \(\kappa_*\) by smooth laws. Costs and rents converge uniformly by Lemma~\ref{lem:fixed}, as do the conjugates taken over \(K\).

For the minimizing law \(\kappa_*\), \(G\) is continuous, so \(C\) is differentiable. By the definition of the conjugate, \(x\) and \(a_0\mathbf 1\) support \(\psi\) at \(q(x)\) and zero respectively. Taking directional derivatives along segments in \(K\) gives supporting slopes \(T(x)=kx-\beta(x)\) and \(ka_0\mathbf 1\) for \(k\psi-C\) there. Hence
\[
  (T(x)-ka_0\mathbf 1)\cdot q(x)\ge0.
\]
Let \(\tau=k^{-(n-1)}\). I claim that \(b_0\ge\min\{d/k,(1+\tau)a_0\}\). Otherwise take \(0<\eta<a_0\) small enough that \(kb_0<c=\min\{d,ka_0+k(a_0-\eta)\tau\}\). In the open region where \(0<x_j<\eta\) for \(j>1\) and \(kb_0<T_1(x)<c\),
\[
 k(a_0-\eta)\sum_{j>1}q_j(x)
 \le (T_1(x)-ka_0)q_1(x)< k(a_0-\eta)\tau .
\]
All scores except the first vanish there by the support bound following \eqref{eq:contact}. Since \(x_1>b_0\), \eqref{eq:div} gives \(\partial_1\beta_1=k\) almost everywhere in this region. Along almost every such coordinate line, \(T_1\) clipped to \([kb_0,c]\) is Lipschitz with zero derivative almost everywhere, yet its endpoint values are \(kb_0\) and \(c\). This contradiction proves the claim.

Since \((1+1/d)^d<e<d+1\), we have \(a_0\le r<d/k\) and hence \(b_0>a_0\). For any \(a_0<s<b_0\), convexity puts \(\{s\}\times[0,(1-s/b_0)r/d]^{d-1}\) in \(Z\), by mixing \(b_0e_1\) with \([0,r/d]^d\). Points with the other values positive and strictly inside these bounds lie in the interior of \(Z\). If each other value is in \((a_0,s)\), downward closure puts the type outside \(Z\). In every optimum the common rent has only the zero slope at interior points of \(Z\), while a zero slope outside \(Z\) would imply a global minimum. Both slices have positive \((d-1)\)-dimensional volume. Also \(|Z\triangle Q|>0\), since closed convex bodies agreeing almost everywhere coincide.

\paragraph{A comparison of scores.}
For \(t=\|x\|_\infty\) define
\[
 b(t)=\frac{(kt^d-1)_+}{dt^{d-1}},\qquad a(x)=b(t)x/t ,
\]
setting both to zero at the origin. The field \(a\) has the same normal traces as \(\beta\) and
\(\Div a=b'(t)+(d-1)b(t)/t=k\one_{K\setminus Q}\) almost everywhere. The difference in divergences therefore measures precisely where the two sets disagree.

Put \(B=\max_j\beta_j(x)\), \(p=\min(nu,1)\) and \(h=G(p)\). A largest bid has score \(B\) by symmetry and the supporting inequality applied to a transposition. The bound following \eqref{eq:contact} gives
\[
 B-k/n\le h\le B+\delta_n,\qquad
 \delta_n=\frac{k\log(nd)}{n-1}.
\]
Indeed for \(x_j\ge1/n\), \(nu(x)\ge q_j(x-e_j/n)\), so \(h\ge\beta_j(x)-k/n\) by the own-coordinate increment bound. Use the zero face value for smaller bids. For the upper bound, \(p\le nd\max_j q_j\) and \(1-(nd)^{-1/(n-1)}\le\log(nd)/(n-1)\).

We also have \((h-\beta_j)_+\partial_jh=O_d(1/n)\) almost everywhere. On \(0<q_j<p<1\), put \(z=q_j/p\). By the same contact bound applied to the increment and then to difference quotients at \(p\), the two factors are at most \(k\log(1/z)/(n-1)\) and \(knz/(n-1)\). Use \(z\log(1/z)\le1/e\). Elsewhere the product vanishes almost everywhere. In particular \(h\) is constant on each of the sets \(p=0,1\), and \(G\) is Lipschitz for each \(n\), so \(\partial_jh=0\) almost everywhere where \(q_j=0\).

Write \(R=h-b(t)\). Test the divergence difference with \(t^dR\). Since \(h=0\) on \(Z\) and \(b=0\) on \(Q\),
\[
 \int_K(\beta-a)\cdot\nabla(t^dR)\dif x
 =-k\int_Z t^db(t)\dif x-k\int_Q t^dh\dif x .
\]
Split \(\beta-a=Rx/t+(\beta-hx/t)\). The first term contributes at least \(\tfrac12\int_K t^{d-1}R^2\) since
\[
 2(Rx/t)\cdot\nabla(t^dR)= t^{d-1}R^2+\Div(t^{d-1}xR^2)
\]
and the boundary flux is nonnegative. The remaining integrand is
\[
 t^d(\beta-hx/t)\cdot\nabla h+
 \big[dt^{d-1}R-t^db'(t)\big](B-h).
\]
The first term is at least \(-O_d(1/n)\) by the product bound and \(\partial_jh\ge0\). Since \(0\le t^db'\le2\), the second is at least \(-2k/n-dt^{d-1}\delta_n|R|\), hence at least \(-t^{d-1}R^2/4-O_d(1/n)\) as \(\delta_n^2=O_d(1/n)\). We conclude that
\begin{equation}\label{eq:entry-test}
 \int_Z t^db(t)\dif x+\int_Q t^dh\dif x+\int_K t^{d-1}R^2\dif x=O_d(1/n).
\end{equation}

\paragraph{The two distances.}
Since \(t^d\) is uniform, the first integral is smallest for a given excess volume if that volume lies just above \(r^d\) in the variable \(t^d\). There \(t^db(t)\ge rk(t^d-r^d)/d\). Thus the integral is at least \(rk|Z\setminus Q|^2/(2d)\). Equal volumes give the symmetric difference bound.

In the sup norm the Hausdorff distance equals \(\max\{b_0-r,r-a_0\}\) by downward closure, with extremes at \(b_0e_1\) and \(r\mathbf 1\). For \(s=b_0-r>0\), mix \(b_0e_1\) with the cube \([0,r/d]^d\), giving the latter weight \(s/2\). The resulting box lies in \(Z\), has volume \((sr/(2d))^d\) and satisfies \(t\ge r+s/2\). Hence the first integral in \eqref{eq:entry-test} is at least \(\tfrac12(r/(2d))^d s^{d+1}\), since \(t^db(t)\ge kr^d(t-r)=t-r\) for \(t\ge r\).

For the other direction take \(s=r-a_0>0\). On \(U=(a_0,r)^d\subset Q\setminus Z\), let \(\phi\) be distance to its boundary. Its gradient is a signed coordinate vector almost everywhere. Since \(h\) vanishes for \(t\le r/d\), the second integral in \eqref{eq:entry-test} gives
\[
 s^{d+1}/2=k\int_U\phi\dif x
 =-\int_U\beta\cdot\nabla\phi\dif x
 \le\int_Q B\dif x\le(d/r)^d\int_Q t^dh\dif x+k/n=O_d(1/n).
\]
This proves the Hausdorff bound, also for the Euclidean norm by equivalence of norms.

The comparison also identifies the limiting highest score. Both \(h\) and \(b\) vanish for \(t\le r/d\), so \(\int_K R^2=O_d(1/n)\). For \(y=x+s e_j\in K\), \(s\ge0\), the supporting inequality gives \(p(y)\le(1+ns)\max\{p(x),q_j(y)\}\). The contact bound and \(\beta_j(y)\le h(x)+k/n+ks\) give
\[
 0\le h(y)-h(x)\le k/n+ks+k\log(1+ns)/(n-1)\le k/n+3ks .
\]
Thus a fixed discrepancy would persist on a box of fixed positive volume. It follows that \(h\) and hence \(B\) converge uniformly to \(b(t)\).
\end{proof}

\clearpage
\section{The cost of observing rival bids}\label{app:many}

I prove Theorem~\ref{mg:th:info}. Write \(W=W^*\) and \(L=d/n\) throughout this appendix. Here \(k\) denotes the number of rivals whose bids a buyer observes. After computing the variance in \eqref{mg:eq:sigma}, I construct a deviation that gives a lower bound on buyer rents. I then show how the seller can attain the revenue bound, first for fixed \(n\) and then for groups when \(n\) grows. Together the two arguments also locate the loss in revenue.

\begin{corollary}[Where the loss goes]\label{mg:cor:rent}
For fixed \(n\) with arbitrary sets \(I_i\), or for groups with varying \(n\), any sequence of auctions within \(o(\sqrt{L\log L})\) of optimal revenue loses only \(o(\sqrt{L\log L})\) of efficient welfare. The rest of the revenue loss is expected buyer utility. With \(n\) fixed the expected utility of buyer \(i\) is asymptotic to \(\sigma_{n,k_i}\sqrt{d\log L}\).
\end{corollary}

\subsection{The source of the coefficient}
For one good let \(X\) be the buyer's value and \(M\) the highest rival bid. Under efficient trade the buyer's surplus over the rival bid is \((X-M)_+\). Conditional on his value and the observed bids, the expectation of this surplus is
\begin{equation}\label{mg:eq:f}
 f(X,Z)=\EE[(X-M)_+\mid X,\text{observed bids}]
       =\frac{(X^h-Z^h)_+}{h},\qquad h=n-k,
\end{equation}
where \(Z\) is the highest observed bid or zero if there is none. Its derivative in \(X\) is the conditional probability of winning under efficient trade, almost everywhere. A fixed buyer's \(d\) pairs \((X_j,Z_j)\) are independent.

\begin{lemma}\label{mg:lem:variance}
The coefficient in \eqref{mg:eq:sigma} is given by
\[
 \sigma_{n,k}^2=\EE_Z\Var_X f(X,Z),\qquad
 \EE f(X,Z)=\frac1{n(n+1)}.
\]
\end{lemma}
\begin{proof}
Use \(f(X,Z)=\int_0^1\one_{\{X>s\}}\one_{\{Z<s\}}s^{h-1}\dif s\). For \(0<s<t<1\) the covariance of the two upper-tail indicators of \(X\) equals \(s(1-t)\). The probability that \(Z<s\) equals \(s^k\). Thus
\[
 \EE_Z\Var_X f(X,Z)
  =2\int_0^1 t^{h-1}(1-t)\int_0^t s^{k+h}\dif s\dif t
  =\frac{2}{(n+1)(n+h+1)(n+h+2)}.
\]
The mean is \(\int_0^1(1-s)s^{n-1}\dif s\). This proves both formulas.
\end{proof}

\subsection{How much rent buyers can secure by shading their bids}\label{mg:sec:lower}

Let \(a_{ij}\) be the probability of assigning good \(j\) to buyer \(i\) and \(e_{ij}\) the corresponding efficient indicator. Write \(\mathcal L=W^*-W(M)\) for the loss in surplus and \(\overline U_i\) for the buyer's ex ante utility under truthful bidding. Then
\[
 W-R=\mathcal L+\sum_i \overline U_i,\qquad \mathcal L\ge0,\quad \overline U_i\ge0 .
\]
For a sequence whose loss \(W-R\) is \(O(\sqrt{L\log L})\) I show
\begin{equation}\label{mg:eq:rent}
 \sum_i \overline U_i\ \ge\ (1-o(1))\sqrt{d\log L}\sum_i\sigma_{n,k_i}.
\end{equation}
All estimates are uniform in the observation sets. Since \(\sigma_{n,k}\) lies between two absolute positive multiples of \(n^{-3/2}\), the right side has order \(\sqrt{L\log L}\). Any sequence violating the lower bound on \(W-R\) must therefore have a subsequence on which the assumed upper bound on losses holds. With \(n\) fixed the proof gives the separate bound on each \(\overline U_i\).

Fix a buyer and suppress his index. Let \(Y\) denote a report and let \(Z\) stand for the observed maximum on each good. I change only the distribution of this buyer's report, conditional on the information he has. Choose \(\epsilon\in(0,1/2)\) and a large fixed \(K\). With \(c=(1-K/n)_+\) truncate the efficient utility function at the lower end by
\[
 b(y,z)=f(y,z)-f(\min(y,c),z),\qquad
 0\le b\le K/n,\qquad \EE_X b(X,z)\le K^2/n^2.
\]
Write \(\sigma=\sigma_{n,k}\) and \(\tau^2=\EE_Z\Var_X b(X,Z)\). Then
\begin{equation}\label{mg:eq:trunc}
 (1-\epsilon)\sigma^2\le\tau^2
       \le\EE_Z\Cov_X(f(X,Z),b(X,Z))\le\sigma^2
\end{equation}
for \(K\) large enough, uniformly in \(n,k\). The second and third signs follow from monotonicity of \(b\) and \(f-b\). For the first, the conditional standard deviation in the averaged \(L^2\) norm changes by at most \(\|f-b\|_2\). By conditional Jensen,
\[
 \|f-b\|_2^2\le\EE(\min(X,c)-M)_+^2
  =\frac{2}{n(n+1)}\left[\frac{c^{n+2}}{n+2}+(1-c)c^{n+1}\right]
  \le \frac{2(1+K)e^{-K}}{n^3}.
\]
For \(n\le K\) the left side is zero.

\paragraph{A slightly lower report.}
Put
\[
 \theta=(1-\epsilon)\frac{\sqrt{\log L}}{\sqrt d\,\sigma}.
\]
Since \(\theta K/n=O_K(\sqrt{\log L/L})=o(1)\), the following densities are strictly positive for large \(L\). Write \(\bar b_z=\int_0^1 b(s,z)\dif s\). Conditional on the observed bids, draw the coordinates \(Y_j\) independently, using \(z=Z_j\) and
\begin{equation}\label{mg:eq:tilt}
 p_z(y)=1+\theta(\bar b_z-b(y,z)),
 \qquad H_z(y)=\int_0^y p_z(s)\dif s .
\end{equation}
Each density integrates to one. Thus \(X_j=H_{Z_j}(Y_j)\) are independent uniforms independent of all rival bids. Equivalently, a buyer of type \(X\) can report \(Y_j=H_{Z_j}^{-1}(X_j)\) using only the bids he sees. Since \(b\) is nondecreasing,
\begin{equation}\label{mg:eq:displacement}
 0\le D_z(y)=H_z(y)-y=\theta\Psi_z(y)\le\theta K^2/n^2,\qquad
 \Psi_z(y)=\int_0^y(\bar b_z-b(s,z))\dif s .
\end{equation}
Indeed the integral is concave with zero endpoints, and \(\Psi_z(y)\le\bar b_z\).

Denote expectations under this coupling by \(\widetilde{\EE}\). For the efficient allocation \(e_j(Y)\) at the buyer's new report against truthful rivals,
\begin{align}
 \widetilde{\EE}\sum_j D_{Z_j}(Y_j)e_j(Y)
    &=(1+o(1))d\theta\,\EE_Z\int_0^1\Psi_Z(y)\partial_y f(y,Z)\dif y \nonumber\\
    &=(1+o(1))d\theta\,\EE_Z\Cov_X(f(X,Z),b(X,Z)).
                                                    \label{mg:eq:ideal}
\end{align}
The first line uses \(p_z=1+o(1)\) uniformly and independence of unobserved rival bids conditional on the information. The second integrates by parts, using \(\Psi_z(0)=\Psi_z(1)=0\).

Write \(v(r;s)\) for the expected utility of type \(r\) reporting truthfully conditional on the full vector \(s\) of observed rival bids, and \(q(r;s)\) for his conditional allocation. Applying \eqref{eq:partial} in both directions at \(r\) and zero gives \(0\le v(r;s)-v(0;s)\le d\). Integrability of payments at report zero makes \(v(0;s)\) integrable. Interim IR gives \(\EE_s v(0;s)\ge0\). Now apply \eqref{eq:partial} to type \(X\) reporting \(Y\). Conditional on \(s\),
\[
 v(X;s)\ge v(Y;s)+(X-Y)\cdot q(Y;s)\ge v(0;s)+(X-Y)\cdot q(Y;s).
\]
Averaging over the original law of \(X,s\) and integrating out the unobserved rivals gives
\begin{equation}\label{mg:eq:deviation}
 \overline U_i\ge\widetilde{\EE}\sum_j D_{Z_j}(Y_j)a_{ij}(Y,X_{-i}).
\end{equation}
Thus the rent bound requires participation only before rival bids are observed.

\paragraph{Why the seller still has to serve these reports.}
Compare the distribution of \((Y,X_{-i})\) with that of truthful reports. Its likelihood ratio is \(P=\prod_j p_{Z_j}(Y_j)\). Under the changed law,
\begin{equation}\label{mg:eq:likelihood}
 \widetilde{\EE}\log P=(1+o(1))d\theta^2\tau^2/2,\qquad
 \widetilde{\Var}(\log P)=O_K(\log L).
\end{equation}
To see this, take expectations under the original law of \(X,Z\) on one good and put \(v=p_Z(X)-1\). Then \(\EE v=0\), \(\EE v^2=\theta^2\tau^2\) and \(\|v\|_\infty=o(1)\). The first and second moments of the log likelihood on this good under the new law are
\[
 \EE[(1+v)\log(1+v)]=(\tfrac12+o(1))\theta^2\tau^2,\qquad
 \EE[(1+v)\log^2(1+v)]=O(\theta^2\tau^2).
\]
Taylor's remainder in the first estimate is \(O(\|v\|_\infty\EE v^2)\). Sum over independent goods and use \(d\theta^2\tau^2\le\log L\).

Choose \((1-\epsilon)^2/2<\alpha<1/2\). By \eqref{mg:eq:trunc}, \eqref{mg:eq:likelihood} and Chebyshev's inequality,
\[
 \widetilde{\Pr}\{P>L^\alpha\}=o(1)
\]
uniformly for every buyer. Under the coupling, the number of efficient wins at \(Y\) is no greater than at the uniform \(X\). The latter has second moment at most \(L^2+L\). Cauchy--Schwarz bounds the expected number of efficient wins on this exceptional event by \(o(L)\) for each buyer.

Fix \(0<\eta<1\). Under truthful bidding the top two bids on a good are within \(\eta/n\) with probability \(1-(1-\eta/n)^n\le\eta\). By symmetry a given buyer wins by such a margin with probability at most \(\eta/n\). Under his changed law this probability is at most \((1+o(1))\eta/n\), since the density ratio on this one good is \(1+o(1)\).

At a wider margin, passing over the highest bidder costs at least \(\eta/n\) in surplus per unit of missed allocation. On \(P\le L^\alpha\), bound the expected number of these missed wins by \(L^\alpha\) times the corresponding count under truthful bidding. Averaging over buyers, with \(\widetilde{\EE}_i\) referring to the change by buyer \(i\) alone, gives
\[
 \frac1n\sum_i\widetilde{\EE}_i\sum_j e_{ij}(Y_i,X_{-i})
                  (1-a_{ij}(Y_i,X_{-i}))
 \le o(L)+(1+o(1))\eta L+L^\alpha\mathcal L/\eta.
\]
Divide by \(L\) and hold \(\eta\) fixed. Since \(\alpha<1/2\) and \(\mathcal L=O(\sqrt{L\log L})\), the limsup is at most \(\eta\). Letting \(\eta\) decrease to zero proves that the average count is \(o(L)\).

By \eqref{mg:eq:displacement}, replacing \(a\) with \(e\) for the lower bound in \eqref{mg:eq:deviation} thus costs \(o(\sqrt{L\log L})\) in the sum over buyers. Indeed, \(\max_i(\theta_i/n^2)=O(\sqrt{\log L/L}/n)\), and the total error in counts is \(o(nL)\). Contributions of extra allocations are nonnegative.

Combining \eqref{mg:eq:ideal}, \eqref{mg:eq:trunc} and \eqref{mg:eq:deviation} yields the coefficient \((1-\epsilon)^2\) in \eqref{mg:eq:rent}. Taking \(\epsilon\) to zero proves the lower bound. If \(n\) is fixed, each buyer's error count is \(o(L)\) separately, giving the individual conclusion.

\subsection{Entry fees with a fixed number of buyers}\label{mg:sec:bounded}
Fix \(n\) and any pattern of observation. For each buyer \(i\) and each realization \(s\) of the rival bids he observes, write
\[
 T_i(x;s)=\sum_{j=1}^d f(x_j,Z_j),\qquad
 \bar T_i(s)=\EE_X T_i(X;s),\qquad
 a_i=(1+\epsilon)\sigma_{n,k_i}\sqrt{d\log L}.
\]
Here \(a_i\) denotes a rent allowance, separate from the allocation probabilities \(a_{ij}\). Set the fee in the conditional utility calculation to
\(F_i(s)=(\bar T_i(s)-a_i)_+\). A report qualifies if \(T_i(x;s)\ge F_i(s)\). On each good find the highest bid among \emph{all} buyers, breaking ties in fixed order. Give the good to this buyer if he qualifies, and otherwise withhold it.

Holding observed rival reports fixed, buyer \(i\)'s conditional allocation vector supports
\begin{equation}\label{mg:eq:conditional}
 v_i(x;s)=(T_i(x;s)-F_i(s))_+ .
\end{equation}
For a qualifying report and each realization of hidden bids, the win indicator under the fixed tie order is a supporting slope of \((x_j-M_j)_+\), where \(M_j\) is the highest rival bid on good \(j\). This holds even at ties and endpoints. Conditional expectations give a supporting vector of \(T_i\). A report below the threshold gets the zero vector. At equality either branch supports \eqref{mg:eq:conditional}.

Let \(q\) denote this vector of conditional winning probabilities. Charge the fraction \(1-v_i(x;s)/(x\cdot q)\) of the reported value of his realized bundle, with zero charge at zero denominator. The supporting inequality at zero gives \(0\le v_i\le x\cdot q\). Hence expected payments give exactly \eqref{mg:eq:conditional}, truthful bidding is optimal for every realization of the observed bids, and the auction satisfies ex post IR with nonnegative payments.

The expectation of \eqref{mg:eq:conditional} is at most \(a_i+O(\sqrt d)\) by bounding the mean absolute deviation of \(T_i-\bar T_i\). A failure to qualify requires \(T_i-\bar T_i<-a_i\). This is a sum of independent centered bounded variables with variance \(d\sigma_{n,k_i}^2\). For any fixed \(\epsilon>0\) the probability is at most
\[
 \exp\left\{-\frac{a_i^2}{2d\sigma_{n,k_i}^2}+o(\log L)\right\}
       =L^{-(1+\epsilon)^2/2+o(1)} .
\]
For example apply the exponential Markov inequality at \(a_i/(d\sigma_{n,k_i}^2)\) and expand the log moment generating function with error \(O(d(a_i/d)^3)\) for fixed \(n\). Even charging \(d\) lost welfare whenever one buyer fails costs \(o(\sqrt{L\log L})\) here. Letting \(\epsilon\) decrease to zero yields \eqref{mg:eq:info} for fixed \(n\). This concludes the proof for arbitrary fixed observation patterns and proves Corollary~\ref{mg:cor:rent} in that case by the lower bound.

\subsection{Many buyers as well as many goods}\label{mg:sec:groups}

When \(n\) grows, the seller may lose too much surplus by withholding every good whose highest bidder fails to qualify. I choose the entrants jointly within each group. Each good then goes to the highest bidder among the entrants. To decide whom to admit, the seller needs the distribution of bids that other groups enter. A fixed point makes this distribution agree with the one generated by the admission decisions. With singleton groups the construction gives a BIC auction. With a single group it gives an affine maximizer with a cost per entrant.

Let \(\mathcal G\) be a partition. I take \(n\to\infty\) and \(L\to\infty\). For a group \(G\) of size \(g\) put \(h=n-g+1\), \(\sigma_G=\sigma_{n,g-1}\) and \(\mu=1/[n(n+1)]\). Use the same fee for all its members:
\begin{equation}\label{mg:eq:groupfee}
 P_G=d\mu-(1+\epsilon)\sigma_G\sqrt{d\log L}.
\end{equation}
This is positive for all sufficiently large \(L\) uniformly in the groups, since the relative deduction is \(O(\sqrt{\log L/L})\).

\subsubsection{Choosing and charging the entrants}

For each group let \(C_G(t)\) be a proposed distribution function for its highest entered bid on a single good, counting no bid as zero. Given the proposals set
\[
 \phi_G(a)=\int_0^a\prod_{H\ne G} C_H(t)\dif t,\qquad
 B_G(x_G)=\max_{S\subseteq G}
      \left\{\sum_{j=1}^d\phi_G\!\left(\max_{i\in S}x_{ij}\right)-P_G|S|\right\},
\]
taking the empty maximum inside \(\phi_G\) to be zero. Admit the maximizing \(S_G\). Choose a fixed order on subsets for ties. The winner on each good is the highest positive bid among the entered buyers or the seller if there is none. Break bid ties by one fixed order on all buyers. With independent continuous values the realized positive bids have no atom.

\begin{lemma}\label{mg:lem:fixed}
There exist proposals equal to the distributions actually generated by this rule on each good.
\end{lemma}
\begin{proof}
For group \(G\) take the compact convex set of nondecreasing \(g\)-Lipschitz functions on \([0,1]\) between \(t^g\) and 1 with value 1 at the upper endpoint. The distribution of a group maximum may have an atom at zero. It lies in this set because the maximum is either zero or one of \(g\) uniform bids. Its distribution is the same across goods by symmetry of the objective and tie order.

To check continuity in the product uniform norm, observe first that the functions \(\phi_G\) converge uniformly under uniform convergence of the proposals, and each is strictly increasing since \(\prod_{H\ne G} C_H(t)\ge t^{n-g}\) for \(t>0\).

The maximizing set is almost surely unique. On each strict ordering of each good, a tie between subsets with different lists of winning bids has probability zero by varying a single differing winning bid. Two distinct maximizing sets cannot have identical winners on every good, since an entrant winning no good inside the group could be removed to save the strictly positive fee. This argument is for the within-group maxima before competing against other groups.

Consequently the selected sets converge almost surely as proposals converge. This gives pointwise convergence of the new distribution functions, even at zero by eventual equality of sets, and uniform convergence by the common Lipschitz bound. Apply the Schauder fixed point theorem on the product of the indicated compact convex sets.
\end{proof}

Fix these proposals. For \(i\in G\) prescribe conditional rent
\[
 V_i(x_G)=B_G(x_G)-B_G(0,x_{G\setminus\{i\}}).
\]
This is nonnegative and convex in own bids. Conditional on the bids in \(G\), let \(M_{-G}\) be the highest bid entered on a good by the other groups, or zero if there is none. Their entry decisions depend only on their own bids. Thus \(\phi_G(a)=\EE[(a-M_{-G})_+]\). For a fixed maximizing set, the win indicator on a good gives a supporting slope in the buyer's bid for the realized surplus over \(M_{-G}\), with slope zero when the buyer is absent or bids zero. This holds also at ties. Taking expectations and using the same set as a candidate at other reports gives the conditional allocation as a supporting vector of \(V_i\).

The proportional payment rule in Appendix~\ref{mg:sec:bounded} implements \(V_i\) exactly and satisfies ex post IR. In the single-group case \(\phi_G(a)=a\) and the allocation is the deterministic affine maximizer of reported surplus less \(P_G\) per distinct winner. The marginal-contribution payments then give the same normalized utility.

\subsubsection{Rare failures to enter}

The outside option of omitting a buyer can be compared with his contribution when all members are present. If \(i\notin S_G\), the gain from adding him to \(S_G\) is nonpositive. His marginal contribution before subtracting the fee is at least his contribution to \(G\setminus\{i\}\), because the maximum of the other entered bids is weakly lower. Since \(\phi_G'(t)\ge t^{n-g}\), this gives the necessary condition
\begin{equation}\label{mg:eq:absent}
 \sum_{j=1}^d Y_{ij}\le P_G,\qquad
 Y_{ij}=\frac{(X_{ij}^{h}-Z_{ij}^{h})_+}{h},
 \quad Z_{ij}=\max_{\ell\in G\setminus\{i\}}X_{\ell j}.
\end{equation}
Only one \(Y_{ij}\) in a group can be positive on each good.

\begin{lemma}\label{mg:lem:jointfail}
For some fixed \(\alpha>1/2\) and all sufficiently large \(n,L\), put \(p=L^{-\alpha}\). Conditional on the full vector of bids for any one good, the probability that every member of a given set \(A\) of buyers is absent is at most \(p^{|A|}\). The bound is uniform over groups and the bids conditioned on.
\end{lemma}
\begin{proof}
It suffices to work within a single group by independence. Write \(Y\) for one summand in \eqref{mg:eq:absent}. I have \(\EE Y=\mu\) and, by direct integration of \eqref{mg:eq:f},
\[
 \EE Y^2=\frac{2}{n(n+h)(n+h+1)},\qquad
 \frac{\EE Y^2}{\sigma_G^2}
 =\frac{(n+1)(n+h+2)}{n(n+h)}=1+O(1/n)
\]
uniformly in \(1\le h\le n\). Since \(\sigma_G^2=\EE_Z\Var_X Y\), this gives
\(\Var(\EE[Y\mid Z])\le\EE Y^2-\sigma_G^2=O(\sigma_G^2/n)\), explaining the common fee in Section~\ref{sec:intinfo}.
For \(t\ge0\), the joint exponential moment on a single good satisfies
\[
 \EE\prod_{i\in A} e^{-tY_{ij}}
   =1-\sum_{i\in A}\EE(1-e^{-tY_{ij}})
   \le\prod_{i\in A}\EE e^{-tY_{ij}},
\]
since at most one summand is positive. Omit the conditioned good from \eqref{mg:eq:absent}. By independence across the other goods and the exponential Markov inequality, the conditional probability is at most
\[
 \left[e^{tP_G}(\EE e^{-tY})^{d-1}\right]^{|A|}.
\]
Using \(e^{-v}\le1-v+v^2/2\) for \(v\ge0\) and minimizing the quadratic upper bound on the log bracket gives
\[
 \log\big[e^{tP_G}(\EE e^{-tY})^{d-1}\big]
    \le -\frac{((d-1)\mu-P_G)^2}{2(d-1)\EE Y^2}
    =-\big((1+\epsilon)^2/2+o(1)\big)\log L .
\]
Here \(t=((d-1)\mu-P_G)/((d-1)\EE Y^2)>0\) eventually and \(\mu/(\sigma_G\sqrt{d\log L})=o(1)\) uniformly. Choose any \(\alpha\) strictly between \(1/2\) and \((1+\epsilon)^2/2\).
\end{proof}

\subsubsection{Accounting for the reallocations}

For each good, the probability that no entered bid is above \(t\) is bounded by \((t+p(1-t))^n\), by conditioning on bids and applying Lemma~\ref{mg:lem:jointfail} to all bids above \(t\). The expected welfare loss is at most
\begin{equation}\label{mg:eq:wl}
 d\int_0^1\left[(t+p(1-t))^n-t^n\right]\dif t
 \le\frac{dp}{(1-p)(n+1)}=o(\sqrt{L\log L}).
\end{equation}
The analogous bound for a group gives \(C_H(t)\le(t+p(1-t))^{|H|}\).

A buyer who is absent has zero rent. For a member of \(S_G\), compare \(B_G\) with the offer obtained on deleting him while keeping everyone else in \(S_G\). Summing yields
\[
 \sum_{i\in G}V_i\le
 \sum_j\left[\phi_G(X_{(1)j}^{G})-\phi_G(X_{(2)j}^{G})\right]
              -P_G|S_G|,
\]
where the order statistics are the highest and second highest \emph{entered} bids in \(G\), padding with zeros. At any \(t>0\) the probability that exactly one member of \(G\) is entered above \(t\) is at most
\(g(1-t)(t+p(1-t))^{g-1}\). Indeed fix the unique member and require every other member bidding above \(t\) to be absent, then sum the conditional bound of Lemma~\ref{mg:lem:jointfail}. Thus the expected difference on one good is at most
\[
 g\int_0^1(1-t)(t+p(1-t))^{n-1}\dif t
    \le \frac{g\mu}{(1-p)^2}.
\]
Finally \(\EE|S_G|\ge g(1-p)\). Summing these bounds and using \eqref{mg:eq:groupfee} gives
\[
 \sum_i\EE V_i
 \le (1+\epsilon)\sqrt{d\log L}\sum_{G\in\mathcal G}|G|\sigma_G
        +O(Lp).
\]
Since \(Lp=o(\sqrt{L\log L})\), \eqref{mg:eq:wl} and \(\epsilon\downarrow0\) prove the growing-market upper bound. Together with Appendix~\ref{mg:sec:bounded} this covers every sequence with \(L\to\infty\) by taking subsequences with \(n\) constant or tending to infinity. Choosing \(\epsilon\) successively smaller once each fixed-\(\epsilon\) estimate applies gives a sequence of deterministic auctions with nonnegative payments and ex post IR attaining the stated first order. The lower bound in Appendix~\ref{mg:sec:lower} now also proves the welfare and utility conclusions in Corollary~\ref{mg:cor:rent}.

\clearpage
\section{Computation and approximation}\label{app:raw}

The first program minimizes a revenue bound over score tables. The second gives an independent lower bound. After proving the revenue estimates, I show why a nearly optimal table identifies scores and why a nearly optimal rent estimate is accurate at every type.

For the proofs of Propositions~\ref{thm:raw} and~\ref{prop:sharp-grid}, put \(k=d+1\). For a field \(b:K\to K\) whose components have the same distribution at a uniform draw \(X\), put \(\mathcal R(b)=d\,\EE\max_{i\le n}b_1(X_i)\). Write \(V=\RevB/n=F(\kappa_*)\) for optimal revenue per buyer. By \eqref{eq:revenue}, \(\mathcal R(\beta)=nV\). I use the constants \(L_G=k^{n-1}/(n-1)\) and \(C=2(k+dL_G)\) from Appendix~\ref{app:regular}.

\subsection{A linear program for the score table}\label{app:tables}

Divide \([0,1]\) into \(L\) equal intervals and put \(c_i=\min\{\lfloor Lx_i\rfloor,L-1\}\). To score good \(j\), let \(r=c_j\) and let \(h=c_{-j}\) list the other interval indices in increasing order, with repetitions. Choose a row \(0=a_{0,h}\le\cdots\le a_{L,h}=1\) for each \(h\) and set
\begin{equation}\label{eq:raw-score}
 b^a_j(x)=(1-t)a_{r,h}+t a_{r+1,h},\qquad t=Lx_j-r .
\end{equation}
For each sorted cell \(c\), impose
\begin{equation}\label{eq:grid-cap}
 L\sum_{j=1}^d(a_{c_j+1,c_{-j}}-a_{c_j,c_{-j}})\le k .
\end{equation}

Consider any table satisfying \eqref{eq:raw-score} and \eqref{eq:grid-cap}. Write \(b=b^a\). Across any common face the two cells agree on the normal component of \(b\). On the boundary of \(K\) the normal component agrees with that of \(x\). Integrating by parts on each cell, for every nonnegative Lipschitz \(v\) we have
\begin{equation}\label{eq:table-ip}
 J(v)=\int_K b\cdot\nabla v\dif x-\int_K(k-\Div b)v\dif x
 \le\int_K b\cdot\nabla v\dif x .
\end{equation}
Apply this to \(u\). The expected sum of scores assigned by the optimal auction is \(n\int_K b\cdot q\dif x\). For each good, the assigned score is at most the highest score. Thus \(\RevB\le\mathcal R(b)\).

Let \(t=(r,h)\) index the cells for good 1 after sorting the other bids. Write \(m_s(h)\) for the multiplicity of \(s\) in \(h\). The midpoint score and the mass of this group are
\[
 v_t=\tfrac12(a_{r,h}+a_{r+1,h}),\qquad
 \pi_t=\frac{(d-1)!}{L^d\prod_s m_s(h)!}.
\]
Let \(A(a)=\EE\max_i v_{t_i}\) for independent draws from \(\pi\). Conditional on the cells, \(v_{t_i}\) is the mean score of buyer \(i\) and his score is within \(k/(2L)\) of this mean. Jensen's inequality gives
\begin{equation}\label{eq:midpoint-max}
 A(a)\le\mathcal R(b)/d\le A(a)+k/(2L).
\end{equation}

For the reverse comparison take \(a^*\) to be the average of the true normal score on each face. The averages are symmetric across goods and nondecreasing along each row. Integrating \eqref{eq:div} over a cell gives \eqref{eq:grid-cap}. On a line through the cell let \(g(z)\) be the true score as the own bid traverses the interval, with \(0\le z\le1\) in local coordinates. Since \(0\le g'\le k/L\),
\[
 \frac{g(0)+g(1)}2-\int_0^1g(z)\dif z
 =\int_0^1(z-\tfrac12)g'(z)\dif z\le\frac{k}{8L}.
\]
Average over the other coordinates of the cell. The midpoint for \(a^*\) exceeds the conditional mean of the true score by at most \(k/(8L)\). Taking the largest of the conditional means and using Jensen's inequality again gives
\begin{equation}\label{eq:midpoint-witness}
 A(a^*)\le\RevB/d+k/(8L).
\end{equation}
Taking the maximum leaves the error independent of the number of buyers.

\paragraph{Pricing competition.}
Choose \(0=p_0<\cdots<p_B=1\). On interval \(\ell\), \(0\le\ell<B\), write \(\lambda_\ell=p_{\ell+1}-p_\ell\) and \(m_\ell=(p_{\ell+1}^n-p_\ell^n)/\lambda_\ell\). Let \(g_B\) interpolate \(p^n\) with these slopes. If \(M\) is the distribution function of \(v_t\), then
\[
 A_B(a)=\int_0^1[1-g_B(M(z))]\dif z,\qquad
 0\le A(a)-A_B(a)\le e_B
\]
whenever \(0\le g_B(p)-p^n\le e_B\) on \([0,1]\).

Match groups of masses \(\pi_t\) to slopes of masses \(\lambda_\ell\). Exchanging two crossed assignments weakly raises the mean product of scores and slopes. In the increasing assignment, the scores above \(z\) receive the highest \(1-M(z)\) fraction of slopes. These slopes integrate to \(1-g_B(M(z))\). Integrating over \(z\) shows that the maximum mean product is \(A_B(a)\), allowing a group to split at a quantile.

The dual of this matching problem gives a linear program in the table and two lists of prices. Subject to the row restrictions and \eqref{eq:grid-cap}, put
\begin{equation}\label{eq:table-lp}
 \begin{aligned}
 P_{L,B}&=d\min_{a,y,w}
 \left\{\sum_t\pi_t y_t+\sum_{\ell=0}^{B-1}\lambda_\ell w_\ell\right\},\\
 &\quad y_t+w_\ell\ge m_\ell v_t\quad\text{for all }t,\ell,\qquad
 w_0=0,\quad 0\le y_t,w_\ell\le n .
 \end{aligned}
\end{equation}
For \(L,B\ge2\), the program has \((2L-1)\binom{L+d-2}{d-1}+B-1\) variables. For every minimizing table \(a\),
\begin{equation}\label{eq:table-bound}
 P_{L,B}-\frac{dk}{8L}\le\RevB
 \le d\,\EE\max_{i\le n} b^a_1(X_i)
 \le P_{L,B}+d\left(\frac{k}{2L}+e_B\right).
\end{equation}

Fix a table. The objective divided by \(d\) bounds the mean product from above.
To attain equality, take a \(p_i\)-quantile \(z_i\) of \(v_t\) and set \(w_\ell=\sum_{i=1}^\ell(m_i-m_{i-1})z_i\), \(y_t=\max_\ell(m_\ell v_t-w_\ell)\). Successive lines cross at the \(z_i\), so the constraints bind along the increasing assignment. The prices belong to the stated intervals since \(0\le m_\ell\le n\) and \(0\le z_i\le1\). Thus \(P_{L,B}=d\min_a A_B(a)\). Applying \eqref{eq:midpoint-witness} at \(a^*\) and \eqref{eq:midpoint-max} at any minimizer proves \eqref{eq:table-bound}.

\paragraph{Choosing the quantiles.}
Equal intervals give \(e_B=n(n-1)/(8B^2)\) by the second derivative bound. Taking \(B=L^d\) on this grid even gives \(A_B=A\), since each cumulative mass is then a knot. For many buyers, small changes near the top of the distribution matter most. I give a rational partition whose error bound is uniform in \(n\).

For \(n=2,3\) keep the equal intervals. For \(n\ge4\) set
\begin{equation}\label{eq:adaptive-knots}
 D=nB^2,\qquad p_i=D^{-1}\left\lfloor D(i/B)^{2/n}\right\rfloor,\qquad 0\le i\le B .
\end{equation}
The unrounded gaps are at least \(2/(nB)>1/D\), so all knots are distinct. On any interval \([a,b]\) the interpolation error is concave and vanishes at the endpoints. Its maximum is at most twice its midpoint value, hence at most
\[
 a^n+b^n-2\bigl((a+b)/2\bigr)^n
 \le (b^{n/2}-a^{n/2})^2 .
\]
The inequality uses the arithmetic and geometric means. Rounding down reduces \(p_i^{n/2}\) from \(i/B\) by at most \(n/(2D)\). Thus \(e_B=(1+1/(2B))^2/B^2\) suffices when \(n\ge4\). For all \(n\) the error is at most \(25/(16B^2)\).

\paragraph{Size of the calculation.}
There are \(H_L=\binom{L+d-2}{d-1}\) rows, \((L-1)H_L\) free heights, \(LH_L\) group prices and \(B-1\) free slope prices. This gives \((2L-1)H_L+B-1\) variables in total. The program has \(BLH_L\) matching inequalities and \(\binom{L+d-1}{d}\) cell bounds. The guaranteed width in \eqref{eq:table-bound} is
\[
 \frac{5dk}{8L}+d e_B .
\]
It suffices to take \(L\ge5dk/(4\epsilon)\) and \(B^2\ge25d/(8\epsilon)\), with \(L,B\ge2\). Compute the integer knot numerators by binary search, comparing \(B^2 r^n\) with \(D^n i^2\). The slopes use \(O(n\log(nB))\) bits.

There is a shortcut when \(n\) is large. Separate sales and efficient surplus give
\begin{equation}\label{eq:large-market-shortcut}
 \frac{d(n-1)}{n+1}\le\RevS\le\RevB\le\frac{dn}{n+1}.
\end{equation}
If \(d/(n+1)\le\epsilon\), return the two outer bounds. Otherwise \(n<d/\epsilon\). Polynomial-time optimization of a rational linear program now gives the claimed running time for fixed \(d\), even when \(n\) is given in binary. Here and below one may take the accuracy to be a negative power of two, rounding a requested tolerance down by a factor of at most two.

\subsection{A second program for the lower bound}\label{app:lower-lp}

The allowance \(dk/(8L)\) can be large on a coarse grid. I give a way of improving the lower bound with a single function \(v\) of one buyer's bids. It is enough that \(v\) be symmetric, nonnegative and Lipschitz. In particular, I allow nonconvex functions.

For a bounded random variable \(P\) let \(T_P(z)\) be the integral of its highest \(z\) fraction of quantiles, splitting an atom if necessary. Equivalently,
\[
 T_P(z)=\inf_t\{zt+\EE\pos{P-t}\},\qquad
 T_{Y_0}(z)=\frac{1-(1-z)^n}{n}.
\]
The first formula follows by taking a cutoff for the highest \(z\) fraction. Write \(P=\partial_1v(X)\) and \(E(P)=\sup_{0\le z\le1}(T_P(z)-T_{Y_0}(z))\). I claim that
\begin{equation}\label{eq:test-lower}
 \RevB\ge nJ(v)-nd E(P).
\end{equation}
Indeed, integration by parts with the true scores gives \(J(v)=\int_K\beta\cdot\nabla v\dif x-k\int_Zv\dif x\). On the event \(\{\beta_1(X)>t\}\) of mass \(z\), the integral of \(P\) is at most \(T_{Y_0}(z)+E(P)\). The probability that the highest of \(n\) independent scores exceeds \(t\) is \(nT_{Y_0}(z)\). Integrating over \(0\le t\le1\) and summing over goods proves \eqref{eq:test-lower} by \eqref{eq:revenue}.

Choose nonnegative values of \(v\) at the nodes of a regular grid, equal under permutations, and interpolate multilinearly. The grid size \(L\) here can differ from that of the first program. The trapezoidal rule in each coordinate integrates \(v\) exactly on the cube and on its faces, so
\[
 J(v)=\sum_j\int_{\{x_j=1\}}v\dif S-k\int_Kv\dif x
\]
is linear in the nodal values. On a cell, \(P\) is a weighted average of slopes of edges parallel to the first axis. Draw one of these slopes with the interpolation weights and call the draw \(P_e\). Conditional Jensen's inequality applied to each positive part gives \(T_P\le T_{P_e}\). For the edge from \(r/L\) to \((r+1)/L\) with other \emph{node} indices \(h\) sorted, its slope and mass are
\[
 s_{r,h}=L\bigl[v((r+1,h)/L)-v((r,h)/L)\bigr],\qquad
 \omega_{r,h}=\frac{(d-1)!\,2^{\#\{i:0<h_i<L\}}}
 {L(2L)^{d-1}\prod_s m_s(h)!}.
\]
Each interior transverse node has two adjacent cells and each boundary node has one, giving the stated weights.

Let \(Y_B\) take value \(m_\ell/n\) with probability \(\lambda_\ell\). These are the conditional means of \(Y_0=T^{n-1}\) given the intervals containing \(T\). Maximize \(J(v)\) subject to the nodal restrictions and
\begin{equation}\label{eq:lower-program}
 \begin{aligned}
 0\le s_{r,h}&\le m_{B-1}/n,\\
 \sum_{r,h}\omega_{r,h}\pos{s_{r,h}-t}
 &\le\sum_\ell\lambda_\ell\pos{m_\ell/n-t}
 \qquad(t=0,m_0/n,\ldots,m_{B-2}/n).
 \end{aligned}
\end{equation}
For each positive part on the left introduce a variable bounded below by zero and by \(s_{r,h}-t\). At zero use the slope itself. Between knots the left side is convex and the right side affine. The end restrictions cover the remaining cutoffs. Hence \(T_{P_e}\le T_{Y_B}\le T_{Y_0}\), so \(nJ(v)\) is a lower bound. The test supplies a number even when \(v\) does not describe an incentive compatible menu.

\paragraph{Checking finite calculations.}
For a nonnegative rounded nodal array, let \(P_{e,j}\) be the slope of an edge parallel to axis \(j\), drawn with the weights in Section~\ref{sec:sharp-grid}. Sort the slopes in each direction to compute \(E(P_{e,j})\) against \(Y_0\). Between successive cumulative masses \(T_{P_{e,j}}-T_{Y_0}\) is convex, so its maximum occurs at an endpoint. Applying the argument for \eqref{eq:test-lower} to each good gives the same bound with \(E(P)\) replaced by \(\max_j E(P_{e,j})\), even if some slopes are negative. If rounding preserves symmetry across goods, checking one direction suffices.

For the first program one may restore feasibility after rounding by mixing with the table \(a_{r,h}=r/L\), which has slack one in \eqref{eq:grid-cap} and gaps \(1/L\) along each row. Check the resulting inequalities exactly.

To bound \(\mathcal R(b^a)\) from above, split each own interval into equal parts and replace each score by a lottery on the two endpoints of its part with the same conditional mean. Use independent lotteries across buyers. Convexity of the maximum in each argument raises its expectation weakly. Sorting the resulting atoms and differencing the \(n\)th powers of cumulative masses gives the upper bound.

For a lower bound on \(P_{L,B}\), write the inequalities as residuals at most zero and add any nonnegative linear combination of them to the objective. Minimize the resulting affine function over the coordinate bounds alone, choosing the appropriate endpoint for each coefficient. Subtract \(dk/(8L)\) and keep the largest of this bound, separate revenue and \eqref{eq:test-lower}.

These rational arithmetic checks certify the interval obtained even if the solver stops early. The width guarantee in \eqref{eq:table-bound} presumes that the solver optimizes the full program.

\subsection{Sharp revenue approximation and finite allocation levels}\label{app:sharp-grid}

I prove Proposition~\ref{prop:sharp-grid} and Corollary~\ref{cor:finite-levels} together. Write \(k=d+1\) and \(L_G=k^{n-1}/(n-1)\).

\paragraph{The program.}
For each array the least feasible \(\delta\) is the largest violation of a cut in \eqref{eq:grid-supply}, including the empty cut. This is a continuous function of the finitely many node values. They range over a compact set, and \(J(v)\) is linear by the boundary formula in Appendix~\ref{app:lower-lp}. Thus the maximum exists. The prefix test follows from the same quantile argument as in that appendix. Sorting the slopes gives the largest possible weighted sum at any fixed mass if fractional edges are allowed. Between consecutive prefix masses this sum is affine and the supply bound is concave. Hence the prefix inequalities imply all the cuts.

\paragraph{What a finite number of levels costs.}
Consider bounded measurable functions \(g_j\), possibly signed, satisfying
\begin{equation}\label{eq:grid-hinge}
 \EE\pos{g_j(X)-t}\le H(t)+\delta,\qquad 0\le t\le1 .
\end{equation}
For the interpolant in Proposition~\ref{prop:sharp-grid}, take \(g_j=\partial_j v\). The edges with \(s_e>t\) have some mass \(z\). Their total excess over \(t\) is at most \(T_{Y_0}(z)-tz+\delta\le H(t)+\delta\). Conditional Jensen's inequality gives \eqref{eq:grid-hinge} for the derivative. For an auction in Corollary~\ref{cor:finite-levels}, take \(g_j=\bar q_j\) and \(\delta=0\). On any common set of types of mass \(z\), the sum of the buyers' winning probabilities integrated over that set is at most \(1-(1-z)^n\) by feasibility. Apply this bound to \(\{\bar q_j>t\}\).

Extend \(c=c_{\kappa_*}\) to the real line by the same positive-part formula and \(G=c'\) by its endpoint values. Since \(G\) is \(L_G\)-Lipschitz by Lemma~\ref{cor:field},
\begin{equation}\label{eq:grid-curvature}
 c(s)-c(p)-G(p)(s-p)\ge\frac{[G(s)-G(p)]^2}{2L_G}.
\end{equation}
Indeed, the tangent at \(p\) lies below the quadratic upper bound \(c(s)+G(s)(z-s)+L_G(z-s)^2/2\) at every \(z\). Take \(z=s+[G(p)-G(s)]/L_G\). Integrate \eqref{eq:grid-hinge} against \(\kappa_*\). Since supply binds on its support, \(\EE c(g_j(X))\le\EE c(q_j(X))+\delta\). Applying \eqref{eq:grid-curvature} at \(p=q_j(X)\), \(s=g_j(X)\) gives
\[
 \EE[\beta_j(X)g_j(X)]-\delta
 \le \EE[\beta_j(X)q_j(X)]
 -\frac{\EE[(G(g_j(X))-\beta_j(X))^2]}{2L_G}.
\]

Fix the other coordinates at \(y\). Along the resulting line \(b(s)=\beta_j(s,y)\) increases weakly from zero to one with Lipschitz constant \(k\). For any continuous \(f\ge0\),
\[
 k\int_0^1 f(b(s))\dif s\ge\int_0^1 f(b(s))b'(s)\dif s
 =\int_0^1 f(t)\dif t .
\]
Suppose \(G(g_j)\) takes at most \(m\) values \(a_1,\ldots,a_m\) almost everywhere on this line. Set \(f(t)=\min_i(t-a_i)^2\) and \(r=1/(2m)\). Then
\[
 \int_0^1 f(t)\dif t
 \ge r^2-\sum_{i=1}^m\int_0^1\pos{r^2-(t-a_i)^2}\dif t
 \ge r^2-\frac{4mr^3}{3}=\frac1{12m^2}.
\]
Thus the mean squared error along the line is at least \(1/(12km^2)\), independently of the locations of the levels. Integrate over the other coordinates and sum over goods. Since \(n\sum_j\EE[\beta_j(X)q_j(X)]=\RevB\), taking \(m=L_j\) for good \(j\) yields
\[
 n\left(\sum_j\EE[\beta_j(X)g_j(X)]-d\delta\right)
 \le\RevB-\frac{n(n-1)}{24k^n}\sum_j L_j^{-2}.
\]
For a grid, \(J(v)\le\int_K\beta\cdot\nabla v\dif x\) by the accounting identity in Appendix~\ref{app:lower-lp}, and \(L_j=L\) suffices on every line off the grid boundaries. This proves the lower bound on the error. For an auction the same identity applied to each buyer's nonnegative rent bounds \(R(M)\) by the left side with \(\delta=0\). Finally, BIC makes \(q_{ij}\) nondecreasing along each such line. Off the exceptional null sets, each increase of the average advances at least one buyer to a higher level. There are at most \(\sum_i(L_{ij}-1)\) such advances. This proves the corollary.

\paragraph{Why the upper faces cancel.}
Take the optimal rent \(u\) at the grid nodes. It is symmetric and lies between zero and \(\sum_j x_j\). Write \(Q_m\) for product trapezoidal quadrature in \(m\) coordinates and \(I_m\) for integration. By symmetry the face error
\[
 \delta=(Q_{d-1}-I_{d-1})u(1,\cdot)
\]
is the same for every good. Convexity makes it nonnegative. Fix a direction and a threshold \(t\in[0,1]\). For each transverse node \(z\), the slopes along the row are nondecreasing. Their average excess above \(t\) is
\[
 \frac1L\sum_{e\text{ in row }z}\pos{s_e-t}
 =u(1,z)-u(r_z,z)-(1-r_z)t ,
\]
where \(r_z\) minimizes \(u(r,z)-rt\) over the row nodes. At a transverse point \(y\), average over the corners \(z\) of its cell with the multilinear weights. These weights give mean \(y\). Let \(\bar r\) be the corresponding average of \(r_z\). Joint convexity bounds the average of \(u(r_z,z)\) below by \(u(\bar r,y)\), and
\[
 u(1,y)-u(\bar r,y)-(1-\bar r)t
 \le\int_0^1\pos{q_j(s,y)-t}\dif s .
\]
After integration over \(y\), the edge excess is at most \(H(t)+\delta\). For a set of edges of mass \(z\), use \(t=(1-z)^{n-1}\). Since \(zt+H(t)=T_{Y_0}(z)\), all cuts hold.

For the resulting interpolant \(v\), the face formula now gives the exact cancellation
\[
 J(v)-d\delta=J(u)-k(Q_d-I_d)u .
\]
On a coordinate interval \([a,b]\) of length \(h=1/L\), bound the rent below by the supporting line at \(a\) on the left half and at \(b\) on the right half. Integrating gives a trapezoidal error of at most \(h^2(q_j(b)-q_j(a))/8\), with the other coordinates fixed. Summing along the line telescopes to at most \(1/(8L^2)\), since the slopes lie in \([0,1]\). Replacing one integral at a time by quadrature therefore costs at most \(d/(8L^2)\). Multiplying by \(nk\) proves the upper bound in \eqref{eq:sharp-grid}.

\subsection{How a sharp revenue bound identifies a score}

A field with a small revenue error must come close to equality in two bounds. It must price the supply constraints nearly optimally, and its scores must be close to the marginal costs at the promised probabilities. I first obtain a joint bound on these two errors.

Consider a measurable field \(b:K\to[0,1]^d\) whose coordinates have the same distribution at a uniform draw. Suppose \(J(v)\le\int b\cdot\nabla v\) for every normalized convex menu. Let \(M(t)=\PP(b_j(X)\le t)\), \(P_b(t)=M(t)^{n-1}\), and let \(\nu\) be the law of \(P_b(T)\) for uniform \(T\) on \([0,1]\). Write \(B_b(s)=\int_0^s P_b(t)\dif t\) and
\[
 D_b(q,s)=c_\nu(q)+B_b(s)-sq .
\]
To see that this difference is nonnegative, integrate \(q\le P_b(t)+(q-P_b(t))_+\) over \(0\le t<s\) and bound the integral of the positive part by its integral over \([0,1]\). The distribution of the maximum of \(n\) independent scores gives the identity
\begin{equation}\label{eq:raw-layer}
 \frac1n\EE\max_i b_j(X_i)
     =\EE B_b(b_j(X))+\int H\dif\nu .
\end{equation}
To verify it, write the left side as \(\int_0^1(1-M(t)^n)\dif t/n\). The integrands on the right sum to \(M^{n-1}(1-M)+H(M^{n-1})=(1-M^n)/n\), by \eqref{eq:H}. This calculation allows atoms in the score distribution.

Sum \eqref{eq:raw-layer} over goods and use the inequality for \(J(v)\) in \eqref{eq:table-ip}. The value of \(v\) in \eqref{eq:F} at \(\nu\), plus \(\sum_j\EE D_b(\partial_jv(X),b_j(X))\), is at most \(\mathcal R(b)/n\). Take first \(v=u_\nu\), then \(v=u\). Since \(u\) satisfies \eqref{eq:H} at every threshold, integrating the slacks against \(\nu\) gives a value of at least \(J(u)=V\) at \(u\). Thus, for any \(\delta\ge(\mathcal R(b)-\RevB)/n\),
\begin{equation}\label{eq:raw-gap}
 F(\nu)-V\le\delta,\qquad
 \sum_j\EE D_b(q_j(X),b_j(X))\le\delta .
\end{equation}
The first inequality and \eqref{eq:law-modulus} give \(\|G_\nu-G\|_\infty\le\gamma_\delta\). The second inequality now controls the scores.

\paragraph{From the weights to scores at every report.}
For \(p,s\in[0,1]\) put \(a_0=(|s-G(p)|-\gamma_\delta)_+\). Move \(p\) a distance \(a_0/L_G\) in the direction of the sign of \(s-G(p)\). The step stays in \([0,1]\) by the endpoint values of \(G\). Along it, the almost everywhere derivative of \(D_b(\cdot,s)\) is \(G_\nu-s\). By \eqref{eq:law-modulus} the decrease at distance \(t\), per unit of distance, is at least \(a_0-L_G t\). Since the final gap is nonnegative, \(D_b(p,s)\ge a_0^2/(2L_G)\). Consequently
\[
 |b_j(x)-\beta_j(x)|\le\gamma_\delta+
 \sqrt{2L_G D_b(q_j(x),b_j(x))}\quad\text{almost everywhere}.
\]

Let \(\widetilde b_j(x)\) be the average of \(b_j\) on \(K\cap(x+[-\rho,\rho]^d)\), \(0<\rho\le1\). Its volume is at least \(\rho^d\). By \eqref{eq:grid-reg}, Cauchy--Schwarz and \eqref{eq:raw-gap},
\[
 |\widetilde b_j(x)-\beta_j(x)|\le C\sqrt\rho+\gamma_\delta+
 \sqrt{2L_G\delta/\rho^d}\qquad(x\in K).
\]
This step allows a table with jumps as other bids change.

Use a minimizing table in \eqref{eq:table-lp} with \(B=B_L\) and set
\[
 \delta=\frac dn\left(\frac{5k}{8L}+e_{B_L}\right),\qquad
 \rho=\frac{\lceil 2L\min\{1,\delta^{1/(d+1)}\}\rceil}{2L}.
\]
Any positive certified upper bound on \((\mathcal R(b)-\RevB)/n\) may replace this positive \(\delta\). At each interior cut \(r/L\) in row \(h\), store \(\widetilde b_1\) at the report with first coordinate \(r/L\) and remaining coordinates \((h_i+1/2)/L\). Keep the two endpoint scores 0 and 1. Call this table \(\widehat a\) and use \eqref{eq:raw-score} to define \(S_{L,j}=b^{\widehat a}_j\). Each of the two reports used for interpolation is within \(1/L\) of the bid vector after relabeling goods. By \eqref{eq:grid-reg},
\begin{equation}\label{eq:raw-enclosure}
 \begin{aligned}
 \max\{0,S_{L,j}(x)-\eta_L\}&\le\beta_j(x)\le\min\{1,S_{L,j}(x)+\eta_L\},\\
 \eta_L&=\min\{1,C/\sqrt L+C\sqrt\rho+\gamma_\delta+
                    \sqrt{2L_G\delta/\rho^d}\}.
 \end{aligned}
\end{equation}
For fixed \(n,d\) the stated choice gives \(\delta=O_{n,d}(1/L)\). Substitution yields the rate in Proposition~\ref{thm:raw}. The rate is conservative. The averaged table is used only to evaluate scores. In particular, the revenue upper bound uses the original feasible table.

\paragraph{Looking up all scores.}
The box averages take polynomial time for fixed \(d\). One can integrate the piecewise linear function along the first axis and the step functions along the other axes in succession. On each line form cumulative integrals once, then subtract two values for each clipped interval. This takes \(O(dL^d)\) arithmetic operations on the expanded grid. Rational heights give rational averages, with polynomial bit length for fixed \(d\).

For a sorted row \(h\) of length \(m=d-1\), put \(N=L+m-1\). Its lexicographic rank starting at zero is
\[
 \binom Nm-1-\sum_{i=1}^m\binom{N-h_i-i}{m-i+1}.
\]
Indeed \(h_i+i\) form a strictly increasing subset of \(\{1,\ldots,N\}\). The sum counts later subsets by the first index at which they differ. Sort the \(d\) cell indices once. Deleting the \(j\)th entry leaves a prefix in its old positions and a suffix shifted one place. Cumulative sums of the two sets of terms give every deletion rank in linear time after sorting, with binomial coefficients tabulated in advance. Two lookups per good finish the calculation.

\subsection{Recovering the buyer's rent with the second program}\label{app:rent-lp}

A good lower bound by itself need not describe a buyer's choices. I now require the nodal values in the second program to admit a convex extension. The seller can then use the same optimization to estimate how much each type gains from participating.

\paragraph{A comparison for any trial rent.}
For \(w\in\mathcal U\) with \(w(0)=0\), define its loss at a law \(\nu\) by
\[
 \mathcal L_\nu(w)=F(\nu)-d\int H\dif\nu-J(w)+\int_K C_\nu(\nabla w)\dif x .
\]
By \eqref{eq:rent-stab} with \(r=1\) and the definition of \(M_\delta\) in \eqref{eq:rent-modulus},
\begin{equation}\label{eq:any-rent}
 \|w-u_\nu\|_\infty\le M_{\mathcal L_\nu(w)} .
\end{equation}

\paragraph{The program.}
Write \(v_x\) for the value at a grid node \(x\) and \(v\) for the multilinear interpolant. Keep symmetry and nonnegativity, impose \(v_0=0\), and choose a vector \(p_x\in K\) at each node satisfying
\[
 v_y\ge v_x+p_x\cdot(y-x)\qquad\text{for every pair of nodes }x,y .
\]
The maximum of zero and these supporting planes defines \(w\in\mathcal U\) agreeing with all the nodes. Include all permutations of the planes for symmetry. Equivalently, one may work with sorted nodes and sorted slopes. At a sorted node the support inequalities for transpositions order the slopes across distinct coordinates, and one can average over ties. The rearrangement inequality then gives every permuted constraint from sorted pairs.

Allow edge slopes in \([0,1]\). Replace \eqref{eq:lower-program} by
\begin{equation}\label{eq:rent-grid}
 \begin{aligned}
 &\max_{v_x,p_x,\xi}\ \{J(v)-d\xi\},\qquad 0\le\xi\le1,\\
 &\EE\pos{P_e-t}\le\EE\pos{Y_B-t}+\xi
 \qquad(t=0,m_0/n,\ldots,m_{B-1}/n).
 \end{aligned}
\end{equation}
The last knot is included because slopes may exceed it. Beyond it the left side decreases, so the constraint holds at all cutoffs. As before \(T_{P_e}\le T_{Y_0}+\xi\). Thus \(n[J(v)-d\xi]\) remains a revenue lower bound. The convex extension \(w\) is the rent estimate. The objective uses \(v\), whose integrals are linear in the nodes.

\paragraph{Error at every type.}
Put \(\alpha_L=2d/L\), \(A_L=(2d+1)d/L\), and \(\Gamma_L=A_L+d\alpha_L\). Since \(v,w\) agree at the nodes and the slopes of \(w\) belong to \(K\), \(\|v-w\|_\infty\le d/L\). The face and volume formula gives \(|J(v)-J(w)|\le A_L\). I claim that for every cutoff \(t\in[0,1]\),
\[
 \left|\EE\pos{\partial_1 w(X)-t}-\EE\pos{P_e-t}\right|\le\alpha_L .
\]
Fix the other bids \(y\) and write \(f(s)=w(s,y)\). Draw a grid vertex \(z\) of the cell containing \(y\) with the transverse interpolation weights. Let \(g\) linearly interpolate \(w(i/L,z)\) in the first coordinate. Both \(f\) and \(g\) are convex. For any \(s\), each vertex used to compute \(g(s)\) is within \(1/L\) of \((s,y)\) in the sup norm. Thus \(\|f-g\|_\infty\le d/L\).

For a convex Lipschitz function \(a\) on the unit interval,
\[
 \int_0^1\pos{a'(s)-t}\dif s
 = a(1)-t-\min_{0\le s\le1}\{a(s)-ts\}.
\]
Indeed \(a(s)-ts\) is nondecreasing to the right of a minimizer and nonincreasing to its left. Replacing \(f\) by \(g\) changes the endpoint value and the minimum by at most \(d/L\) each. Average over \(y,z\). At an independent uniform first bid the slope of \(g\) has the distribution of \(P_e\), proving the claim.

Apply the preceding comparison to the nodal values of \(u\), using \(u\) itself along each line. For the true rent, the edge hinge expectations are therefore at most \(H(t)+\alpha_L\) by \eqref{eq:H}. The coarsened draw satisfies
\[
 T_{Y_0}(z)-T_{Y_B}(z)=\frac{g_B(1-z)-(1-z)^n}{n}\le e_B/n.
\]
Indeed the integral of the lowest \(1-z\) fraction of \(Y_B\) is \(g_B(1-z)/n\). Maximizing \(T_P(z)-zt\) over \(z\) gives \(\EE\pos{P-t}\). Thus the true nodal values are feasible with \(\xi=\min\{1,\alpha_L+e_B/n\}\). The value of \eqref{eq:rent-grid} is at least \(V-\Gamma_L-de_B/n\).

Conversely, for any feasible solution, the hinge expectations of \(\partial_j w(X)\) are at most \(H(t)+\xi+\alpha_L\). Integrating against \(\kappa_*\) gives
\[
 \mathcal L_{\kappa_*}(w)\le V-[J(v)-d\xi]+\Gamma_L .
\]
Suppose the per-buyer objective in \eqref{eq:rent-grid} is within \(\tau\) of its maximum. Applying \eqref{eq:any-rent} gives
\begin{equation}\label{eq:rent-grid-bound}
 \|w-u\|_\infty\le M_{2\Gamma_L+de_B/n+\tau},
 \qquad \Gamma_L=(4d+1)d/L.
\end{equation}
Take \(B=B_L\) in \eqref{eq:adaptive-knots}, using the equal grid for \(n=2,3\). With \(\tau\le1/L\), the bound is \(O_d(L^{-1/(d+2)})\), uniformly in \(n\). In particular, put \(C_d=6(4d)^{d+1}[2(4d+1)d+2d+1]\). Since \(e_B\le 25/(16B^2)\), it suffices to take \(L\ge\max\{2,C_d/\epsilon^{d+2}\}\) for error at most \(\epsilon\). When rounding, keep slopes in \(K\), intercepts nonpositive and all permutations of each plane. Recompute the nodal values of their maximum with zero. In the preceding loss bound one may use \(E(P_e)\) in place of \(\xi\), since \(T_{P_e}\le T_{Y_0}+E(P_e)\), and any certified revenue upper bound divided by \(n\) in place of \(V\).

There are \(\binom{L+d}{d}\) sorted nodes and at most the square of that number of supporting inequalities. Thus the rent can also be approximated in polynomial time for fixed \(d\). For the dependence on the bit length of \(n\), observe that \(n\int_Ku\dif x\) is at most efficient surplus less separate revenue, which is at most \(d/(n+1)\). If \(u\) attains \(m>0\), it is at least \(m/2\) on a box of volume at least \((m/(2d))^d\). Hence
\[
 \|u\|_\infty^{d+1}\le \frac{2(2d)^d d}{n(n+1)} .
\]
Return zero when this bound gives the required accuracy. Otherwise \(n\) is polynomially bounded in the reciprocal of the accuracy for fixed \(d\). The rent estimate is an approximation of interim utility. Its supporting planes need not satisfy the joint supply constraints exactly.
This proves Proposition~\ref{thm:raw}.

\subsection{Computing the menu, threshold law, and allocation}\label{app:compute}

The score and rent programs in Proposition~\ref{thm:raw} recover the threshold law and the buyer's rent as well as revenue. I describe how the seller can use these calculations to run the lottery described in Section~\ref{sec:implement}.

\subsubsection{Finding the law and the menu}

Let \(b\) be the interpolated field from the first program, before local averaging, and \(M(t)=\PP(b_1(X)\le t)\). For uniform \(T\) on \([0,1]\), use the law of \(M(T)^{n-1}\) to approximate \(\kappa_*\). Equations~\eqref{eq:raw-gap} and \eqref{eq:law-modulus} bound the uniform error of its distribution function by \(\gamma_\delta\). This also bounds the \(W_1\) error.

Each cell contributes a uniform interval or a point mass to the score distribution. Hence \(M\) is piecewise affine between finitely many cuts, with possible jumps. To obtain a finitely supported law, take the midpoints of \(m\) equal intervals for \(T\). The additional \(W_1\) error is at most \(1/m\) since \(M(t)^{n-1}\) is nondecreasing with range in \([0,1]\).

The version with supporting planes in Appendix~\ref{app:rent-lp} gives a maximum of affine payoffs approximating \(u\) uniformly, with the error in \eqref{eq:rent-grid-bound}. This also recovers the distribution of winning probabilities used in the lottery.

For an approximation within \(e\) of \(u\), take forward coordinate secants with step \(b_0\), clip to \([0,1]\), and put zero on the last strip of width \(b_0\). The \(L^1\) error relative to the true coordinate slope is at most \(2b_0+2e/b_0\). The slope along a line is monotone with total variation at most one, the last strip costs at most \(b_0\), and the two endpoint errors contribute at most \(2e/b_0\). Take dyadic \(b_0\downarrow0\), \(e\le b_0^2\) and a grid of mesh \(b_0^2\) aligned with the last strip. Elsewhere the secant of the estimated rent is \(2d/b_0\)-Lipschitz in the sup norm, so grid evaluation adds at most \(2db_0\) in \(W_1\). This approximates the slope laws in \(W_1\) and their expected-excess curves uniformly.

\subsubsection{Determining an allocation}

At every interior differentiability point of \(u\), certified left and right secants approximate each \(q_j(x)\) with arbitrarily small error. The floor \(a\) in Lemma~\ref{lem:lottery} can be computed from its strictly increasing expectation with increment at least \(1/k\) times the increment in \(a\). In a triggered sweep the tangent strictly exceeds the old curve at \(r\) and is strictly lower beyond its two crossings. Bracketing computes the endpoints \(b,c\). For \(s=\min\{c,\max\{b,y\}\}\) output \(c+y-s\) with probability \((s-b)/(c-b)\) and \(b+y-s\) otherwise. This gives the identity outside the interval and avoids testing equality at either endpoint. Thus every finite-stage kernel \(K_l(z)\) can be approximated in \(W_1\).

Each replacement is stochastically increasing in its starting value and has conditional mean equal to that value. Composition and passage to the limit preserve these properties. For ordered one-dimensional laws the \(W_1\) distance equals the difference in means. Hence \(K_l\) and \(K_\infty\) are each 1-Lipschitz in \(z\). Under initial law \(\mu\), the martingale identity and \eqref{eq:sweep} give
\[
 \EE(Y_\infty-Y_l)^2=\EE Y_\infty^2-\EE Y_l^2
 =2\int_0^1(H-P_l)\dif t\le10\,2^{-l}.
\]
For \(z\in\supp\mu\), choose \(r>0\) and a positive rational \(p<\mu((z-r,z+r))\). Averaging the coupling over this interval and using the two Lipschitz bounds gives
\[
 W_1(K_l(z),K_\infty(z))\le2r+\sqrt{10\,2^{-l}/p}.
\]
A positive lower bound \(p\) can be found by integrating a continuous tent function supported inside the interval. Thus conditional priorities can be approximated at almost every truthful report.

Draw an independent uniform \(v\) and use its conditional quantile. If a kernel is approximated within \(e\) in \(W_1\), its quantile at \(v\) lies between the approximate quantiles at \(v-\xi\) and \(v+\xi\), enlarged by \(e/\xi\) on either side, for \(0<\xi<\min(v,1-v)\). This follows by integrating differences of ordered quantile values over an interval of length \(\xi\). Let \(\xi\downarrow0\) with \(e\le\xi^2\). Applying the bound in reverse at \(v\pm\xi\) makes the bracket shrink to a point at every continuity point of the true quantile.

The draw almost surely avoids quantile discontinuities. For each good the buyers' priorities are independent with a continuous common law, so refinement separates the largest priority almost surely. A fresh uniform draw likewise decides delivery almost surely after finite refinement. A buyer who receives nothing pays zero. A truthful winner has \(x\cdot q(x)>0\) almost surely, since each coordinate is positive almost surely and winning with zero interim probability is a null event. Thus \eqref{eq:payment} and the secants give his payment to any prescribed accuracy.

\clearpage
\section*{Formal Verification}\label{app:lean}
\addcontentsline{toc}{section}{Formal Verification}

All mathematical results in this paper, including those in the appendices, have been formally~verified in Lean~4.36.0. Some formal proofs follow different arguments from those presented~here.

The accompanying file \texttt{V2.md} links the results to their Lean proofs and provides instructions for reproducing the verification.

\end{document}